\documentclass[authoryear,preprint,12pt]{elsarticle}

\usepackage{amssymb}
\usepackage{amsmath}

\usepackage{float}
\usepackage{graphicx}
\usepackage{subcaption}
\usepackage[dvipsnames]{xcolor}
\usepackage[most]{tcolorbox}
\usepackage{siunitx}
\newtcolorbox[auto counter]{modelbox}[2][]{%
  enhanced, breakable,
  colback=gray!8, colframe=gray!55, boxrule=0.5pt, arc=1.5pt,
  left=6pt, right=6pt, top=4pt, bottom=4pt,
  fonttitle=\bfseries\small, coltitle=black, colbacktitle=gray!25,
  title={Box~\thetcbcounter: #2}, #1}
\usepackage{algorithm}
\usepackage{algorithmic}
\usepackage{bm}
\usepackage{hyperref}
\usepackage{tabularx}
\usepackage{makecell}
\usepackage{mathrsfs}
\usepackage[utf8]{inputenc}
\usepackage{booktabs} 
\usepackage{multirow} 
\usepackage[margin=1in]{geometry}
\usepackage{physics}

\newtheorem{remark}{Remark}
\DeclareMathOperator{\dev}{dev}
\DeclareMathOperator*{\argmin}{argmin}

\journal{Engineering Fracture Mechanics}
\makeatletter
\def\ps@pprintTitle{%
  \let\@oddhead\@empty
  \let\@evenhead\@empty
  \let\@oddfoot\@empty
  \let\@evenfoot\@empty}
\makeatother

\begin{document}

\begin{frontmatter}



\title{Predicting failure of brittle solids under multi-axial and thermo-mechanical loading using the strength-augmented phase-field fracture model}


\author[1]{K M Zaheen Nasir} 
\author[1]{Wen Jiang\corref{cor1}}
\ead{wjiang8@ncsu.edu}

\cortext[cor1]{Corresponding author}
\affiliation[1]{organization={Department of Nuclear Engineering, North Carolina State University},
            city={Raleigh},
            state={NC 27695},
            country={USA}}



\begin{abstract}
Incorporating material strength as an independent property has become essential for developing predictive phase-field fracture (PFF) models. The recently introduced strength-augmented PFF framework \cite{NASIR2027106044} addresses this by incorporating the material strength surface directly as a scalar function. Consequently, the formulation can accommodate arbitrary analytical, empirically fitted, and data-driven strength representations irrespective of their parameterization. Nevertheless, its predictive capabilities under multi-axial compression-dominated loading and thermo-mechanical conditions remain largely unexplored. To address these limitations, this work extends the strength-augmented framework through necessary theoretical developments and a thermo-mechanical formulation. The proposed framework is assessed against benchmark problems spanning nucleation-dominated, propagation-dominated, and mixed strength-toughness transition regimes, including four challenge problems from the ``Nine Circles of Elastic Brittle Fracture'' \cite{kamarei-2025}. The formulation also reproduces the prescribed homogeneous strength independently of regularization length, relaxing the requirement that regularization length be much smaller than the material characteristic length. Finally, its applicability to complex engineering problems is demonstrated through appropriate simulations and their comparison to documented results.
\end{abstract}

\begin{graphicalabstract}
\includegraphics[width=\linewidth]{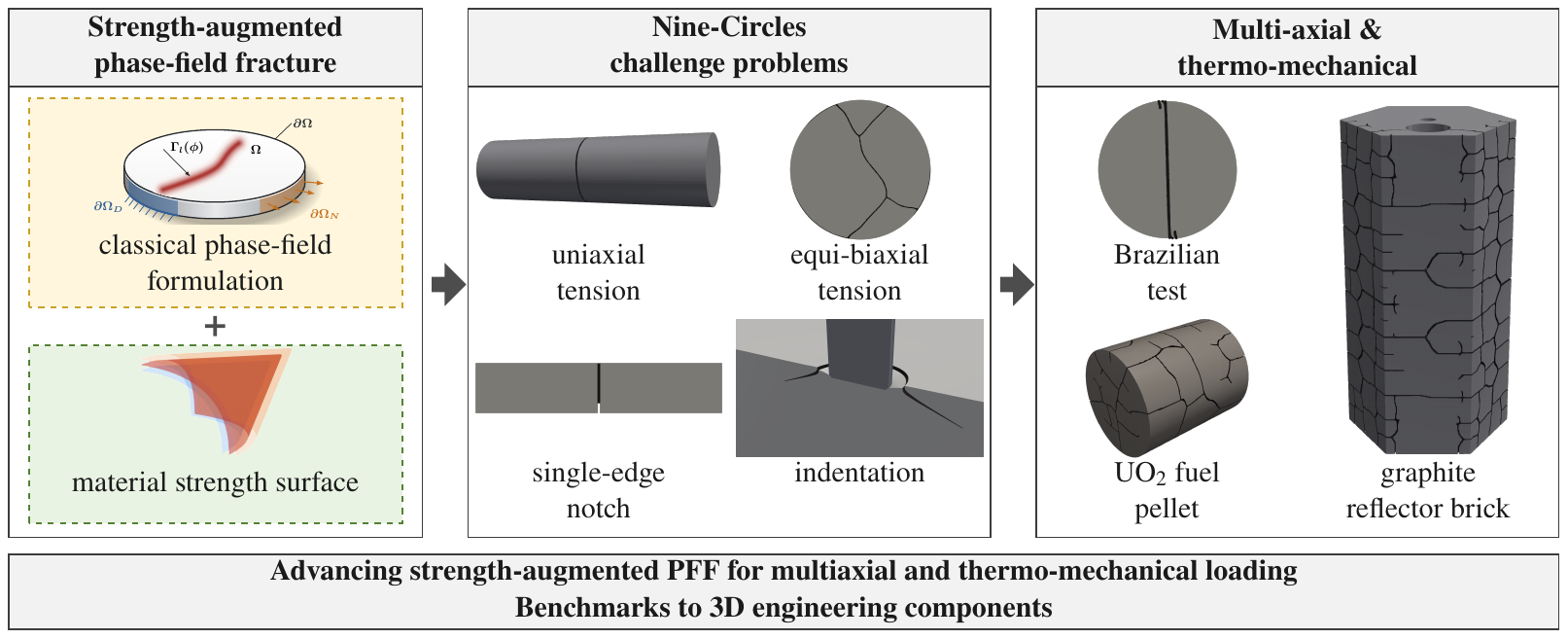}
\end{graphicalabstract}

\begin{highlights}
\item A thermo-mechanical strength-augmented PFF framework is presented
\item A new switching mechanism for the strength-augmented PFF model is introduced
\item Proposed modifications are benchmarked with appropriate Nine-Circle challenge problems
\item The regularization length-independent nature of the resulting material strength surface is demonstrated
\item The framework is applied to complex thermo-mechanical fracture problems and compared with the literature

\end{highlights}


\end{frontmatter}



\section{Introduction}
\label{sec:introduction}

Brittle fracture often occurs under complex loading conditions. A brittle disk compressed between two platens splits along its loaded diameter; A glass block indented by a flat punch first develops a ring crack around the punch, which then grows into a cone; A ceramic fuel pellet cracks radially during its first power ramp without any external load. Such loading conditions are typical for brittle components made of ceramics, glasses, graphite, and nuclear fuels, in which the stress fields are highly non-uniform, small tensile regions are embedded within much larger compressive zones, and cracks often nucleate where no pre-existing flaw can be identified. A predictive model for these components must therefore answer two separate questions: where and when a crack first appears, and how it subsequently propagates. Fracture mechanics, from the energy criterion of Griffith~\cite{Griffith-1921} to the stress-intensity description of Irwin~\cite{irwin-1957}, answers the second question reliably once a crack exists, but it does not address the first.

Over the past few years, a growing body of work argues that a predictive description of brittle fracture requires three independent macroscopic properties: elasticity, multi-axial strength, and fracture toughness \cite{kumar-2020,LOPEZPAMIES2025117520,lopezpamies2026nucleationpropagationbrittlefracture}. Fracture is then governed by a two-fold criterion: cracks may nucleate or grow only where the strength surface has been exceeded, and within those regions their evolution is dictated by the competition between bulk and surface energies. Measured against this standard, the classical variational phase-field fracture (PFF) theory~\cite{francfort-1998,bourdin-2000,bourdin-2008,miehe-2010} has a clear limitation, despite its ability to resolve branching, coalescence, and three-dimensional crack paths without explicit tracking: it contains only two of the three ingredients. In the classical formulation, \emph{strength} is not an independently prescribed input but an outcome of the regularization. The uniaxial tensile strength predicted by classical variational PFF scales as $\sigma_{\mathrm{ts}}\sim\sqrt{\mathcal{G}_c E/l}$, where $\mathcal{G}_c$ is the critical energy release rate (or fracture toughness), $E$ is Young's modulus, and $l$ is the regularization length. Consequently, recovering a prescribed tensile strength requires relating $l$ to the Irwin characteristic length, $l=l_{\mathrm{ch}}=3E\mathcal{G}_{c}/(8\sigma_{ts}^{2})$. Even with this calibration, however, the remaining portions of the multi-axial strength surface are dictated by the underlying energy functional rather than independently prescribed material properties. Tann\'{e} et al.~\cite{tanne-2017} showed that, with an appropriately selected $l$, classical variational models can capture nucleation near stress concentrations. Nevertheless, subsequent studies by Lopez-Pamies et al.~\cite{LOPEZPAMIES2025117520} and Kumar et al.~\cite{kumar-2020} demonstrated that these formulations cannot generally predict fracture nucleation, a limitation that becomes particularly apparent under multi-axial tensile loading~\cite{kamarei-20240ct}.

Kumar et al.~\cite{kumar-2018,kumar-2020} addressed this limitation by introducing the complete PFF model, the phase-field theory to treat elasticity, multi-axial material strength, and fracture toughness as three independent material properties. The formulation incorporates an external driving force, constructed from the prescribed material strength surface, into the phase-field evolution equation, while Larsen et al.~\cite{larsen-2024} subsequently established its underlying variational structure. Its applicability has since been demonstrated across a range of problems, including indentation and notched specimens~\cite{kumar-2022}, the Brazilian test~\cite{kumar-2023}, poker-chip experiments~\cite{kamarei-2024}, tension--compression asymmetry~\cite{LIU2025113170} and thermal shock~\cite{zeng2026completephasefieldfracturemodel,ZENG2025105170}. This body of work provided the foundation for the ``Nine Circles of Elastic Brittle Fracture'' introduced by Kamarei et al.~\cite{kamarei-2025}. The nine challenge problems span strength-controlled nucleation, Griffith-controlled nucleation from large cracks, the transition between these limiting regimes, and subsequent Griffith-type propagation. Using the complete model, Kamarei et al. reproduced all nine problems and demonstrated that classical variational and cohesive-type PFF formulations, both with and without energy splits, fail to capture the full set of responses. However, alternative approaches to incorporating material strength and fracture toughness independently are also recognized. The coupled stress--energy criterion of Leguillon~\cite{LEGUILLON200261}, for instance, requires simultaneous satisfaction of stress and energy conditions for crack initiation. However, its applicability is limited by the absence of a sufficiently general strength description, its inability to predict subsequent crack paths, and the relatively simple geometries considered in its thermo-mechanical applications~\cite{LEGUILLON201594,FARIARICARDO20201513}. Within the phase-field setting, formulations that $\Gamma$-converge to cohesive fracture models can accommodate general convex strength surfaces~\cite{VICENTINI2026106424,bourdin2025variationalapproachfractureincorporating}. Their applications, however, have so far remained largely confined to relatively simple mechanical problems, leaving their performance against the Nine Circles yet to be established~\cite{zeng2026completephasefieldfracturemodel}. More recently, Lopez-Pamies et al.~\cite{lopezpamies2026nucleationpropagationbrittlefracture} examined all nine challenge problems using a sharp constrained-minimization theory of fracture. Nevertheless, to the best of the authors' knowledge, the complete PFF model remains the only phase-field formulation demonstrated to reproduce all nine challenges within a unified framework and without problem-specific modifications~\cite{kamarei-2025}. This capability, however, comes with certain practical limitations. The resulting driving
force is specific to the strength surface: it contains the strength function itself, with its
material parameters replaced by correction terms that depend on the chosen calibration states
and on the regularization length, and that must be recomputed whenever the strength surface changes~\cite{kumar-2020,senthilnathan-2025}. Prior to Chockalingam~\cite{senthilnathan-2025}, explicit expressions were available only for the Drucker--Prager surface~\cite{CHOCKALINGAM2026112108}, so that incorporating a different strength surface required deriving new expressions following the roadmap of Kumar et al.~\cite{kumar-2020}; the general expression subsequently provided in~\cite{senthilnathan-2025} removes this requirement, but requires the material strength surface to be cast in a normalized form that is linear in the calibrated parameters. Very recent incorporation of data-driven strength surfaces has therefore required a network architecture designed to satisfy this requirement, with only the output-layer weights calibrated, together with a least-squares generalization of the calibration~\cite{chockalingam2026machinelearningstrengthsurfaces}. Moreover, for finite $l$ the material strength surface is recovered exactly only at the calibration states, with the remainder recovered asymptotically as $l\searrow0$. For the commonly used two-parameter surfaces, the deviation becomes significant already at $l\approx0.5\,l_{\mathrm{ch}}$ and is largest in the compressive regime unless an additional compression correction is introduced~\cite{kumar-2022,CHOCKALINGAM2026112108,chockalingam2026machinelearningstrengthsurfaces}. The formulation also involves the coefficient $\delta^\varepsilon$, which is determined through numerical calibration; fitted explicit expressions have been provided for the Drucker--Prager surface~\cite{kamarei-2024}, with errors of approximately 5\%--10\%~\cite{KHAYAZ2025111679}, and for the Mohr--Coulomb, Mogi--Coulomb, and 3D Hoek--Brown surfaces~\cite{CHOCKALINGAM2026112108} over an admissible range of regularization lengths, while for data-driven surfaces the calibration is carried out for each regularization length using a single-edge notch benchmark~\cite{chockalingam2026machinelearningstrengthsurfaces}.

The strength-augmented PFF framework~\citep{NASIR2027106044} accomplishes the same objective of independently incorporating elasticity, strength, and fracture toughness through a different
construction. Instead of embedding the strength function in a driving force with calibration-dependent parameter corrections, the framework introduces the strength surface $F(\boldsymbol{\sigma})=0$ as a scalar function within a nucleation microforce, normalized with
respect to the classical propagation microforce, and uses it directly as the criterion for the
fracture nucleation. Consequently, no particular parameterization of $F(\boldsymbol{\sigma})$ and no calibration states are required, and analytical, empirically fitted, and data-driven strength surfaces enter the formulation in the
same manner. In its original form, the nucleation and propagation microforces are blended through a phase-field-dependent switching function, $s(\phi)=1-\phi$. The framework was initially examined through tensile-dominated problems, including propagation from pre-existing cracks, nucleation near geometric stress concentrations, homogeneous strength-controlled nucleation, and the transition between strength- and toughness-controlled fracture. Although these results established its predictive capabilities under tensile loading, two questions remained unanswered. First, whether the framework could retain its predictive capabilities and numerical robustness under multi-axial loading involving substantial compressive stresses. Second, whether it could reproduce the more demanding challenge problems previously addressed only by the complete model, and extend to practical engineering applications beyond conventional fracture benchmarks.

In phase-field fracture models, only the tensile contribution to the elastic strain energy should drive crack growth. Classical variational PFF typically addresses this issue through strain-energy decompositions, including the volumetric--deviatoric split of Amor et al.~\cite{amor-2009}, the spectral split of Miehe et al.~\cite{miehe-2010}, and other decompositions developed for particular failure criteria~\cite{NAVIDTEHRANI2022103555}. De Lorenzis and Maurini~\cite{DeLorenzisMaurini2022}, however, showed that these approaches impose a fixed shape on the resulting multi-axial strength surface. Consequently, once the tensile strength is calibrated, the compressive and shear strengths cannot be adjusted independently. Vicentini et al.~\cite{Vicentini2024} further demonstrated that none of the existing decompositions satisfy all the requirements for accurately describing both nucleation and propagation under multi-axial stress states. This motivated their subsequent cohesive formulation, which incorporates the strength surface through an eigenstrain potential~\cite{VICENTINI2026106424}. Similar limitations have been reported for the Brazilian test, where conventional energy-splitting strategies proved inadequate and required modifications to the crack-driving force~\cite{Bilgen2019}. The complete model also addresses this issue through an additional correction to its external driving force, activated only under compressive volumetric states, $I_1<0$~\cite{kumar-2022}. Thus, accounting for compression in fracture evolution has required additional modifications to several existing formulations. 
In the present strength-augmented formulation \cite{NASIR2027106044}, the corresponding difficulty arises through the phase-field-dependent switching function which governs crack growth by partitioning the local driving force between nucleation and propagation. As soon as $\phi>0$, a fractional $(1-s(\phi))$ of the local driving force is assigned to the propagation microforce, which is driven by the full elastic energy, including its compressive contribution. Crack growth can therefore be driven by compression in exactly the regions where multi-axial problems such as the Brazilian test, indentation, and thermally loaded components develop their largest compressive stresses. Moreover, because the switch depends on the phase field itself, it couples the transition to the very unknown being solved for and adds additional nonlinearity to an already coupled nonlinear system, which can lead to poor nonlinear convergence. What is required instead is a transition that hands over to Griffith-type propagation instantaneously once the strength surface is violated, while barring the compressive energy from the propagation driving force.

In many engineering applications, fracture is driven primarily by internally generated eigenstrains rather than by externally applied loads. In light-water reactors, for example, steep radial temperature gradients in ceramic UO$_2$ fuel pellets generate tensile hoop stresses near the pellet surface and compressive stresses in the interior, leading to radial cracking during the initial power ramp~\cite{jiang-2019,Xiong2024,Gencturk-mpdi}. Similarly, graphite reflector bricks in Very High Temperature Reactors (VHTRs) experience thermal strains together with spatially non-uniform irradiation-induced dimensional changes, which can eventually compromise their structural integrity~\cite{Bratton_2009,spencer_grizzly,ArreguiMena2020}. In both applications, the resulting stress fields are smooth and multi-axial, while cracks initiate in initially intact regions, making an independent description of material strength essential. Existing approaches, including smeared cracking, cohesive zone models, and the extended finite element method (XFEM), generally rely on separately prescribed initiation criteria. For instance, Spencer et al.~\cite{spencer_grizzly} reported considerably different fracture patterns for the same graphite reflector brick when simulated using XFEM and smeared cracking. 

Accordingly, this work advances the strength-augmented PFF framework for fracture under complex loading conditions through three main developments: (1) a new switching mechanism for strength-controlled nucleation and Griffith-type propagation;(2) a modified phase-field microstress to recover the classical framework's crack width;(3) an extension to thermo-mechanical problems involving general eigenstrains. The resulting framework is assessed through the following verification studies and applications:
\begin{itemize}
    \item \textit{Benchmark verification.} The formulation is evaluated against four appropriate challenges from the ``Nine Circles of Elastic Brittle Fracture''~\cite{kamarei-2025}, covering strength-governed nucleation, the transition between strength- and toughness-controlled fracture, and complex crack propagation. 
    \item \textit{Regularization-length independence of material strength surface.} The framework reproduces the prescribed material strength without requiring the regularization length to satisfy $l\ll l_{\mathrm{ch}}$, and thereby reduces the computationally prohibitive cost associated with this requirement.
    \item \textit{Engineering applications.} Its applicability is further demonstrated through the Brazilian test, thermo-mechanical fracture of a UO$_2$ fuel pellet under a transient power history, and three-dimensional fracture of an H-451 graphite reflector brick subjected to thermal and irradiation-induced dimensional changes.
\end{itemize}

The paper is structured as follows. Section~\ref{sec:theory} presents an overview of the strength-augmented PFF framework with proposed theoretical developments. Section~\ref{sec:results} describes the calibration of the correction factor and the challenge problems used for benchmarking. Section~\ref{sec:application} addresses the Brazilian test, the UO$_2$ fuel pellet, and the VHTR graphite reflector brick. Section~\ref{sec:conc} closes with a discussion of the findings, limitations, and directions for future work.

\section{Theory}
\label{sec:theory}

\subsection{Strength-augmented phase-field fracture framework}
\label{subsec:Strength-augmented}

\subsubsection{Classical variational model}
\label{subsubsec:classical_pff}
In this section, we provide a brief overview of the strength-augmented PFF framework. We begin by introducing the classical variational PFF framework \cite{francfort-1998, bourdin-2000, bourdin-2008} and describe how the additive nucleation microforce augments strength by directly incorporating the material strength surface as an independent material property. Furthermore, we highlight the modifications introduced in this work for improved convergence behavior and prediction of specimens under multi-axial compressive loadings.  

\begin{figure}[!htb]
    \centering
\includegraphics[width=1\linewidth]{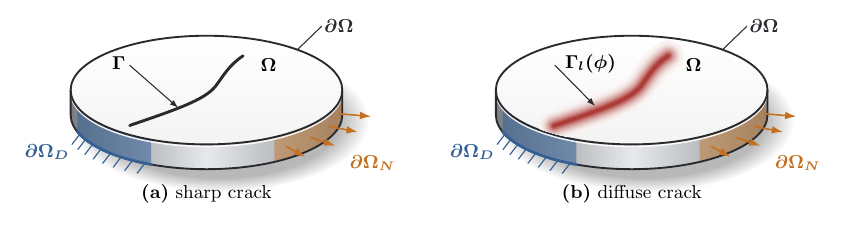}
    \caption{Schematic illustration of the computational domain, boundary, and applied boundary conditions for the representation of sharp and diffusive cracks.} 
    \label{fig:potatos_phase}
\end{figure}

Let $\Omega\subset\mathbb{R}^d$, $d=2,3$, be an open bounded body with boundary partitioned into $\partial\Omega_D$ and $\partial\Omega_N$. A sharp crack occupying a subset $\Gamma\subset\Omega$ is considered, as depicted in Figure~\ref{fig:potatos_phase}(a). In the Griffith framework, fracture is described through the balance between the mechanical energy accumulated in the body and the energetic cost associated with the formation of new crack surfaces. Accordingly, the total potential energy is expressed as

\begin{equation} \label{eq:sharp_functional}
    \mathcal{E}\left(\bm{u},\Gamma\right) = \int_{\Omega} \psi_0\left(\bm{\varepsilon}(\bm{u})\right)\,\mathrm{d}\Omega + \int_{\Gamma} \mathcal{G}_c\,\mathrm{d}\Gamma ,
\end{equation}

where $\bm{u}$ denotes the displacement, $\bm{\varepsilon}(\bm{u})=\bm{\nabla}_s\bm{u}$ is the infinitesimal strain tensor, $\psi_0$ is the elastic energy density of the undamaged solid, and $\mathcal{G}_c$ denotes the critical fracture-energy density.

The geometric discontinuity associated with $\Gamma$ is avoided in the phase-field approach by replacing the sharp interface with a diffusive finite-width fracture zone governed by an internal length scale $l$, as illustrated in Figure~\ref{fig:potatos_phase}(b). This regularization is described by a scalar field $\phi$, with $\phi=0$ identifying the unfractured state and $\phi=1$ corresponding to complete material degradation. The resulting regularized energy functional is

\begin{equation} \label{eq:diffused_functional}
    \mathcal{E}_l\left(\bm{u},\phi\right) = \int_{\Omega} \psi\left(\bm{\varepsilon}(\bm{u}),\phi\right)\,\mathrm{d}\Omega + \int_{\Omega} \mathcal{G}_c \gamma\left(\phi,\bm{\nabla}\phi;l\right) \,\mathrm{d}\Omega ,
\end{equation}

where $\psi$ accounts for the degradation of the elastic response, while $\gamma$ provides the diffuse approximation of the crack-surface energy.

The classical phase-field problem is formulated by seeking the displacement and phase-field distributions that minimize the regularized energy,

\begin{equation} \label{eq:classical_pff_minimization}
    (\bm{u},\phi) = \argmin_{\bm{u},\phi} \mathcal{E}_l\left(\bm{u},\phi\right),
\end{equation}

subject to the prescribed boundary conditions and the crack irreversibility requirement $\dot{\phi}\geq0$. The corresponding variational relations yield

\begin{subequations}
    \label{eq:classical_pff_euler_lagrange}
    \begin{align}
        \bm{\nabla}\cdot\bm{\sigma} = \bm{0}, &\qquad \mathbf{x}\in\Omega, \label{eq:classical_balance} \\
        -\bm{\nabla}\cdot\bm{\xi}+\chi^p \geq 0, \quad \dot{\phi}\geq 0, \quad \left(-\bm{\nabla}\cdot\bm{\xi}+\chi^p\right)\dot{\phi}=0, &\qquad \mathbf{x}\in\Omega. \label{eq:classical_phasefield}
    \end{align}
\end{subequations}

Here, $\bm{\sigma}$ is the Cauchy stress and $\bm{\xi}$ represents the microstress associated with the phase-field gradient. The scalar quantity $\chi^p$ denotes the so-called classical propagation microforce describing the competition between elastic degradation and crack-surface creation \cite{NASIR2027106044}, with

\begin{equation} \label{eq:classical_microforces}
    \bm{\sigma} = \frac{\partial\psi}{\partial\bm{\varepsilon}}, \qquad \bm{\xi} = \mathcal{G}_c \frac{\partial\gamma}{\partial\bm{\nabla}\phi}, \qquad \chi^p = \frac{\partial\psi}{\partial\phi} + \mathcal{G}_c \frac{\partial\gamma}{\partial\phi}.
\end{equation}

The displacement Neumann conditions and the natural boundary condition associated with the phase field are omitted here for conciseness.

\subsubsection{Strength-augmentation}
\label{subsubsec:strength_nucleation}

The classical variational phase-field evolution criterion (propagation microforce $\chi^p$) in \eqref{eq:classical_phasefield} is augmented by the strength-controlled additive nucleation microforce, $\chi^n$. The strength of the material is determined independently by the implicit surface defined by $F(\bm{\sigma})=0$, which serves as the failure envelope, identifying the set of macroscopic multi-axial stresses at which fracture is nucleated when the material is subjected to spatially uniform, monotonically increasing loading \cite{kumar-2020, LOPEZPAMIES2025117520}. While the scalar valued function $F(\bm{\sigma}) \leq 0$ denotes the elastic domain, $F(\bm{\sigma}) > 0$ indicates stress states outside the elastic domain where materials are expected to fail in a brittle specimen. Accordingly, we define the nucleation microforce, $\chi^n$, as

\begin{equation} \label{eq:nucleation_microforce}
    \chi^n(\bm{\sigma}) := c \frac{\chi^p_0}{F_0} F(\bm{\sigma}) - \mathcal{G}_c \frac{\partial\gamma}{\partial\phi},
\end{equation}

where c is a scalar correction factor that recovers Griffith's propagation, and the normalization ratio of the stress-free intact reference state of propagation microforce, $\chi^p_0:= \chi^p(\psi(\bm{\sigma}=\bm{0}),\phi=0)$, to the corresponding value of the strength surface, $F_0:= F(\bm{\sigma}=\bm{0})$, maps the implicit surface into the same functional space as the classical propagation microforce.

 \begin{remark}
It is worth noting that the offset of the Griffith term $\mathcal{G}_c\frac{\partial\gamma}{\partial\phi}$ in the nucleation microforce $\chi^n$ exactly cancels the corresponding term in the propagation microforce $\chi^p$. In addition, the construction requires the stress-free state $F_0$ to lie within the elastic domain of the strength surface, following the commonly adopted sign convention, namely,
\begin{equation}
\label{eq:strength_surface_sign_convention}
\begin{split}
    F(\bm{\sigma}) < 0
    &\quad \text{inside the elastic domain}, \\
    F(\bm{\sigma}) = 0
    &\quad \text{on the strength surface}, \\
    F(\bm{\sigma}) > 0
    &\quad \text{outside the elastic domain}.
\end{split}
\end{equation}
With this convention, violation of the strength surface ($F>0$) results in $\chi^n<0$, thereby driving phase-field evolution. Furthermore, for the AT1 crack-surface density functional adopted in this work, the corresponding stress-free intact reference value of the propagation microforce, $\chi^p_0$, takes the form $\dfrac{3\mathcal{G}_c}{8l}$ (see Equation \eqref{eq:propagation_microforce_constitutive}).
\end{remark}

In order to transition crack evolution from initial strength-controlled nucleation to Griffith-type propagation, we define a switching function, $s(\bm{\sigma}_0)$, given by


\begin{equation}\label{eq:switch}
s(\bm{\sigma}_0) = 
\begin{cases}
    1, & F(\bm{\sigma}_0) \geq 0\,\,\,\text{and}\,\,\,I_1(\bm{\sigma}_0)>0, \\
    0, & \text{otherwise}.
\end{cases}
\end{equation}

where $F(\bm{\sigma}_0)$ is the material strength surface and $I_1(\bm{\sigma}_0)$ is the first invariant of the stress tensor. Explicitly, the strength surface used to determine the switching state is evaluated using the undegraded stress, $\bm{\sigma}_0=\frac{\partial\psi_0}{\partial\bm{\varepsilon}}$, rather than the degraded stress, $\bm{\sigma}$, by the evolving phase field. This distinction is necessary because stress degradation following crack nucleation may cause the strength function evaluated using the degraded stress to fall below the nucleation threshold, even after the criterion has previously been satisfied. Consequently, a switching criterion based on the degraded stress could fail to preserve the activated state and would not, by itself, provide a reliable indication of prior nucleation. Therefore, evaluation of the strength surface using undegraded stress ensures a one-way transition from the nucleation to the propagation regime. However, in practice, the sign of $I_1$ is invariant under stress degradation imposed by a positive scalar degradation function. Therefore, the condition $I_1>0$ can be evaluated using the degraded stress tensor also.

Hence, the effective local microforce is the blend of

\begin{equation} \label{eq:blended_microforce}
    \chi := \chi^n(\bm{\sigma}) + \chi^p_s(\psi,\,\phi, s(\bm{\sigma}_0)) .
\end{equation}
where $\chi^p_s$ is the propagation microforce incorporating the switching function $s(\bm{\sigma}_0)$ that takes the following form

\begin{equation} \label{eq:switching_propagation_microforce}
    \chi^p_s = s(\bm{\sigma}_0)\frac{\partial\psi}{\partial\phi} + \mathcal{G}_c \frac{\partial\gamma}{\partial\phi}.
\end{equation}

Accordingly, we obtain the strength-augmented governing equation with a similar structure to the classical variational framework:
\begin{equation} \label{eq:strength_augmented_phasefield}
    -\bm{\nabla}\cdot\bm{\xi}+\chi \geq 0, \quad \dot{\phi}\geq 0, \quad \left(-\bm{\nabla}\cdot\bm{\xi}+\chi\right)\dot{\phi}=0, \qquad \mathbf{x}\in\Omega. 
\end{equation}

\begin{remark}

The effective local microforce in \eqref{eq:blended_microforce} differs from that proposed in \cite{NASIR2027106044} primarily in the choice of switching function. Here, rather than employing the phase-field-dependent linear switching function $s(\phi)=(1-\phi)$, we adopt a strength-surface-dependent binary switching function $s(\bm{\sigma}_0)$ to enable an instantaneous transition to the Griffith-type propagation regime immediately following strength-controlled nucleation. This choice is motivated by two considerations. Firstly, the instantaneous transition facilitates the loss of stability required for crack localization from an initially spatially near-homogeneous nucleation state through the sudden influx of strain energy driving crack propagation. However, the additional criterion $I_1>0$ prevents compressive strain energy from spuriously contributing to crack propagation following nucleation. Secondly, this choice alleviates the numerical intractability associated with incorporating a phase-field-dependent switching function $s(\phi)=(1-\phi)$, which introduces additional nonlinearity into the governing equations. Consequently, after nucleation, neither the strength surface is switched off nor the Griffith's cost of fracture set by the $\mathcal{G}_c \frac{\partial\gamma}{\partial\phi}$ term is reintroduced. This is because the strength surface self-extinguishes to its stress-free reference state $F_0$ through its evaluation by the degraded stress states, while Griffith's cost of fracture is recovered through a properly calibrated correction factor $c$. Prior to nucleation, the Griffith type propagation microforce $\chi^p$ is turned off by the switching function $s(\bm{\sigma}_0)$ and an offset of Griffith's term $\mathcal{G}_c \frac{\partial\gamma}{\partial\phi}$ in the nucleation microforce $\chi^n$. Therefore, before crossing the strength surface, we have $s(\bm{\sigma}_0)=0$ and $\nabla\phi=0$, and consequently the phase-field microstress satisfies $\bm{\xi}=0$. Accordingly, the local evolution equation in \eqref{eq:strength_augmented_phasefield} reduces to
\begin{equation*}
    c \frac{\chi^p_0}{F_0} F(\bm{\sigma}) \geq 0,
    \qquad
    \dot{\phi} \geq 0,
    \qquad
    c \frac{\chi^p_0}{F_0} F(\bm{\sigma})\dot{\phi}=0,
\end{equation*}
thereby recovering the exact strength-controlled nucleation formulation presented in \cite{NASIR2027106044}.

\end{remark}

\begin{remark}
The $I_1>0$ constraint of the switching function $s(\bm{\sigma}_0)$ governs only the contribution of elastic energy to damage evolution; it does not enforce irreversibility or contact. During unloading, numerical investigations indicate that the switch near the crack tip typically deactivates as the stress returns inside the strength surface, before $I_1$ changes sign. The developed crack remains intact through the irreversibility constraints. In contrast, sub-threshold regions of the already nucleated process zone may recover irrespective of the switch state, as a consequence of the relaxed irreversibility condition (see the relaxed irreversibility treatment discussed in \cite{kumar-2020,kamarei-2024}, and the effect of stress relaxation in Section \ref{subsec:UO2_pellet}). Upon reloading, the process zone develops again, and crack propagation resumes from the same tip with unchanged fracture toughness.

Under compression, the $I_1$ restriction becomes relevant only after the strength surface is reached. It then prevents elastic energy from driving further damage, leaving the strength contribution to govern the evolution. Consequently, compression-dominated nucleation initially produces a diffuse, strength-driven damage band, which localizes into a sharp crack only when the stress state becomes tensile in the mean ($I_1>0$) (see the discussion on Brazilian disk rupture in Section \ref{subsec:brazilian}). This is consistent with the interpretation of strength-surface violation under $I_1<0$ as the onset of crushing-type inelastic deformation. Finally, the switching mechanism neither enforces non-interpenetration nor guarantees a crack-like response under compression. These features depend on the adopted energy decomposition and constitute a separate, unresolved issue for regularized fracture models \cite{KHAYAZ2025111679}, which lies beyond the scope of the present work.
\end{remark}

\subsubsection{Constitutive choices}
\label{subsubsubsec:constitutive_choices}

To proceed with the numerical investigations, we next instantiate the general framework with a particular set of constitutive relations. These assumptions serve only to define the specific strength-augmented phase-field fracture model employed in the simulations and are not inherent to the underlying formulation. 

The material is assumed to obey isotropic linear elasticity in the small-strain regime. In addition, the elastic contribution is degraded through the phase-field-dependent degradation function $g(\phi)$, while the crack regularization is described by a standard AT1 crack-surface density functional. Specifically, we take
\begin{subequations}
    \begin{align}
        \psi(\bm{\varepsilon},\phi) &= g(\phi)\psi_0(\bm{\varepsilon}), \label{eq:strain_energy} \\
        g(\phi) &= (1-\phi)^2, \\
        \psi_0(\bm{\varepsilon}) &= \frac{1}{2}K\left(\tr\bm{\varepsilon}\right)^2
        + \mu\,\dev\bm{\varepsilon}:\dev\bm{\varepsilon}, \\
        \gamma(\phi,\bm{\nabla}\phi;l) &= \frac{3}{8l}
        \left(
        \phi + l^2\bm{\nabla}\phi\cdot\bm{\nabla}\phi
        \right).
    \end{align}
\end{subequations}
Here, $K$ and $\mu$ denote the bulk and shear moduli, respectively. The above specification directly yields the corresponding constitutive responses for the macroscopic stress, the phase-field microstress, and the propagation microforce with the switching function $s(\bm{\sigma}_0)$ as
\begin{subequations}
    \label{eq:constitutive_responses}
    \begin{align}
        \bm{\sigma}
        &= (1-\phi)^2
        \left[
        K\left(\tr\bm{\varepsilon}\right)\bm{I}
        + 2\mu\,\dev\bm{\varepsilon}
        \right], \label{eq:stress_constitutive} \\
        \bm{\xi}
        &= \frac{3\mathcal{G}_c l}{4}\bm{\nabla}\phi,
        \label{eq:microstress_constitutive} \\
        \chi^p_s
        &= -2(1-\phi)s(\bm{\sigma}_0)\psi_0(\bm{\varepsilon})
        + \frac{3\mathcal{G}_c}{8l}.
        \label{eq:propagation_microforce_constitutive}
    \end{align}
\end{subequations}

In addition, while the strength-augmented formulation supports any arbitrary admissible strength surface, we adopt a Drucker-Prager \cite{drucker-1952} type strength surface throughout this work since the failure envelope of brittle materials can be fairly approximated with this type of strength surface \cite{kumar-2020, LOPEZPAMIES2025117520}. 

\begin{equation} \label{eq:dp_strength_function}
    F(\bm{\sigma}) = \sqrt{J_2} + \beta I_1 - k, \quad \beta = \frac{\sigma_{\mathrm{cs}}-\sigma_{\mathrm{ts}}}{\sqrt{3}\left(\sigma_{\mathrm{cs}}+\sigma_{\mathrm{ts}}\right)}, \quad k = \frac{2\sigma_{\mathrm{cs}}\sigma_{\mathrm{ts}}}{\sqrt{3}\left(\sigma_{\mathrm{cs}}+\sigma_{\mathrm{ts}}\right)}.
\end{equation}
Here, $I_1$ and $J_2$ are respectively the first invariant of stress and the second invariant of the deviatoric stress; $\sigma_{\mathrm{ts}}$ and $\sigma_{\mathrm{cs}}$ are the uniaxial tensile and compressive strengths of the materials.

\subsubsection{1-D solution of the strength-augmented PFF equation and modified microstress}
\label{subsubsec:1D_solve}
Having laid out the constitutive relations for this work in the preceding section, we are in a position to work out the solution of the strength-augmented PFF evolution equation. Therefore, during the active fracture evolution when $\dot{\phi}>0$, the strength-augmented phase-field fracture residual is given by

\begin{equation}\label{eq:str-aug_pff_residual}
    -\frac{3\mathcal{G}_c l}{4}\bm{\Delta}\phi-2(1-\phi)s(\bm{\sigma}_0)\psi_0(\bm{\varepsilon})+c \frac{\chi^p_0}{F_0} F(\bm{\sigma})=0
\end{equation}

Now, let us consider a 1-D bar of length $2L$ with $x\in[-L,\, L]$ under uniaxial tension, which has been severed in the middle, and the crack is centered at $x=0$, with $\phi(0)=1$ there (full local separation). Additionally, let $w>0$ be the half-width beyond which $\phi\equiv0$. For the fully severed bar, the stress vanishes everywhere, such that $F(\bm{\sigma})=F_0$ and $\psi_0(\bm{\varepsilon})=0$ throughout the bar. The elastic term also vanishes over the entire crack band, and Equation \eqref{eq:str-aug_pff_residual} reduces to

\begin{equation}\label{eq:reduced_str-aug_pff_residual}
    \frac{3\mathcal{G}_c l}{4}\frac{d^2\phi}{dx^2}=c \frac{3\mathcal{G}_c}{8l} \quad (\because \chi^p_0=\frac{3\mathcal{G}_c}{8l}), \qquad |x|<w.
\end{equation}

The solution is obtained subject to the following boundary conditions

\begin{equation}
    \phi(0)=1, \qquad \phi(\pm w)=0, \qquad \frac{d\phi}{dx}(\pm w)=0.
\end{equation}

Consequently, the solution of \eqref{eq:reduced_str-aug_pff_residual} reads,

\begin{equation}\label{eq:reduced_str-aug_pff_residual_sol}
    \phi(x) = \left(1-\frac{|x|}{w}\right)^2 \quad \text{where} \quad w = \frac{2l}{\sqrt{c}}
\end{equation}

\begin{figure}[!htb]
    \centering
\includegraphics[width=1\linewidth]{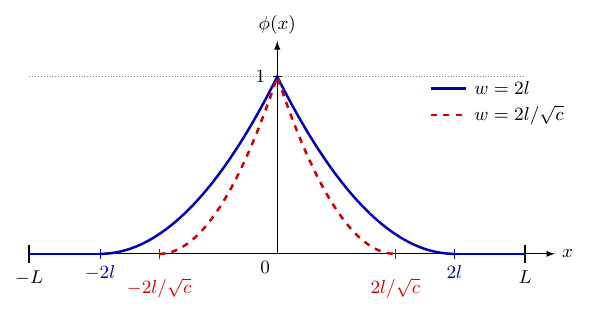}
    \caption{Schematic diagram comparing the phase-field solution $\phi(x)$ of the strength-augmented formulation to the classical variational framework for crack originating at the middle of a 1-D bar of 2L length under uniaxial tension.} 
    \label{fig:crack_profile}
\end{figure}

It is evident from \eqref{eq:reduced_str-aug_pff_residual_sol} that, compared to the classical variational framework, the correction factor $c$ modifies the half-width of the strength-augmented formulation by a factor of $1/\sqrt{c}$, resulting in a narrower damage band. The schematic diagram presented in Figure \ref{fig:crack_profile} compares the solution resulting from both formulations for the 1-D bar. Therefore, to recover the crack profile consistent with the classical framework, we modify the phase-field microstress henceforth,

\begin{equation}\label{eq:modified_microstress}
     \bm{\xi}^{mod}
        = \frac{3c\mathcal{G}_c l}{4}\bm{\nabla}\phi,
\end{equation}

\subsection{Thermo-mechanical strength-augmented PFF problem}
\label{subsec:coupled_prob}

Here, we describe the thermally induced problems considered in the fracture simulations presented in this work. In addition to the displacement field, $\bm{u}(\mathbf{x},\,t)$, and the phase field, $\phi(\mathbf{x},\,t)$, introduced in the previous section, we consider the temperature field, $T(\mathbf{x},\,t)$, to account for the thermal loading applied to the specimens.

Along with the prescribed mechanical boundary conditions, we assume that the Dirichlet, $\partial\Omega_D$, and Neumann, $\partial\Omega_N$, boundaries of the open bounded domain $\Omega$, depicted in Figure~\ref{fig:potatos_phase}, may also prescribe the thermal boundary conditions $T=\bar{T}$ and $q=\bar{q}$, respectively. Under the small-strain assumption, with the total strain given by $\bm{\varepsilon}(\bm{u})=\bm{\nabla}_s\bm{u}$ as defined previously, the mechanical strain $\bm{\varepsilon}_m$ is expressed as the difference between the total strain and the thermally induced strain,
\begin{equation}\label{eq:mech_strain}
    \bm{\varepsilon}_m = \bm{\varepsilon} - \bm{\varepsilon}_T,
\end{equation}
where $\bm{\varepsilon}_T$ denotes the thermal strain resulting from the applied thermal loading. For an isotropic material, this strain is determined by the coefficient of thermal expansion (CTE), $\alpha$, and the temperature difference between the current state, $T(\mathbf{x},\,t)$, and the reference stress-free temperature, $\widetilde{T}$, such that
\begin{equation}\label{eq:thermal_strain}
    \bm{\varepsilon}_T
    = \alpha\left(T(\mathbf{x},\,t)-\widetilde{T}\right)\bm{I},
\end{equation}
where $\bm{I}$ is the second-order identity tensor.

The temperature field $T(\mathbf{x},\,t)$ evolves over the time interval $t\in[0,\,\tau]$ according to the heat conduction equation
\begin{equation}\label{eq:heat_conduction}
    \rho C_p \frac{\partial T}{\partial t}
    = \nabla\cdot\left(\bm{\kappa}\nabla T\right)+Q,
\end{equation}
where $\rho$ is the material density, $C_p$ is the specific heat capacity, $\bm{\kappa}$ is the thermal conductivity tensor, and $Q$ denotes the volumetric heat source. The corresponding heat flux density is given by Fourier's law,
\begin{equation}\label{eq:heat_flux_density}
    \bm{q} = -\bm{\kappa}\nabla T.
\end{equation}
The resulting thermo-mechanical strength-augmented phase-field fracture model is summarized in Box~\ref{box:pff_thermech}.

\begin{modelbox}[label=box:pff_thermech]{Thermo-mechanical strength-augmented phase-field fracture model}
\small
\textbf{Primary fields:}
\begin{align*}
  &\bm{u}(\mathbf{x},t) && \text{displacement} \\
  &\phi(\mathbf{x},t)\in[0,1] && \text{phase field ($\phi=0$ intact, $\phi=1$ fully fractured)} \\
  &T(\mathbf{x},t) && \text{temperature}
\end{align*}
 
\textbf{Kinematics:}
\begin{align*}
  \bm{\varepsilon} &= \bm{\nabla}_s\bm{u} \\
  \bm{\varepsilon}_T &= \alpha\left(T-\widetilde{T}\right)\bm{I} \\
  \bm{\varepsilon}_m &= \bm{\varepsilon}-\bm{\varepsilon}_T
\end{align*}
 
\textbf{Governing equations} (for $\mathbf{x}\in\Omega$, $t\in[0,\tau]$):
\begin{align*}
  &\bm{\nabla}\cdot\bm{\sigma} = \bm{0} \\
  &-\bm{\nabla}\cdot\bm{\xi}^{mod}+\chi \geq 0 \quad \dot{\phi}\geq 0 \quad \left(-\bm{\nabla}\cdot\bm{\xi}^{mod}+\chi\right)\dot{\phi}=0 \\
  &\rho C_p\,\frac{\partial T}{\partial t} = \bm{\nabla}\cdot\left(\bm{\kappa}\bm{\nabla}T\right)+Q
\end{align*}
 
\textbf{Constitutive choices:}
\begin{align*}
  \psi_0(\bm{\varepsilon}_m) &= \tfrac{1}{2}K\left(\tr\bm{\varepsilon}_m\right)^2 + \mu\,\dev\bm{\varepsilon}_m:\dev\bm{\varepsilon}_m \\
  g(\phi) &= (1-\phi)^2 \\
  \gamma(\phi,\bm{\nabla}\phi;l) &= \frac{3}{8l}\left(\phi + l^2\,\bm{\nabla}\phi\cdot\bm{\nabla}\phi\right) \\
  \bm{\sigma} &= (1-\phi)^2\left[K\left(\tr\bm{\varepsilon}_m\right)\bm{I} + 2\mu\,\dev\bm{\varepsilon}_m\right] \\
  \bm{\xi}^{mod} &= \frac{3c\,\mathcal{G}_c\,l}{4}\,\bm{\nabla}\phi \\
  \chi &= \chi^n(\bm{\sigma}) + \chi^p_s(\psi,\phi,s(\bm{\sigma}_0)) \\
  \chi^n &= c\,\frac{\chi^p_0}{F_0}\,F(\bm{\sigma}) - \frac{3\mathcal{G}_c}{8l} \\
  \chi^p_s &= -2(1-\phi)\,s(\bm{\sigma}_0)\,\psi_0(\bm{\varepsilon}_m) + \frac{3\mathcal{G}_c}{8l} \\
  s(\bm{\sigma}_0) &= 
  \begin{cases}
    1, & F(\bm{\sigma}_0) \geq 0\,\,\,\text{and}\,\,\,I_1(\bm{\sigma}_0)>0, \\
    0, & \text{otherwise}.
  \end{cases} \\
  F(\bm{\sigma}) &= \sqrt{J_2} + \beta I_1 - k \\
  \bm{q} &= -\bm{\kappa}\bm{\nabla}T
\end{align*}
 
\textbf{Boundary conditions:}
\begin{align*}
  \bm{u} &= \bar{\bm{u}} \ \text{on } \partial\Omega_D^{u}, &
  \bm{\sigma}\cdot\bm{n} &= \bar{\bm{t}} \ \text{on } \partial\Omega_N^{u}, \\
  T &= \bar{T} \ \text{on } \partial\Omega_D^{T}, &
  \bm{q}\cdot\bm{n} &= \bar{q} \ \text{on } \partial\Omega_N^{T}, \\
  \bm{q}\cdot\bm{n} &= h_*\,(T - T_{r}) \ \text{on } \partial\Omega_R^{T}, &
  \bm{\nabla}\phi\cdot\bm{n} &= 0 \ \text{on } \partial\Omega.
\end{align*}
\end{modelbox}

The mechanical ($\partial\Omega_D^u$, $\partial\Omega_N^u$) and thermal ($\partial\Omega_D^T$, $\partial\Omega_N^T$, $\partial\Omega_R^T$) partitions of $\partial\Omega$ are independent. $\partial\Omega_R^T$ denotes the part of the boundary on which a Robin (mixed) thermal condition is prescribed. On $\partial\Omega_R^T$, $h_*$ is the convective heat-transfer coefficient and $T_r$ a specified reference temperature.

\section{Benchmark simulations and challenge problems}
\label{sec:results}

In this section, the resulting strength-augmented framework with the proposed switching mechanism is verified through simulations of benchmark cases and challenge problems from the literature. In addition to fracture propagation, these cases are carefully selected to assess the proposed formulation's ability to predict fracture when nucleation is governed primarily by strength, Griffith-type competition, or a combination of both. Four relevant challenge problems from the so-called ``Nine Circles of Elastic Brittle Fracture'' \cite{kamarei-2025, lopezpamies2026nucleationpropagationbrittlefracture} are considered, along with a crack-propagation benchmark based on a surfing boundary condition. The material properties of all materials examined in this work are summarized in Table~\ref{table:mat_prop}. To avoid premature restrictions on crack evolution, we adopt the irreversibility treatment discussed in \cite{kumar-2020} throughout this work. The constraint is activated once the phase field reaches $\phi=0.95$, after which $\phi$ is required to remain non-decreasing throughout the subsequent evolution.

\begin{table}[htb]
    \centering
    \footnotesize
    \renewcommand{\arraystretch}{1.15}
    \setlength{\tabcolsep}{3pt}
    \caption{Material properties used in the numerical studies.}
    \label{table:mat_prop}
    \begin{tabularx}{\linewidth}{>{\raggedright\arraybackslash}p{0.2\linewidth} *{6}{>{\centering\arraybackslash}X}}
        \toprule
        \textbf{Material}
        & \textbf{Critical energy release rate, $\mathcal{G}_c$ (N/m)}
        & \textbf{Tensile strength, $\sigma_{\mathrm{ts}}$ (MPa)}
        & \textbf{Young's modulus, $E$ (GPa)}
        & \textbf{Poisson's ratio, $\nu$}
        & \textbf{Compressive strength, $\sigma_{\mathrm{cs}}$ (MPa)}
        & \textbf{Strength ratio, $\sigma_{\mathrm{cs}}/\sigma_{\mathrm{ts}}$} \\
        \midrule
        Graphite \cite{kumar-2020}                                  & 91   & 27  & 9.8 & 0.13  & 77   & 2.85 \\ \addlinespace
        Soda-lime glass \cite{kamarei-2025}                           & 10   & 40  & 70  & 0.22  & 1000 & 25   \\ \addlinespace
        Brazilian disk material \cite{kumar-2023}                   & 1000 & 50  & 100 & 0.2   & 1000 & 20   \\  \addlinespace
        UO$_2$ \cite{jiang-2019,Xiong2024}  & 17.6 & 60  & 200 & 0.345 & 900  & 15   \\ \addlinespace
        H-451 Graphite \cite{spencer_grizzly,Bratton_2009,Graphite_design_handbook}   & 284.3 & 15  & 7.8 & 0.12 & 60  & 4   \\ \addlinespace
        \bottomrule
    \end{tabularx}
\end{table}

\subsection{Correction-factor calibration with surfing boundary problem}
\label{subsec:surfing_boundary_calibration}

Here, we calibrate the correction factor $c$ in \eqref{eq:nucleation_microforce}, which controls the relative scale of the strength-controlled nucleation microforce to recover the Griffith's cost of fracture. Being a multiplicative correction factor to an implicit surface, this correction factor certainly keeps the nucleation threshold unaltered, while reproducing the correct Griffith-type behavior when propagating from a pre-existing large crack. Such a correction factor can be easily calibrated using different methodologies. For example, one can calibrate the correction $c$ for a material and for a particular phase-field regularization length, $l$, by simulating any choice of Boundary-value problem with a large crack and matching the critical stress with the LEFM solution, which aligns well with Griffith's criterion for fracture originating from large cracks. On the other hand, one can also determine the correction factor by simulating a surfing boundary problem introduced by Hossain et al.~\cite{hossain-2014} for which the value of $\dfrac{J}{\mathcal{G}_c}=1$ is recovered. Here, $J$ is the configurational energy release rate. Similar to \cite{NASIR2027106044}, we adopted the second approach in this exposition. 

\begin{figure}[htbp!]
    \centering
    \begin{subfigure}[b]{0.49\textwidth}
        \centering
        \includegraphics[width=\textwidth]{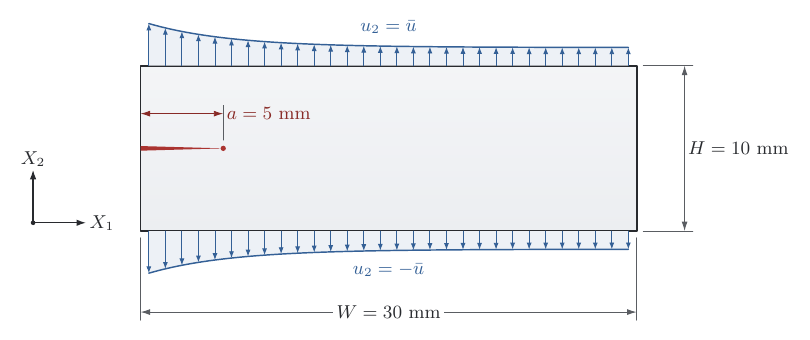}
        \caption{Geometry and boundary conditions}
        \label{fig:sbp_graphite_geo}
    \end{subfigure}
    \begin{subfigure}[b]{0.50\textwidth}
        \centering
        \includegraphics[width=\textwidth,trim=15cm 11cm 15cm 10cm,clip]{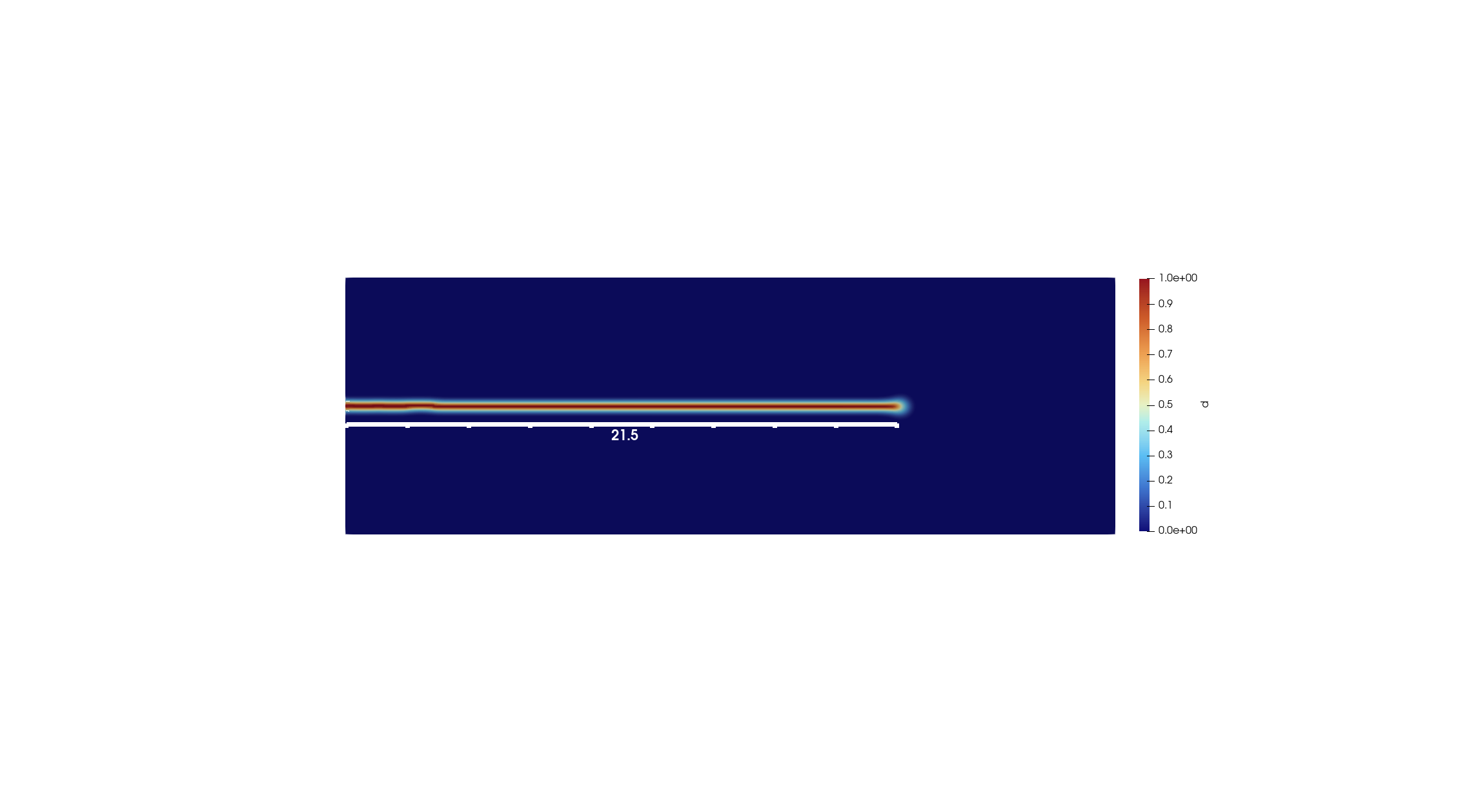}
        \caption{Crack propagation up to 21.50 mm at $t=1$ for $l=0.20$ mm}
        \label{fig:sbp_graphite_t1}
    \end{subfigure}
    
    \vspace{1.5em}
    
    \begin{subfigure}[b]{0.80\textwidth}
        \centering
        \includegraphics[width=\textwidth]{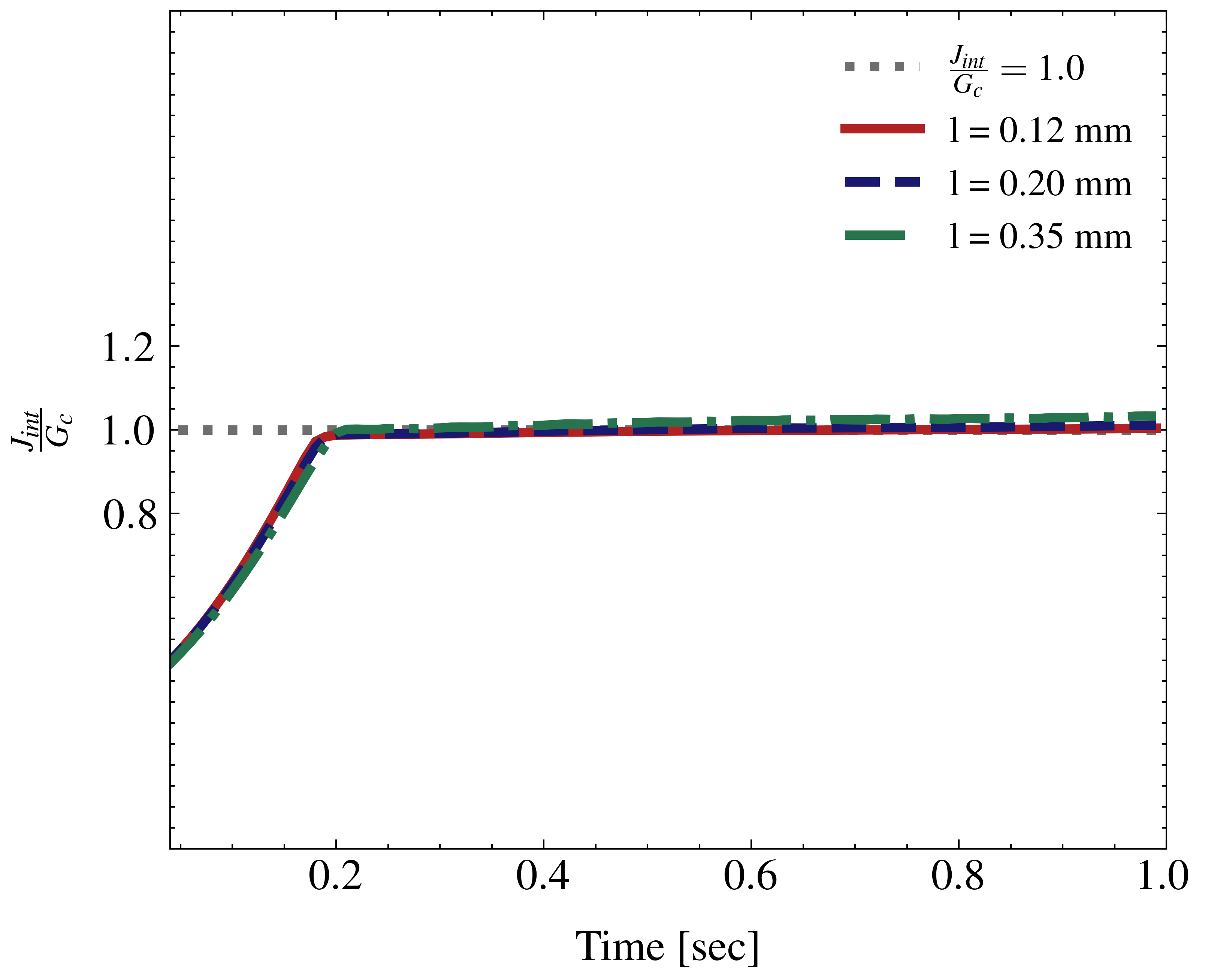}
        \caption{Graphite}
        \label{fig:Jint_Gc_graphite}
    \end{subfigure}
    
    \caption{Single-edge-notched specimen of graphite subjected to tensile loading via a surfing boundary condition: (a) specimen with an initial crack of length $a=5$ mm and prescribed displacement $\bar{u}$ along the top and bottom boundaries; (b) evolution of the phase-field illustrating crack propagation in graphite up to $t=1$, reaching a crack length of $21.50$ mm for $l=0.20$ mm; (c) $J/\mathcal{G}_c$ for all regularization lengths, $l$ with corresponding calibrated correction factors $c$ for graphite.}
    \label{fig:sbp_graphite}
\end{figure}

Consequently, a long strip of a single-edged notch specimen of the materials used in this work was simulated for a chosen regularization length using the strength-augmented formulation. For a properly calibrated $c$, the resulting fracture response was evaluated against the reference energy-balance condition of the AT1 phase-field model, for which the normalized $J$-integral is expected to satisfy $J/\mathcal{G}_c=1$ under steady crack propagation. All simulations were performed under the plane-stress assumption. The specimen geometry for graphite is shown in Fig. \ref{fig:sbp_graphite_geo}. The computational domain is a two-dimensional rectangle measuring $30$ mm in width and $10$ mm in height, with a pre-existing edge crack of length $5$ mm extending inward from the left boundary. This configuration provides a controlled setting in which to examine the evolution of the fracture field and assess the consistency of the predicted energy release with the prescribed material fracture toughness. To adequately resolve the spatial variations of the phase field within the regularization zone, a uniform mesh size of $h=l/5$ was adopted for all calibration simulations. The "surfing boundary" condition introduced by Hossain et al.~\cite{hossain-2014} is given by

$$u_2(\bm{x},\,t)=\bar{u}(x_1-Vt,\,x_2)$$

where $u_2$ denotes the displacement component along the $X_2$-axis, $\mathbf{x}=(x_1,x_2)$ is the spatial position, and $t$ is time. The resulting boundary displacement field follows the mode-I asymptotic elastic solution for a crack propagating in an infinite medium, adapted from the formulation proposed by \cite{hossain-2014}.  The displacement profile reads,

\begin{align} \label{eq:surfing_boundary_profile}
    \bar{u}(x_1,x_2) &= \frac{(1+\nu)\sqrt{\mathcal{G}_c}}{\sqrt{2\pi E}}\, r^{1/2}
    \left[ \frac{3-\nu}{1+\nu} - \cos\theta \right] \sin\frac{\theta}{2},
\end{align}
where $(r,\theta)$ are the polar coordinates of the point $(x_1,x_2)$, defined by
$r = \sqrt{x_1^2 + x_2^2}$ and
$\cos\theta = x_1/r$, $\sin\theta = x_2/r$, with $\theta \in (-\pi, \pi]$. The material parameters enter the prescribed field through the plane-stress mode-I solution, with the fracture toughness setting the amplitude of the applied displacement profile. The dependence on $x_1-Vt$ translates the loading field at the prescribed velocity $V$, allowing the crack to propagate under a moving, spatially varying displacement field. Finally, the displacement component along the $X_1$-axis was constrained at one corner of the specimen to eliminate rigid-body translation without introducing additional constraints along that direction.

The correction factor $c$ is calibrated within $1\%$ of the expected value of $J/\mathcal{G}_c=1$ since the normalized $J$-integrals are not uncommon to vary within $4\%$ of $1$ in the classical variational model (AT1) \cite{NASIR2027106044}. Moreover, once calibrated in a sufficiently converged mesh ($h=l/5$ in this work), the mesh dependence of $c$ is similar to the fracture toughness $\mathcal{G}_c$ of the classical framework \cite{bourdin-2008}. Table~\ref{table:calibrated_c} lists the calibrated values of $c$ which are used throughout this work.

\begin{table}[htbp!]
    \small
    \centering
    \caption{Calibrated correction factors for materials and regularization lengths used in this work.}
    \label{table:calibrated_c}
    \begin{tabular}{l c c}
    \toprule
    \textbf{Material} & \textbf{\makecell{Regularization length, $l$\\(mm)}} & \textbf{Correction factor, $c$} \\
    \midrule
    Graphite        & 0.35  & 1.34 \\
                    & 0.20  & 1.60 \\
                    & 0.12  & 1.95 \\ \addlinespace
    Soda-lime glass & 0.16  & 1.35 \\
                    & 0.08  & 1.70 \\
                    & 0.016 & 3.83 \\ \addlinespace
    Brazilian disk material & 1.25 & 2.76 \\ \addlinespace
    UO$_2$   & 0.1   & 2.20 \\ \addlinespace
    H-451 graphite  & 4.0   & 1.61 \\
    \bottomrule
    \end{tabular}
\end{table}

Figures \ref{fig:sbp_graphite_t1} and \ref{fig:Jint_Gc_graphite} present the calibrated surfing-boundary simulations for graphite. In Figure \ref{fig:sbp_graphite_t1}, the crack has propagated to a length of 21.50 mm at \(t=1\), consistent with the crack length reported in the literature \cite{kumar-2020}. The normalized \(J\)-integral, \(J/\mathcal{G}_c\), obtained using the calibrated correction factor \(c\), is also in agreement with the expected value of 1 for the AT1 model, as shown in Figure \ref{fig:Jint_Gc_graphite}. These results demonstrate that the strength-augmented PFF framework, combined with the proposed switching mechanism and a properly calibrated correction factor \(c\), recovers Griffith-type fracture propagation behavior when crack nucleation occurs from a pre-existing large crack.

\subsection{Uniaxial tension test}
\label{subsec:uniaxial_soda-lime}

Next, we consider the scenario in which crack nucleation is governed purely by the uniaxial strength of the material. To demonstrate this, we consider the first challenge problem introduced by Kamarei et al.~\cite{kamarei-2025} to assess the feasibility of computational models for fracture simulation---the uniaxial tensile test. Although the uniaxial tensile test is one of the most common strength tests, it is among the most challenging to simulate when nucleation is concerned. This is because the test is typically performed over the gauge length of a circular specimen without any pre-existing notches or geometric irregularities. As the specimen is pulled outward, the absence of such features results in a nearly homogeneous tensile stress state, with no distinct stress concentration points. Consequently, a computational model must be capable of capturing crack nucleation under a uniform stress state. Here, we compare the predictions of the proposed strength-augmented PFF framework to the expected uniaxial strength of graphite using similar specimen dimensions and boundary conditions found in Kamarei et al.~\cite{kamarei-2025}.

\begin{figure}[htbp!]
    \centering
    \begin{subfigure}[t]{0.49\textwidth}
        \centering
        \includegraphics[width=\textwidth]{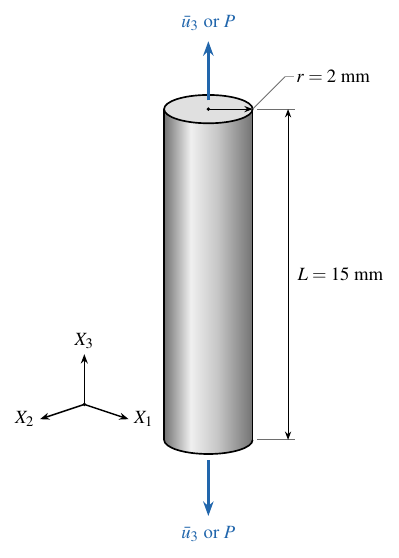}
        \caption{Geometry and boundary conditions}
        \label{fig:uniax_graphite_geo}
    \end{subfigure}
    \hfill
    \begin{subfigure}[t]{0.49\textwidth}
        \centering
        \includegraphics[width=\textwidth,trim=20cm 0cm 20cm 0cm,clip]{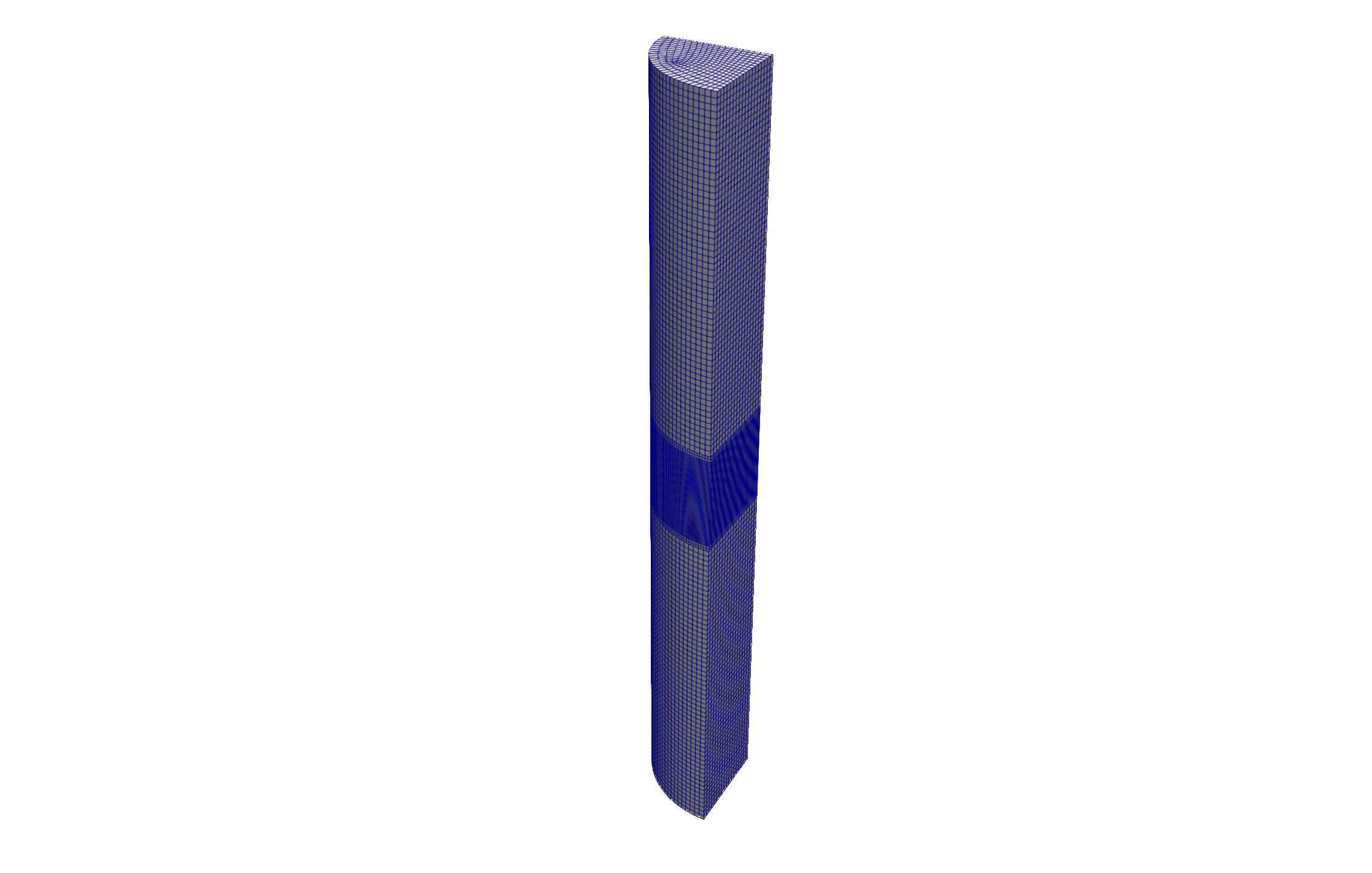}
        \caption{Quarter-cylinder FE model}
        \label{fig:uniax_fe_model}
    \end{subfigure}
    \hfill
    
    \vspace{1.2em}

    \caption{Computational setup for the tensile loading of a cylindrical Graphite specimen: (a) test configuration, including the gauge dimensions ($L=15$ mm and $r=2$ mm) and loading conditions; (b) reduced quarter-cylinder three-dimensional finite element domain obtained by exploiting symmetry about the $\textit{$\bm{X_1X_3}$}$ and $\textit{$\bm{X_2X_3}$}$ planes.}
    \label{fig:uniax_tension}
\end{figure}

The Graphite tensile specimen consists of a circular section with a gauge length of $L=15$ mm and a radius of $r=2$ mm. The specimen is pulled at either end by prescribing a displacement $\bar{u}_3$ or applying a force $P$. The specimen geometry and applied boundary conditions are shown in Figure \ref{fig:uniax_graphite_geo}, with the coordinate axes indicated. Under the applied displacement $\bar{u}_3$, the circular section experiences a homogeneous uniaxial strain of $\frac{2\bar{u}_3}{L}$ and a corresponding homogeneous uniaxial stress, $\sigma_{33}=\frac{P}{\pi r^2}$, along the \textit{$\bm{X_3}$} direction. Assuming transverse displacements of $u_1=u_2=-u_t$ due to Poisson's effect, the strain and stress tensors are given by
\begin{equation}
    \bm{\varepsilon}= \begin{bmatrix} 
-\frac{u_t}{r} & 0 & 0 \\ 
0 & -\frac{u_t}{r} & 0 \\ 
0 & 0 & \frac{2\bar{u}_3}{L}
\end{bmatrix}
\end{equation}
and
\begin{equation}
    \bm{\sigma}= \begin{bmatrix} 
0 & 0 & 0 \\ 
0 & 0 & 0 \\ 
0 & 0 & E\frac{2\bar{u}_3}{L}
\end{bmatrix}.
\end{equation}
Under monotonically increasing loading, these uniform stress and strain fields persist throughout the domain and increase until the stress reaches the material's tensile strength, $\sigma_{ts}$, and the strength criterion is violated. At this point, a crack nucleates and may propagate rapidly, resulting in brittle failure of the tensile specimen. In an actual material, however, the strength is neither perfectly uniform nor governed by an ideally smooth criterion. Microscopic cracks, voids, manufacturing defects, and environmental effects introduce local variations in material strength. Therefore, even under nominally uniform tensile stress, the strength criterion is first violated at an inherent weak point, making crack nucleation a stochastic process. Nevertheless, the resulting fracture path is expected to remain perpendicular to the axis of the applied loading.

\begin{figure}[htbp!]
    \centering
    \begin{subfigure}[t]{0.80\textwidth}
        \centering
        \includegraphics[width=\textwidth]{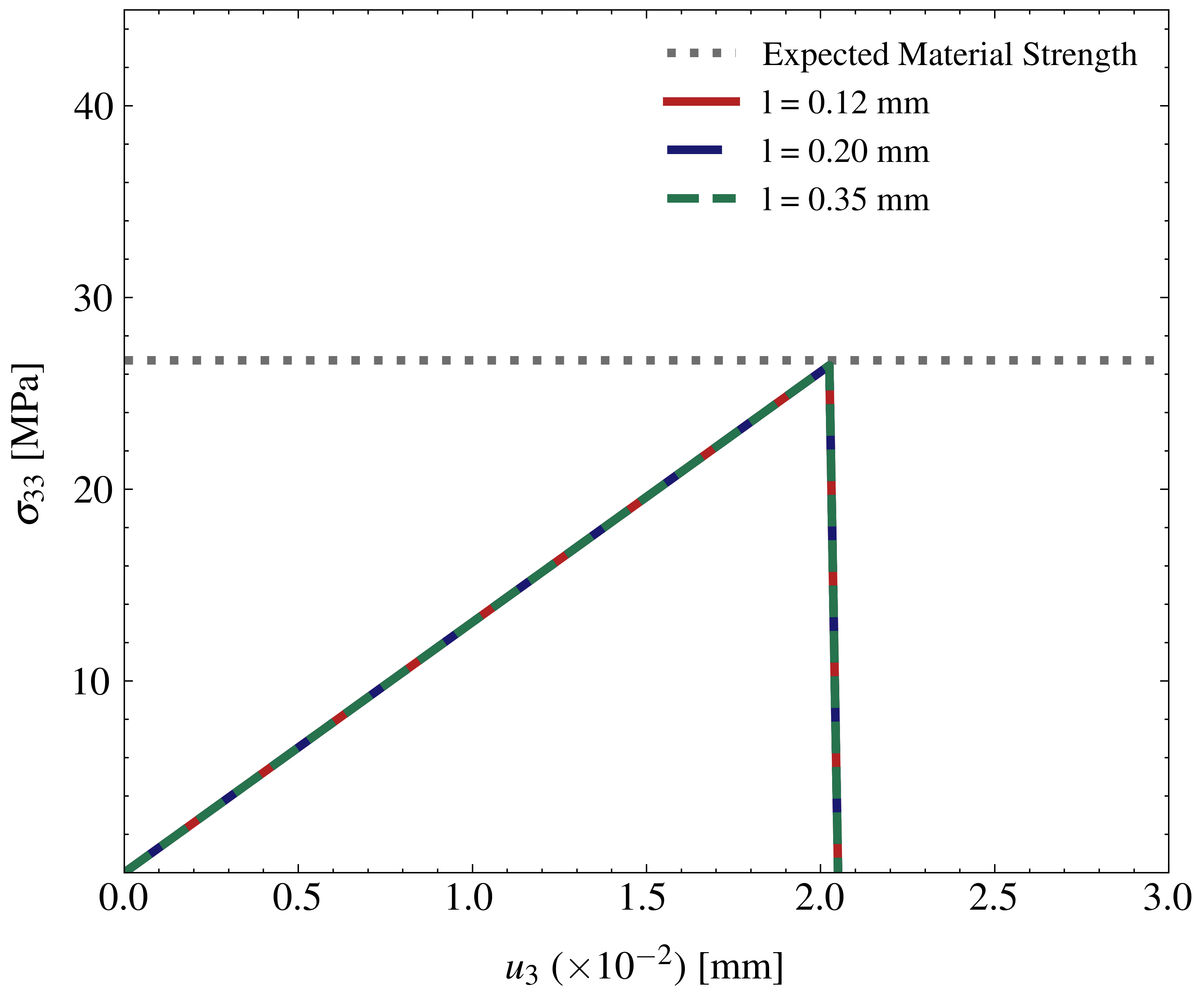}
        \caption{Stress-displacement response}
        \label{fig:uniax_Stress_vs_disp}
    \end{subfigure}

    \vspace{1em}

    \begin{subfigure}[t]{0.32\textwidth}
        \centering
        \includegraphics[width=\textwidth,trim=22cm 0cm 22cm 0cm,clip]{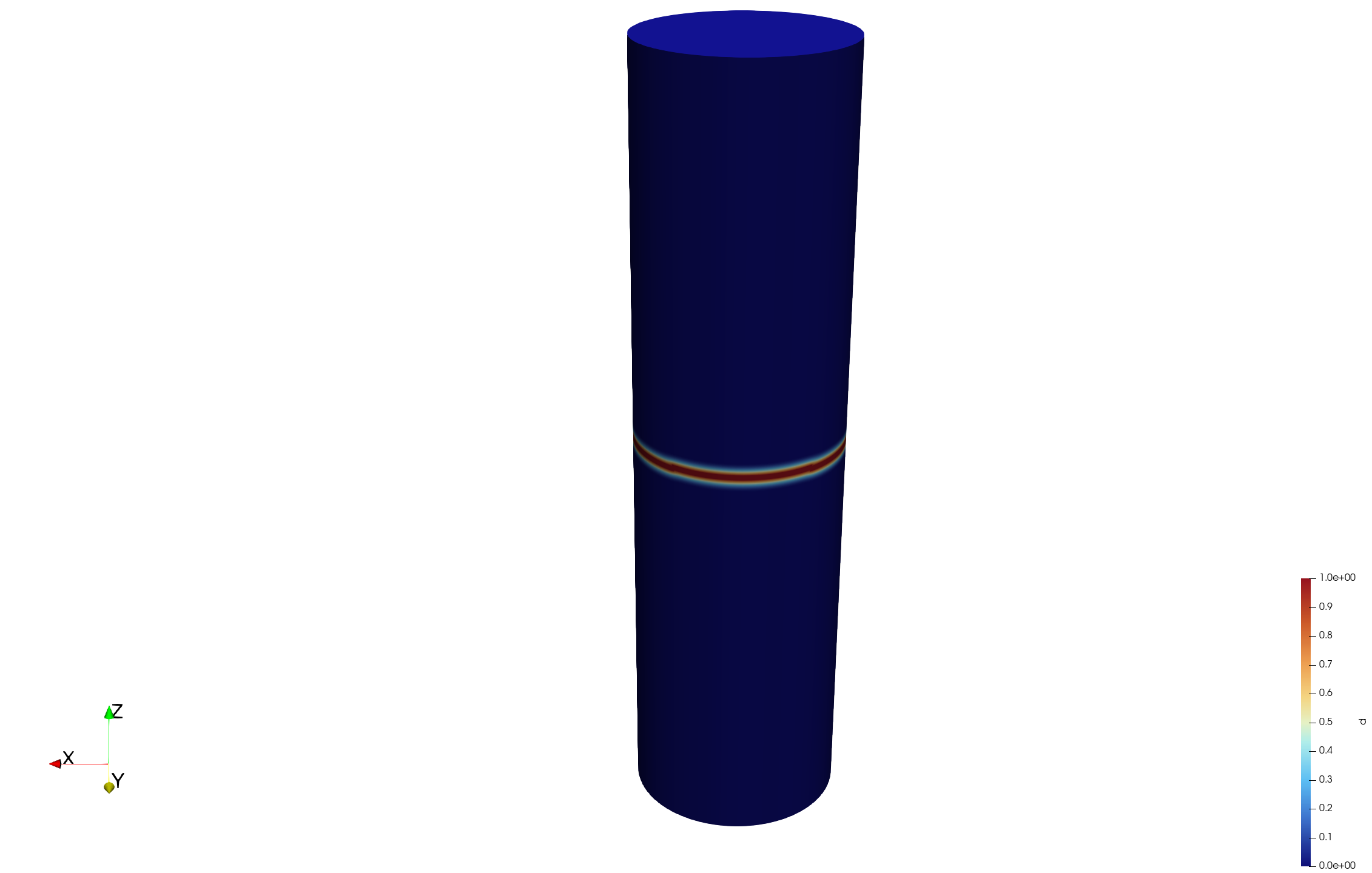}
        \caption{Crack path $l = 0.12$ mm}
        \label{fig:uniax_l012}
    \end{subfigure}
    \hfill
    \begin{subfigure}[t]{0.32\textwidth}
        \centering
        \includegraphics[width=\textwidth,trim=22cm 0cm 22cm 0cm,clip]{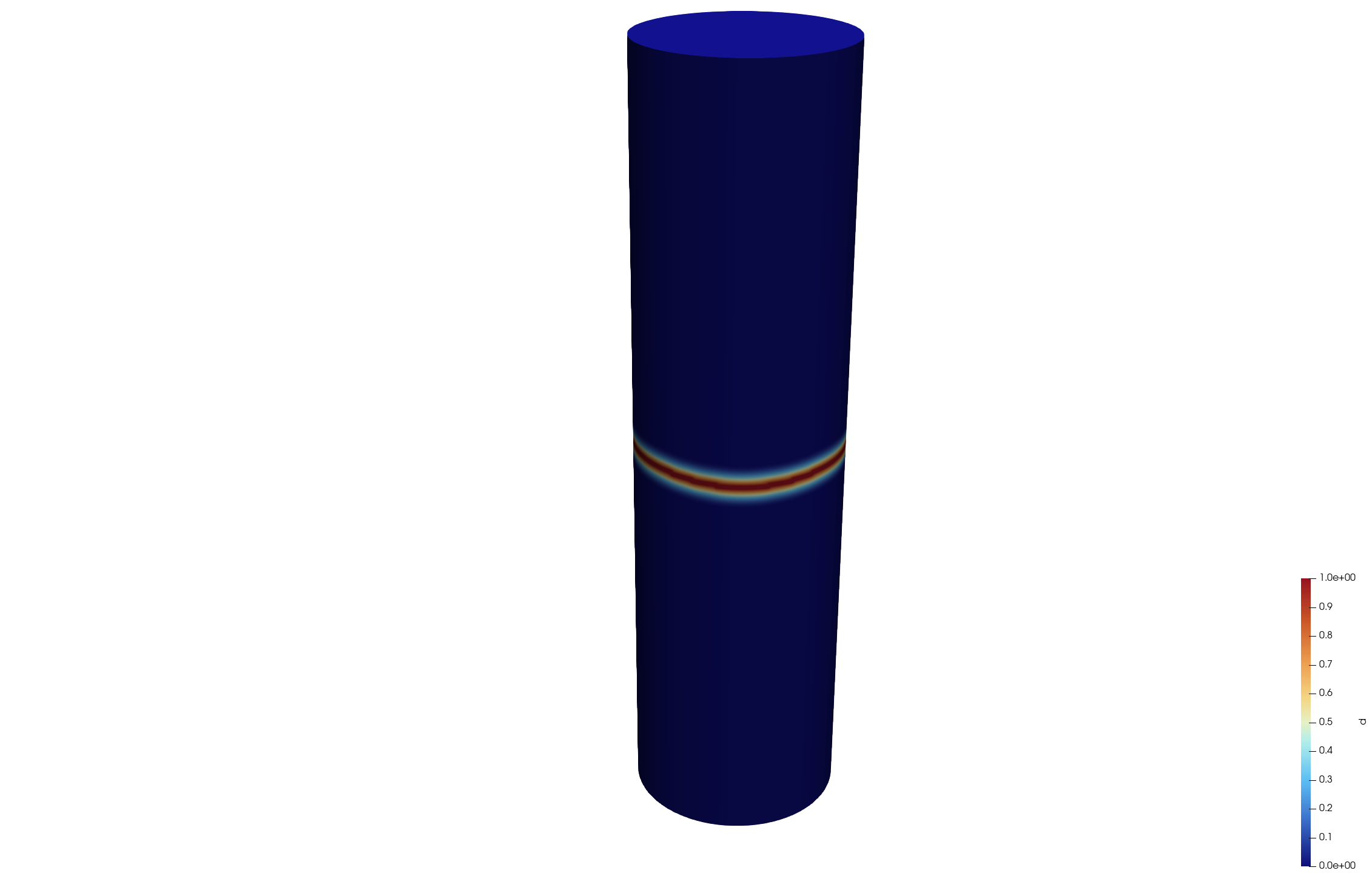}
        \caption{Crack path $l = 0.20$ mm}
        \label{fig:uniax_l020}
    \end{subfigure}
    \hfill
    \begin{subfigure}[t]{0.32\textwidth}
        \centering
        \includegraphics[width=\textwidth,trim=22cm 0cm 22cm 0cm,clip]{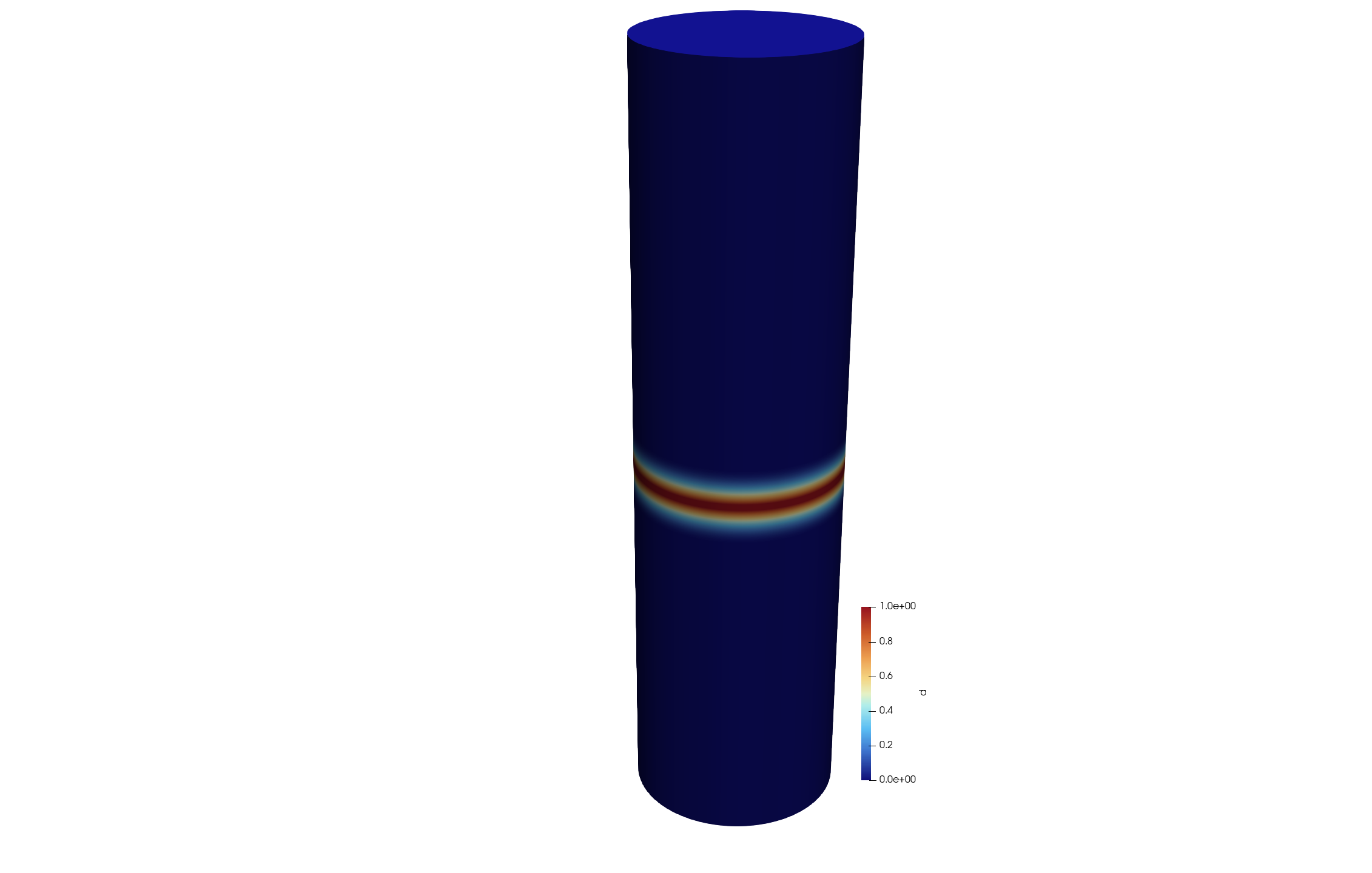}
        \caption{Crack path $l = 0.35$ mm}
        \label{fig:uniax_l035}
    \end{subfigure}

    \vspace{0.8em}

    \caption{Uniaxial tensile test of graphite using the strength-augmented PFF framework with the proposed switching mechanism: (a) stress-displacement responses demonstrating the same failure stress near the expected strength at 26.73 MPa ($\sigma_{ts}-1\%$), irrespective of the regularization length, $l$; Contour plot showing the predicted fracture path over the undeformed configuration for (b) $l=0.12$ mm, (c) $l=0.20$ mm, and (d) $l=0.35$ mm. The crack path is perpendicular to the loading direction.}
    \label{fig:uniax_result}
\end{figure}

To simulate the uniaxial tensile test of the Graphite specimen, we followed an approach similar to that of Kamarei et al.~\cite{kamarei-2025}. Taking advantage of the specimen's symmetry, a three-dimensional quarter-cylinder FE model is constructed by introducing symmetry cuts along the \textit{$\bm{X_1X_3}$} and \textit{$\bm{X_2X_3}$} planes. The resulting model is shown in Figure \ref{fig:uniax_fe_model}. Regularization lengths of $l=0.12,\,0.20,\,0.35$ mm and a mesh size of $h=\frac{l}{5}$ are adopted, with eight-node hexahedral (HEX8) elements used to resolve the phase-field variations within the regularization length scale. The results are presented in Figure \ref{fig:uniax_result}. To account for the stochastic nature of crack nucleation, the tensile strength, $\sigma_{ts}$, and compressive strength, $\sigma_{cs}$ are varied by $\pm 1\%$ within a region of width $2l$ around the middle of the quarter-cylinder model.

Figure \ref{fig:uniax_Stress_vs_disp} presents the stress-displacement responses of the test specimen, demonstrating the predictability of the strength-augmented PFF framework with the proposed modifications. The predicted fracture stress of 26.46 MPa follows the prescribed weakest material strength and is independent of the regularization length, $l$, because nucleation is controlled by the actual material strength surface. We note that the nominal tensile strength of graphite is 27 MPa, whereas the strength at the weakest links is 26.73 MPa ($\sigma_{ts}-1\%$). Furthermore, the predicted fracture paths are perpendicular to the axis of the applied loading. The phase-field contour plots showing crack paths of the fractured specimens obtained using the proposed framework are presented in Figures \ref{fig:uniax_l012}, \ref{fig:uniax_l020}, and \ref{fig:uniax_l035}.


\subsection{Biaxial tension test}
\label{subsec:Biaxial_soda-lime}

\begin{figure}[htbp!]
    \centering
    \begin{subfigure}[b]{0.49\textwidth}
        \centering
        \includegraphics[width=\textwidth]{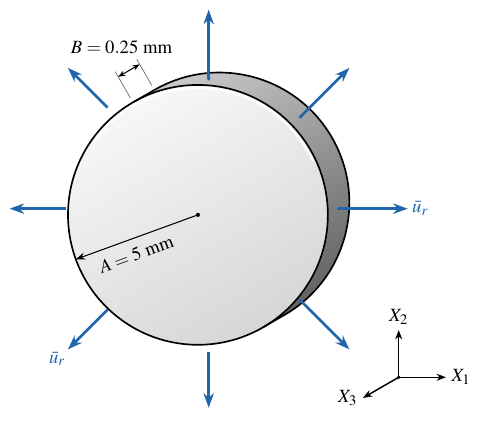}
        \caption{Geometry and boundary conditions}
        \label{fig:biaxial_geo_BC}
    \end{subfigure}
    \hfill
    \begin{subfigure}[b]{0.49\textwidth}
        \centering
        \includegraphics[width=\textwidth]{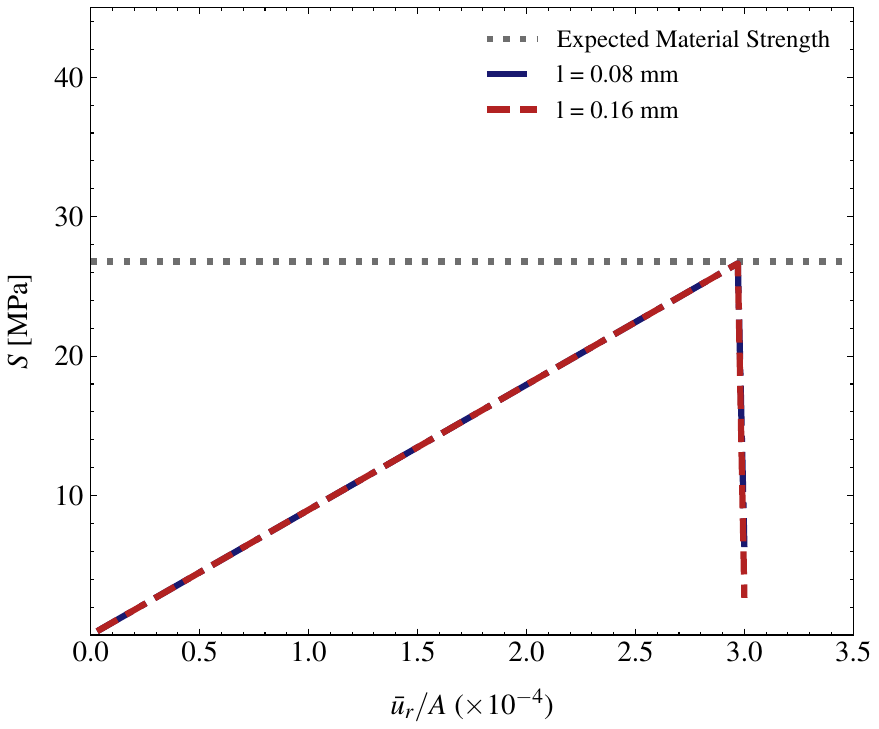}
        \caption{Stress-displacement response}
        \label{fig:biaxial_stress_disp}
    \end{subfigure}

    \vspace{1.5em}

    \begin{subfigure}[b]{0.49\textwidth}
        \centering
        \includegraphics[width=\textwidth,trim=15cm 5cm 15cm 5cm,clip]{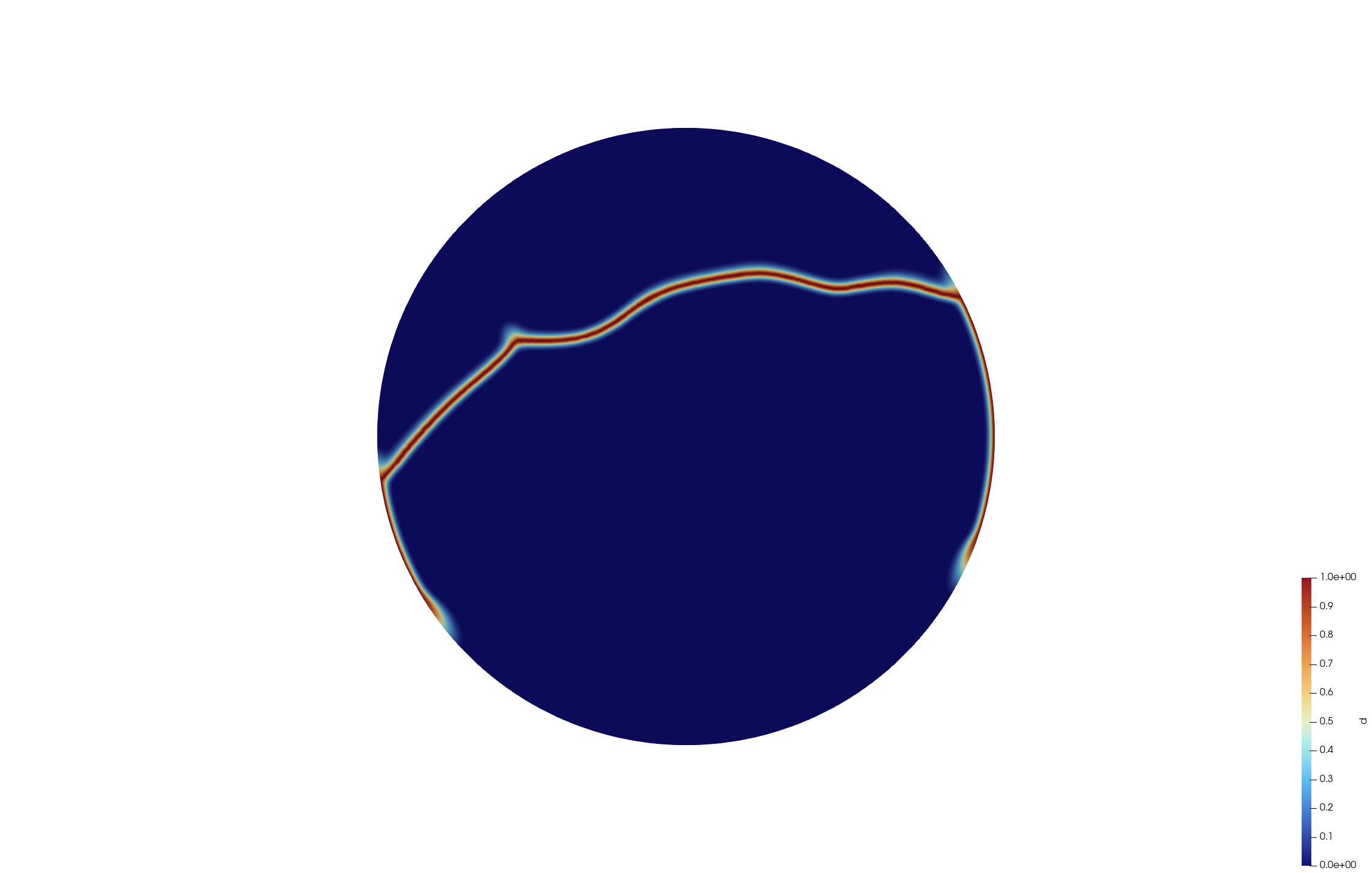}
        \caption{$l=0.08$ mm}
        \label{fig:biaxial_l008}
    \end{subfigure}
    \hfill
    \begin{subfigure}[b]{0.49\textwidth}
        \centering
        \includegraphics[width=\textwidth,trim=15cm 5cm 15cm 5cm,clip]{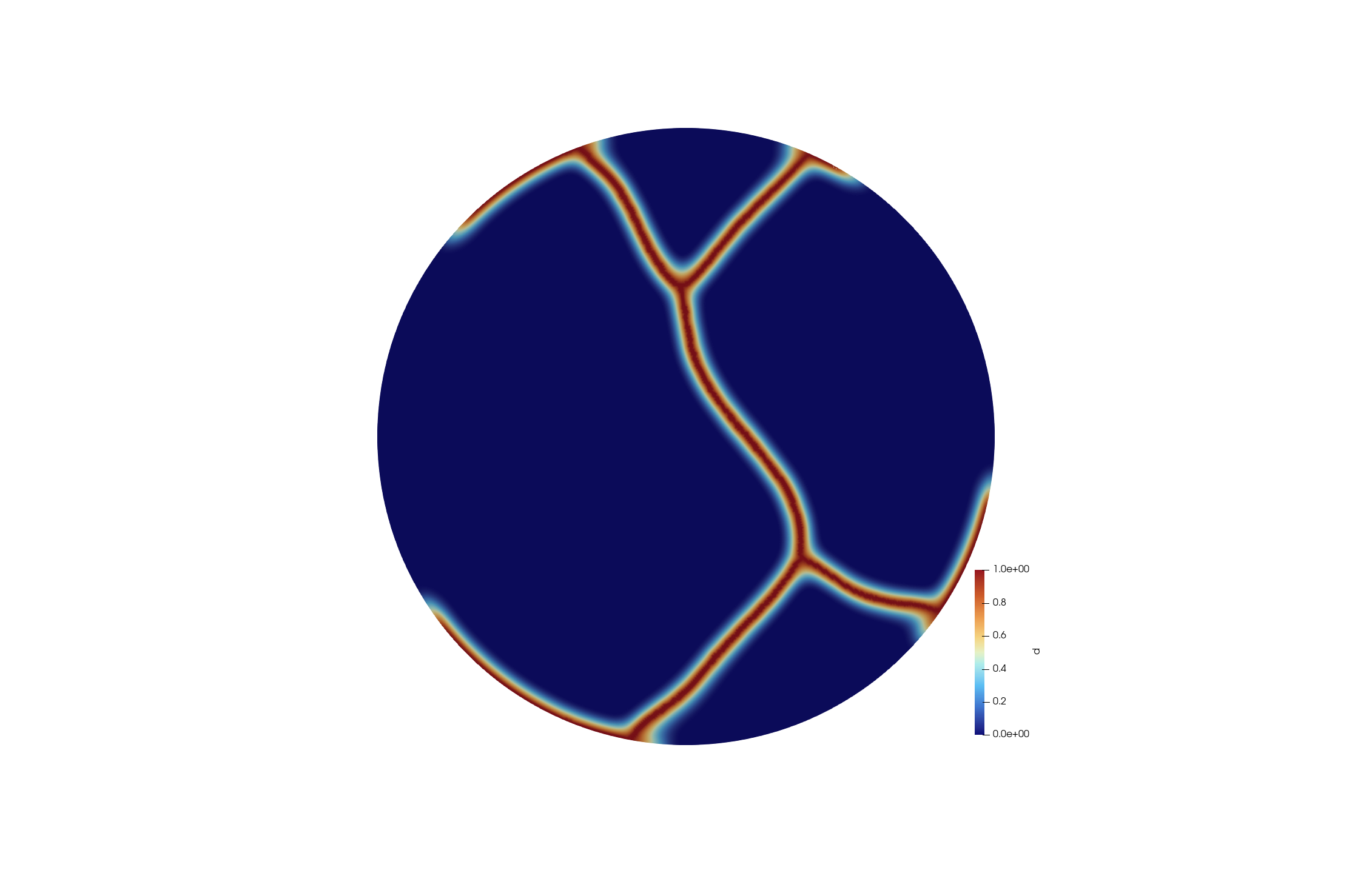}
        \caption{$l=0.16$ mm}
        \label{fig:biaxial_l016}
    \end{subfigure}

    \caption{Biaxial tensile test of soda-lime glass: (a) geometry of the $0.25$ mm-thick specimen with a radius of $5$ mm and the applied boundary conditions; (b) stress-displacement response demonstrating the accuracy of the strength-augmented formulation in predicting the material strength; stochastic variations in the final fracture patterns for specimens simulated with regularization lengths of (c) $l=0.08$ mm and (d) $l=0.16$ mm.}
    \label{fig:Biaxial_sodalime}
\end{figure}

Following the strength-governed nucleation problems introduced by \cite{kamarei-2025}, we consider the equi-biaxial tension test---the second circle---in which the critical stress is expected to lie on the material strength surface rather than coinciding with the uniaxial tensile strength. A soda-lime glass disk of radius $A=5$ mm and thickness $B=0.25$ mm is considered, with the material properties listed in Table~\ref{table:mat_prop}. A uniform radial displacement $\bar{u}_r$ is prescribed along the entire circumference of the disk, i.e., $u_1=(\bar{u}_r/A)X_1$ and $u_2=(\bar{u}_r/A)X_2$, where $\bar{u}_r$ is increased linearly with an increment of $\Delta\bar{u}_r/A=3\times10^{-6}$ at each loading step. This loading produces a uniform equi-biaxial stress state throughout the intact disk, with $\sigma_{11}=\sigma_{22}=S$ and $\sigma_{12}=0$, where
\begin{equation}
    S = \frac{E}{1-\nu}\,\frac{\bar{u}_r}{A}.
    \label{eq:biaxial_linear}
\end{equation}
The specimen geometry and applied boundary conditions are shown in Figure~\ref{fig:biaxial_geo_BC}. Rather than explicitly resolving the specimen thickness and exploiting symmetry, the entire disk is modeled as a two-dimensional domain under plane-stress conditions. The applied loading is sufficient to eliminate rigid-body motions. In the adopted formulation, the out-of-plane strain is treated as an additional unknown, with the condition $\sigma_{zz}=0$ enforced weakly. The macroscopic stress $S$ reported here is defined as the average of the domain-averaged values of $\sigma_{11}$ and $\sigma_{22}$, which agrees with Equation~\eqref{eq:biaxial_linear} prior to fracture initiation.

A perfectly homogeneous stress field in a symmetric disk does not favor any particular location for crack nucleation, which can pose numerical difficulties. Therefore, following the approach adopted for the uniaxial tension test in the previous section, we introduce a $\pm1\%$ perturbation in the tensile strength, $\sigma_{ts}$, to break the symmetry and facilitate crack nucleation. According to the strength surface defined in Eq.~\eqref{eq:dp_strength_function}, the equi-biaxial tensile strength is given by
\begin{equation}
    \sigma_{bs} = \frac{2\,\sigma_{cs}\,\sigma_{ts}}{3\,\sigma_{cs} - \sigma_{ts}}.
    \label{eq:sbs}
\end{equation}
For the perturbed material, the expected equi-biaxial strength is $\sigma_{bs}=26.78$ MPa, approximately $1\%$ below the corresponding value of $27.03$ MPa for the unperturbed material. Two regularization lengths, $l=0.16$ mm and $l=0.08$ mm, are considered, with a uniform mesh size of $h=l/5$ for both cases.

Figure~\ref{fig:biaxial_stress_disp} presents the stress $S$ as a function of the normalized displacement $\bar{u}_r/A$ for both regularization lengths, together with the expected material strength. Both cases follow the linear relation in Eq.~\eqref{eq:biaxial_linear} without premature softening and reach a critical stress of $S=26.65$ MPa at $\bar{u}_r/A=2.97\times10^{-4}$. At the subsequent loading increment, the disk fractures catastrophically, accompanied by an abrupt stress drop due to rapid crack propagation. This response is consistent with the expected behavior of a strength-governed nucleation problem. The predicted critical stress agrees with the expected material strength of $26.78$ MPa to within $0.5\%$. Moreover, the critical stress remains unchanged for the two regularization lengths considered, demonstrating that the strength-augmented PFF formulation reproduces the prescribed material strength independent of the $l$ used for simulations.

In the classical variational AT1 formulation, the tensile strength is directly linked to the regularization length, such that reproducing a prescribed tensile strength $\sigma_{ts}$ requires
\begin{equation}
    l=l_\mathrm{{ch}}=\frac{3E\mathcal{G}_{c}}{8\sigma_{ts}^{2}}.
\end{equation}
In contrast, the phase-field formulations considered in \cite{kumar-2020,kumar-2022,kamarei-2025} require $l$ to be much smaller than $l_{ch}$ to accurately represent the actual material strength surface given by \eqref{eq:dp_strength_function}. The uniaxial and equi-biaxial tension tests presented here demonstrate that the proposed strength-augmented formulation accurately predicts the expected material strength irrespective of the regularization length $l$. For similar material strength-governed nucleation-dominated problems, this independence from $l$ alleviates the numerical difficulties associated with simulating structures whose dimensions are much smaller or much larger than the Irwin characteristic length, $l_\mathrm{{ch}}$. Finally, as discussed in \cite{kamarei-2025}, the stochastic nature of fracture patterns resulting from perturbations in the tensile strength is also evident in the soda-lime glass disks simulated with $l=0.08$ mm and $l=0.16$ mm, as shown in Figures~\ref{fig:biaxial_l008} and \ref{fig:biaxial_l016}, respectively.

\subsection{Single-edge notch test}
\label{subsec:single_edge_notch_soda-lime}

Having established that the strength-augmented PFF formulation with the proposed switching mechanism captures strength-governed crack nucleation in intact materials and recovers Griffith-type fracture propagation from pre-existing large cracks, we now examine its ability to reproduce the transition between these two limiting regimes. Specifically, as the length of a pre-existing notch decreases from large to vanishingly small, the governing mechanism is expected to shift from fracture-toughness-controlled propagation to strength-governed nucleation. To investigate this transition, we consider the single-edge-notched (SEN) test on soda-lime glass---the fifth circle introduced by Kamarei et al.~\cite{kamarei-2025}---in which both the material strength and Griffith's criterion play a role in determining the critical stress.

\begin{figure}[htbp!]
    \centering
    \begin{subfigure}[t]{0.95\textwidth}
        \centering
        \includegraphics[width=\textwidth]{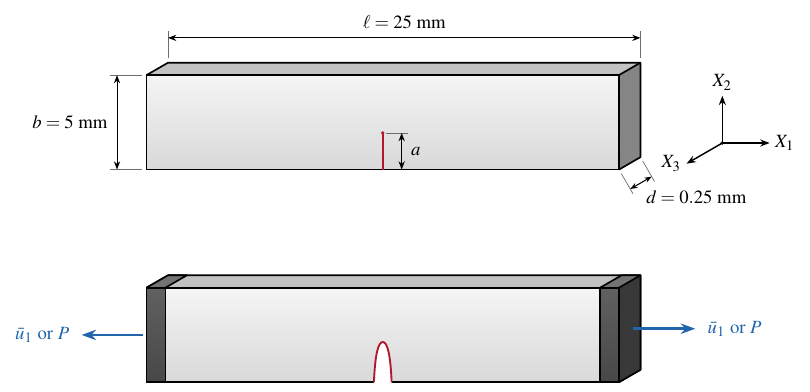}
        \caption{Geometry and boundary conditions}
        \label{fig:sent_geo_bc}
    \end{subfigure}

    \vspace{0.5em}

    \begin{subfigure}[t]{0.95\textwidth}
        \centering
        \includegraphics[width=\textwidth]{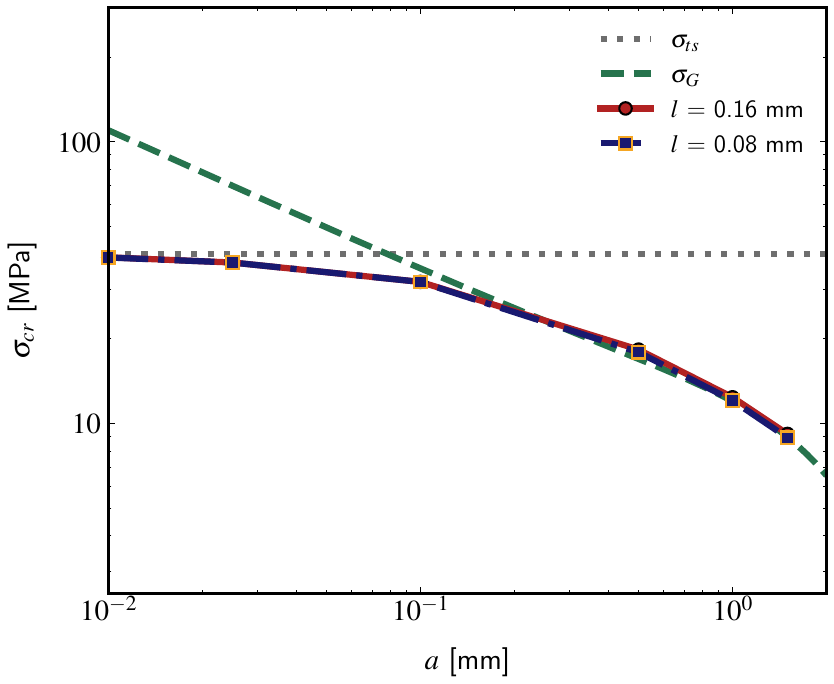}
        \caption{Critical stress versus notch length}
        \label{fig:sent_critical_stress}
    \end{subfigure}

    \caption{Single-edge-notched (SEN) test of soda-lime glass: (a) specimen geometry, dimensions, and applied boundary conditions; (b) critical stress, $\sigma_{cr}$, as a function of the initial notch length, $a \in \{0.01,\,0.025,\,0.1,\,0.5,\,1,\,1.5\}$ mm, illustrating the transition from strength-governed nucleation to toughness-controlled fracture.}
    \label{fig:sent_gc_str}
\end{figure}

The specimen is a strip of length $\ell=25$ mm, width $b=5$ mm, and thickness $d=0.25$ mm, containing an edge notch of length $a=0.01,\,0.025,\,0.1,\,0.5,\,1,$ and $1.5$ mm, introduced at mid-length, as shown in Figure~\ref{fig:sent_geo_bc}. The material properties of soda-lime glass are listed in Table~\ref{table:mat_prop}. The specimen is subjected to monotonic tensile loading under displacement control, with its two ends held in firmly attached clamps, as illustrated in Figure~\ref{fig:sent_geo_bc}. The critical stress, $\sigma_{cr}$, is defined as the peak nominal stress attained immediately before the abrupt stress drop associated with fracture. Exploiting symmetry about the crack plane, only one half of the specimen is modeled under plane-stress conditions. The pre-existing notch is represented explicitly as a traction-free segment of the symmetry plane, whereas the symmetry boundary condition is imposed only along the uncracked ligament. Two regularization lengths, $l=0.16$ mm and $l=0.08$ mm, are considered. The domain is discretized using four-node bilinear quadrilateral elements (QUAD4), with a uniformly refined mesh of size $h=l/5$ within a band of height $1$ mm surrounding the crack plane.

Figure~\ref{fig:sent_critical_stress} presents the predicted critical stress, $\sigma_{cr}$, as a function of the initial notch length, $a$, on logarithmic axes. The horizontal dotted line denotes the tensile strength of soda-lime glass, $\sigma_{ts}$, while the inclined dashed curve represents the Griffith limit, $\sigma_G$. The latter corresponds to the critical stress at which the energy release rate reaches the critical fracture energy, $\mathcal{G}_c$, as predicted by linear elastic fracture mechanics (LEFM) for the end-constrained SEN strip. Following \cite{kamarei-2025}, this limit is evaluated using
\begin{equation}\label{eq:lefm_gc}
    \sigma_{G} =
    \frac{
    \cos\left(\frac{\pi a}{2b}\right)
    \sqrt{\frac{\mathcal{G}_c E}{\pi a}}
    }{
    \left[
    0.752
    + 1.0431\left(\frac{a}{b}\right)
    + 0.6076\left(1-\sin\left(\frac{\pi a}{2b}\right)\right)^3
    \right]
    \sqrt{
    \frac{2b}{\pi a}
    \tan\left(\frac{\pi a}{2b}\right)
    }
    },
\end{equation}
where $E$ is Young's modulus, $b$ is the specimen width, and $\mathcal{G}_c$ is the critical energy-release rate. As emphasized in the fifth circle \cite{kamarei-2025}, a successful fracture model must capture the competition between the material strength and the Griffith criterion, such that the critical stress satisfies
\begin{equation}\label{eq:sen_inequality}
    \sigma_{cr} \leq
    \min\left[\sigma_{ts},\,\sigma_G\right].
\end{equation}
This inequality provides a useful benchmark for assessing the ability of the proposed formulation to recover the appropriate fracture mechanism across different notch sizes.

In all simulations, crack nucleation occurs at the notch tip, followed by propagation along the notch plane toward the opposite edge of the specimen. For the shortest notch, $a=0.01$ mm, the predicted critical stress is $\sigma_{cr}\approx38.9$ MPa, which lies within $3\%$ of the tensile strength, $\sigma_{ts}$, and is approximately one-third of the corresponding Griffith limit, $\sigma_G\approx110$ MPa. This result confirms that, for sufficiently small notches, fracture nucleation is governed primarily by the material strength rather than by the fracture toughness. As the notch length decreases, the critical stress approaches the tensile strength, consistent with the expected strength-controlled limit.

Conversely, for notch lengths of $a=1.0$ and $1.5$ mm, the critical stresses predicted using $l=0.08$ mm are approximately $12.10$ and $8.93$ MPa, respectively, differing from the corresponding Griffith limits by less than $1\%$. In this regime, fracture is governed primarily by the material fracture toughness, $\mathcal{G}_c$, rather than by the tensile strength. Taken together, these results demonstrate that the strength-augmented PFF formulation, equipped with the proposed switching mechanism, captures the transition from strength-governed crack nucleation at small notch lengths to toughness-controlled fracture at larger notch lengths, consistently recovering the competition expressed by Eq.~\eqref{eq:sen_inequality}.

\subsection{Indentation test}

\begin{figure}[htbp!]
    \centering
    \begin{subfigure}[t]{1.0\textwidth}
        \centering
        \includegraphics[width=\textwidth]{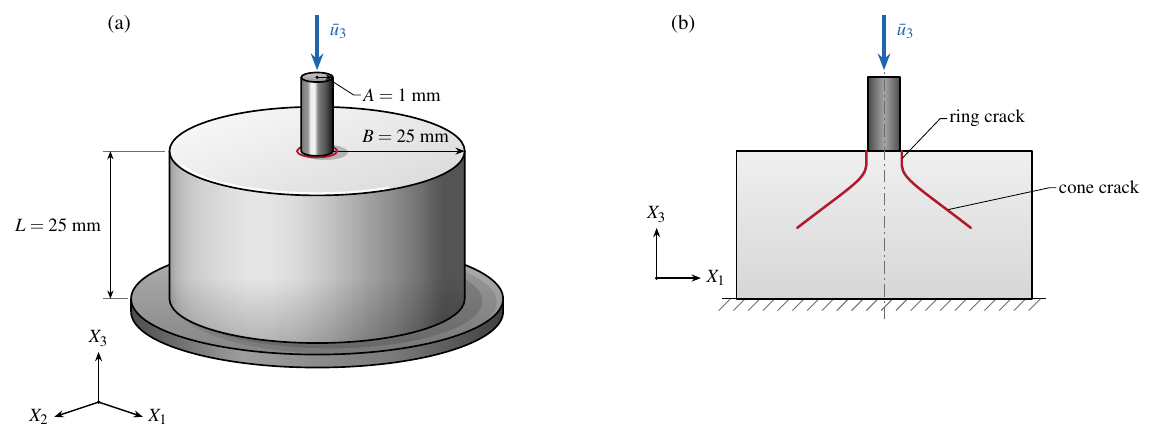}
    \end{subfigure}

    \vspace{0.5em}

    \caption{Schematic of the indentation test of a soda-lime glass block using a flat-ended cylindrical punch. The specimen has a height of $L=25\,\mathrm{mm}$ and a radius of $B=25\,\mathrm{mm}$, while the punch radius is $A=1\,\mathrm{mm}$.}
    \label{fig:indentation_geo_bc}
\end{figure}

Finally, we consider the sixth challenge problem from the ``Nine Circles of Elastic Brittle Fracture''---the indentation of a soda-lime glass block using a flat-ended cylindrical punch. This benchmark assesses the ability of a fracture framework to capture nucleation governed by the competition between material strength and Griffith's criterion, followed by crack propagation governed by Griffith-type fracture mechanics. The specimen consists of a cylindrical block of radius $B=25$ mm and height $L=25$ mm, indented at its center by a flat-ended cylindrical punch of radius $A=1$ mm. The bottom surface of the block is fixed, while the punch is driven downward by a prescribed displacement, $\bar{u}_3$, as illustrated in Figure~\ref{fig:indentation_geo_bc}. During the initial stages of indentation, a ring-shaped crack nucleates around the punch, with a radius larger than that of the indenter. As the indentation displacement increases, the crack propagates into the specimen along an inclined path, eventually forming a cone-shaped fracture surface. This characteristic sequence of ring-crack nucleation followed by cone-crack propagation makes the indentation test a particularly challenging benchmark for computational fracture models.

As first reported by Strobl and Seelig~\cite{STROBL2020104026} and subsequently discussed by Kumar et al.~\cite{kumar-2022} and Kamarei et al.~\cite{kamarei-2025}, classical variational phase-field formulations fail to reproduce the characteristic ring- and cone-shaped cracks observed in this problem because they lack an independent representation of material strength. This limitation highlights the importance of incorporating strength-governed nucleation alongside energy-based fracture propagation in a viable computational framework. Accordingly, the sixth circle requires a fracture model to qualitatively reproduce both the initial ring-shaped crack and its subsequent evolution into a cone-shaped fracture pattern under flat-punch indentation~\cite{kamarei-2025}.

Following the setup adopted by Kamarei et al.~\cite{kamarei-2025}, the punch is assumed to be rigid and frictionless. A regularization length of $l=0.016$ mm is selected to ensure that $l\ll A$, which is necessary to adequately resolve the fracture process near the indenter. Exploiting rotational symmetry about the $\bm{X}_3$-axis, the problem is simulated using a two-dimensional axisymmetric computational domain discretized with four-node quadrilateral (QUAD4) elements. The mesh is refined in the vicinity of the punch, where crack nucleation and subsequent propagation are expected, with an element size of $h=l/5$.

\begin{figure}[htbp!]
    \centering
    \begin{subfigure}[t]{1.0\textwidth}
        \centering
        \includegraphics[width=\textwidth]{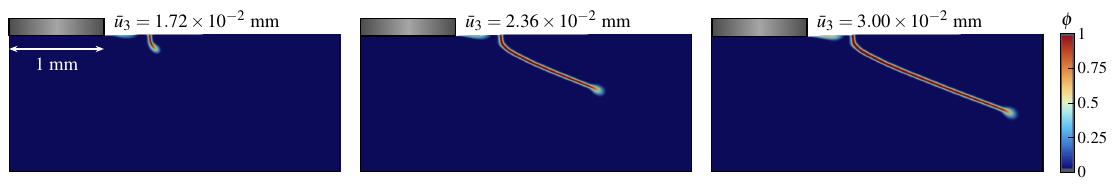}
        \caption*{$l=0.016$ mm}
    \end{subfigure}

    \vspace{0.5em}
    
    \caption{Indentation of a soda-lime glass block using a flat cylindrical punch with a regularization length of $l=0.016$ mm. Phase-field contours near the indenter at progressively increasing displacements illustrate the initial nucleation of a ring-shaped crack and its subsequent development into a cone-shaped crack.}
    \label{fig:indentation_snapshots}
\end{figure}

Figure~\ref{fig:indentation_snapshots} presents phase-field contour plots obtained using the strength-augmented PFF formulation at three progressively increasing prescribed indentation displacements. The snapshots are focused on the region surrounding the indenter to illustrate the evolution of the fracture field. The results clearly demonstrate the initial nucleation of a ring-shaped crack extending beyond the punch radius, followed by its subsequent propagation into the specimen to form a cone-shaped fracture path. These results establish that the proposed formulation successfully reproduces the characteristic sequence of crack nucleation and propagation observed in the indentation test.

\section{Application to multi-axial and thermo-mechanical loading}
\label{sec:application}

The applicability of the strength-augmented PFF framework for predicting complex fracture patterns in brittle specimens subjected to multi-axial and thermo-mechanical loading is demonstrated in this section. We first consider the Brazilian disk test, in which compressive loading induces tensile stresses perpendicular to the loading direction, leading to crack initiation near the center of the specimen and subsequent brittle failure. We then investigate the cracking of $\mathrm{UO_2}$ fuel pellets under thermo-mechanical loading conditions representative of a Pressurized Water Reactor (PWR). Finally, the thermo-mechanical fracture of a graphite reflector brick in a Very High Temperature Reactor (VHTR) is simulated. Where appropriate, the predicted fracture responses are compared both quantitatively and qualitatively against the corresponding expected behavior to further assess the predictability and applicability of the proposed framework.

\subsection{Brazilian test}
\label{subsec:brazilian}
Owing to its straightforward specimen preparation and loading configuration, the Brazilian test is widely used to indirectly determine the tensile strength of rock and other brittle materials, such as concrete. In this test, a disk-shaped specimen is subjected to compression along two diametrically opposite ends. The resulting stress field gives rise to tensile stresses perpendicular to the loading direction, with a maximum near the center of the disk. Once this tensile stress reaches the material's tensile strength, a crack initiates and propagates rapidly, resulting in the splitting failure of the specimen. Due to the compressive nature of the applied loading, the Brazilian test presents a particular challenge for classical variational phase-field formulations, often requiring suitable modifications to capture the resulting fracture response \cite{Bilgen2019}. The test has been extensively investigated in the literature, with a comprehensive discussion of experimental studies, analytical solutions, and numerical approaches provided in \cite{Li2013}. Its distinctiveness lies in the development of a nonuniform, multi-axial tensile stress state near the center of the disk, which differs considerably from the homogeneous uniaxial tension encountered in conventional tensile tests. Furthermore, the importance of material strength in governing fracture initiation in the Brazilian test was demonstrated by Kumar et al.~\cite{kumar-2023} using the complete PFF framework. Building on these findings, we demonstrate the applicability of the proposed strength-augmented PFF formulation by assessing its ability to predict the expected material strength while reproducing the characteristic fracture patterns reported in the literature.

\begin{figure}[htbp!]
    \centering
    \begin{subfigure}[t]{1.0\textwidth}
        \centering
        \includegraphics[width=\textwidth]{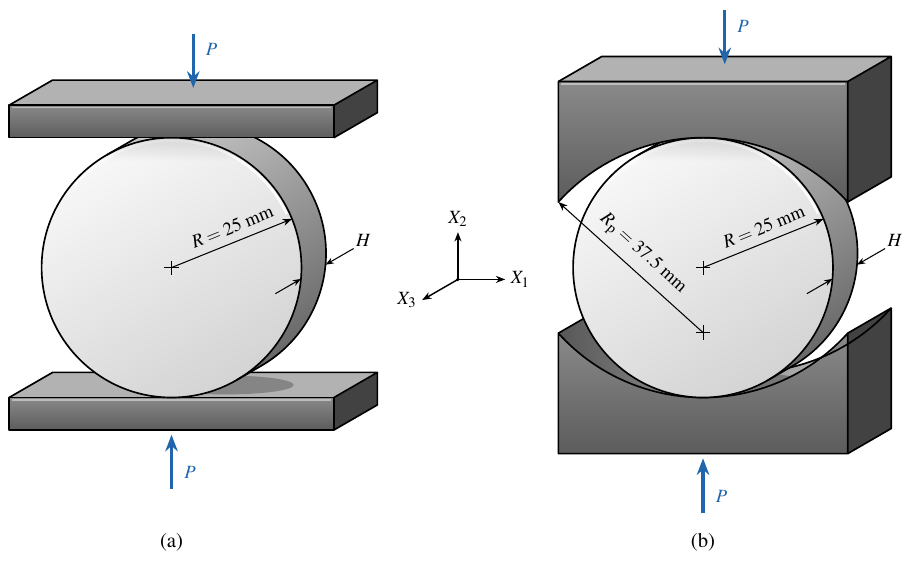}
    \end{subfigure}

    \vspace{0.5em}
    
    \caption{Schematic diagram showing the specimen dimensions of the Brazilian test under two common loading variants, with (a) flat and (b) curved platens.}
    \label{fig:brazilian_geo_bc}
\end{figure}

Two common loading configurations are widely adopted in the Brazilian test: compression using flat platens and compression using curved platens, as illustrated in Figure~\ref{fig:brazilian_geo_bc}. In this work, we consider a disk specimen of radius $R=25$ mm subjected to compressive loading through two curved platens of radius $R_p=1.5R$, under the plane-stress assumption. The material properties of the specimen are listed in Table~\ref{table:mat_prop}. A regularization length of $l=1.25$ mm is adopted, and the domain is discretized using four-node quadrilateral (QUAD4) elements.

Following the approach of \cite{kumar-2023}, the contact boundary condition and the associated displacement field are approximated using the asymptotic Hertzian contact solution. Specifically, we assume that the rigid curved platens move toward each other, reducing their initial separation of $2R$ to a distance $d < 2R$ at a constant rate. The corresponding change in separation is denoted by $\Delta d=2R-d$. Assuming negligible friction between the platens and the specimen, the contact region is approximated as
\begin{equation}
\partial\Omega^{\mathrm{contact}}
=
\left\{
\bm{X}:
\sqrt{X_1^2+X_2^2}=R,\;
|X_1|\leq
\sqrt{\frac{R_pR\Delta d}{4(R_p-R)}}
\right\},
\end{equation}
with the corresponding prescribed displacement component given by
\begin{equation}
u_2(\bm{X},t)=
\begin{cases}
-\dfrac{\Delta d}{2}
+\dfrac{(R_p-R)X_1^2}{2R_pR},
& X_2>0,\\[6pt]
\dfrac{\Delta d}{2}
-\dfrac{(R_p-R)X_1^2}{2R_pR},
& X_2<0,
\end{cases}
\label{eq:hertzian_bc}
\end{equation}
where $\Delta d=2R-d$ represents the change in platen separation. This approximation replaces the full contact problem with a prescribed displacement profile, thereby simplifying the boundary conditions and reducing the computational cost.

\begin{figure}[htbp!]
    \centering
    \begin{subfigure}[t]{0.49\textwidth}
        \centering
        \includegraphics[width=\textwidth]{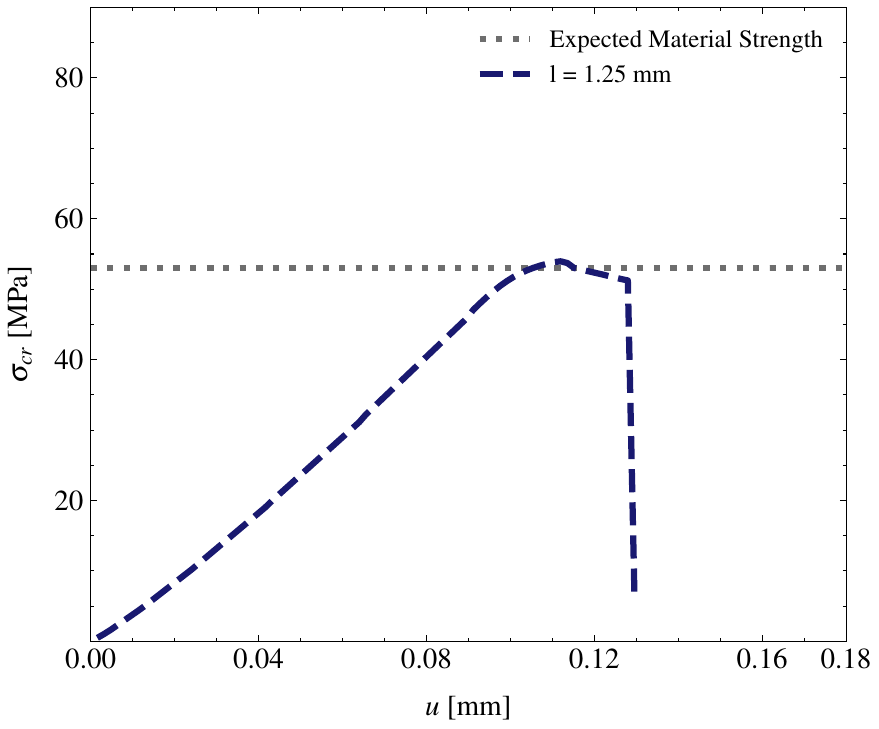}
        \caption{Stress-displacement response}
        \label{fig:brazilian_stress_disp}
    \end{subfigure}
    \hfill
    \begin{subfigure}[t]{0.49\textwidth}
        \centering
        \includegraphics[width=\textwidth]{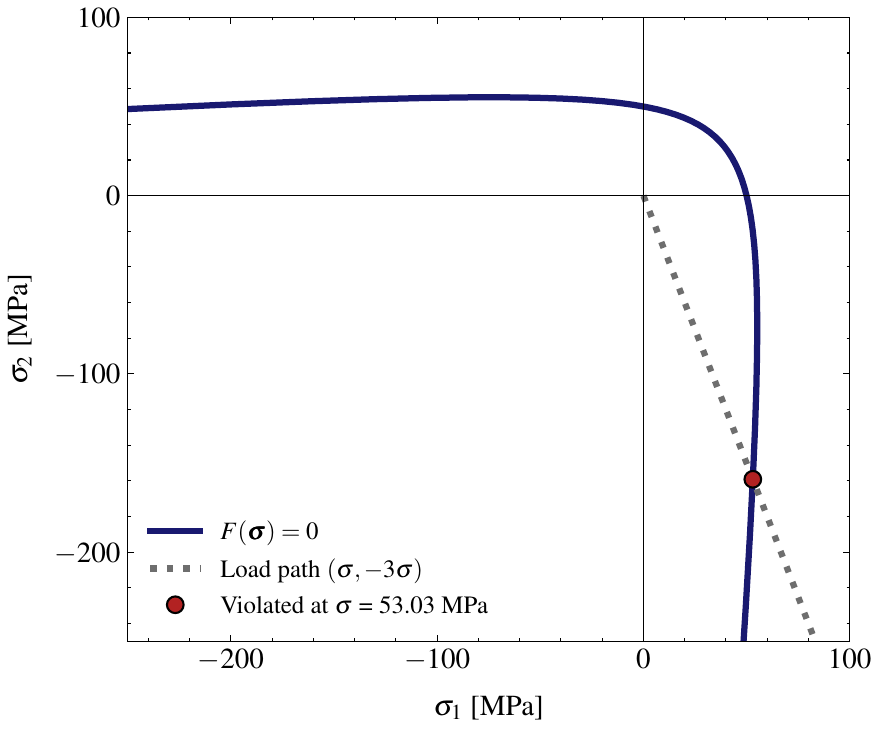}
        \caption{Violated strength surface}
        \label{fig:brazilian_ss_violation}
    \end{subfigure}

    \vspace{1em}

    \begin{subfigure}[t]{0.32\textwidth}
        \centering
        \includegraphics[width=\textwidth,trim=22cm 6cm 20cm 6cm,clip]{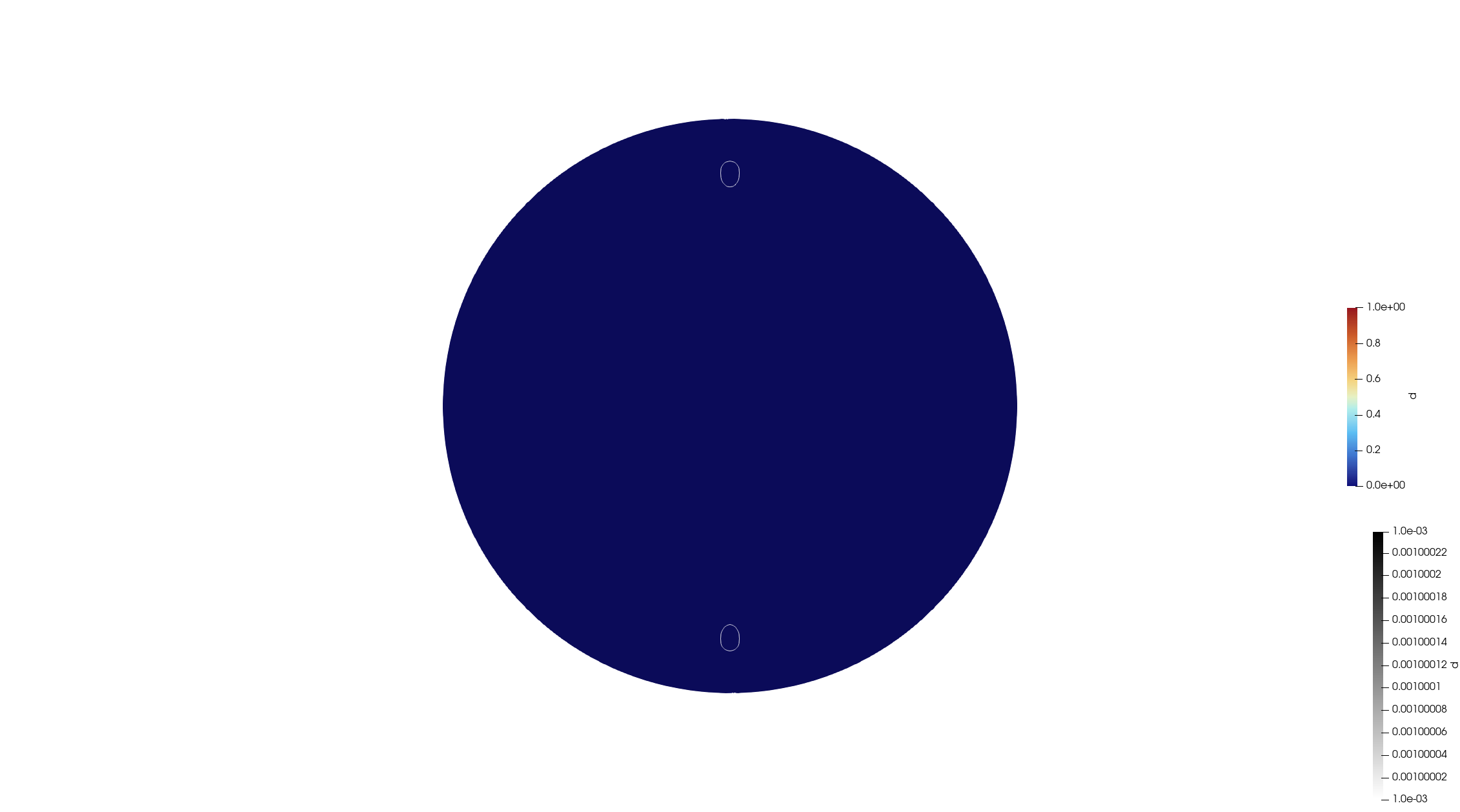}
        \caption{First violation of the strength surface}
        \label{fig:brtazilian_first}
    \end{subfigure}
    \hfill
    \begin{subfigure}[t]{0.32\textwidth}
        \centering
        \includegraphics[width=\textwidth,trim=22cm 6cm 20cm 6cm,clip]{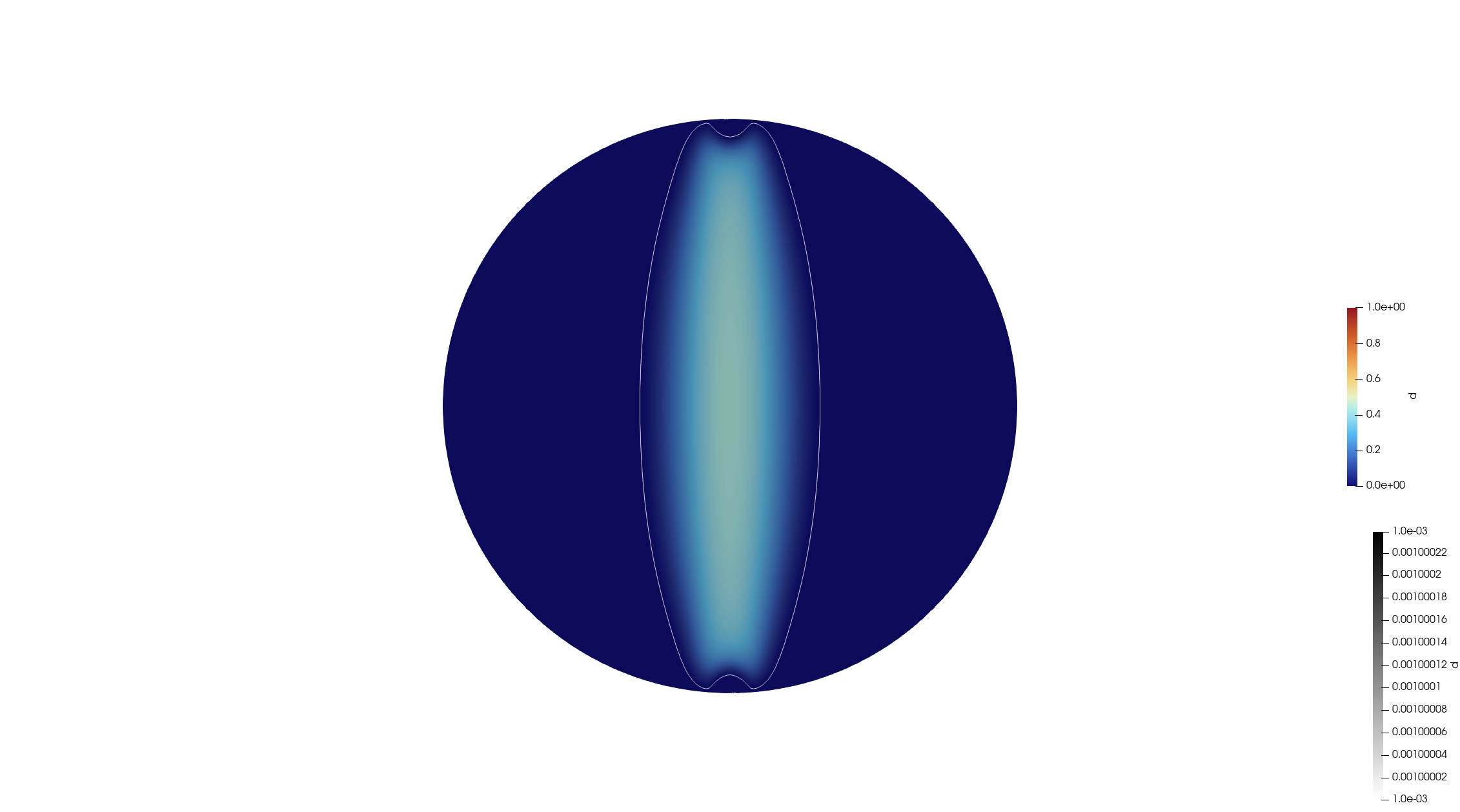}
        \caption{Immediately before failure}
        \label{fig:brazilian_before}
    \end{subfigure}
    \hfill
    \begin{subfigure}[t]{0.32\textwidth}
        \centering
        \includegraphics[width=\textwidth,trim=22cm 6cm 20cm 6cm,clip]{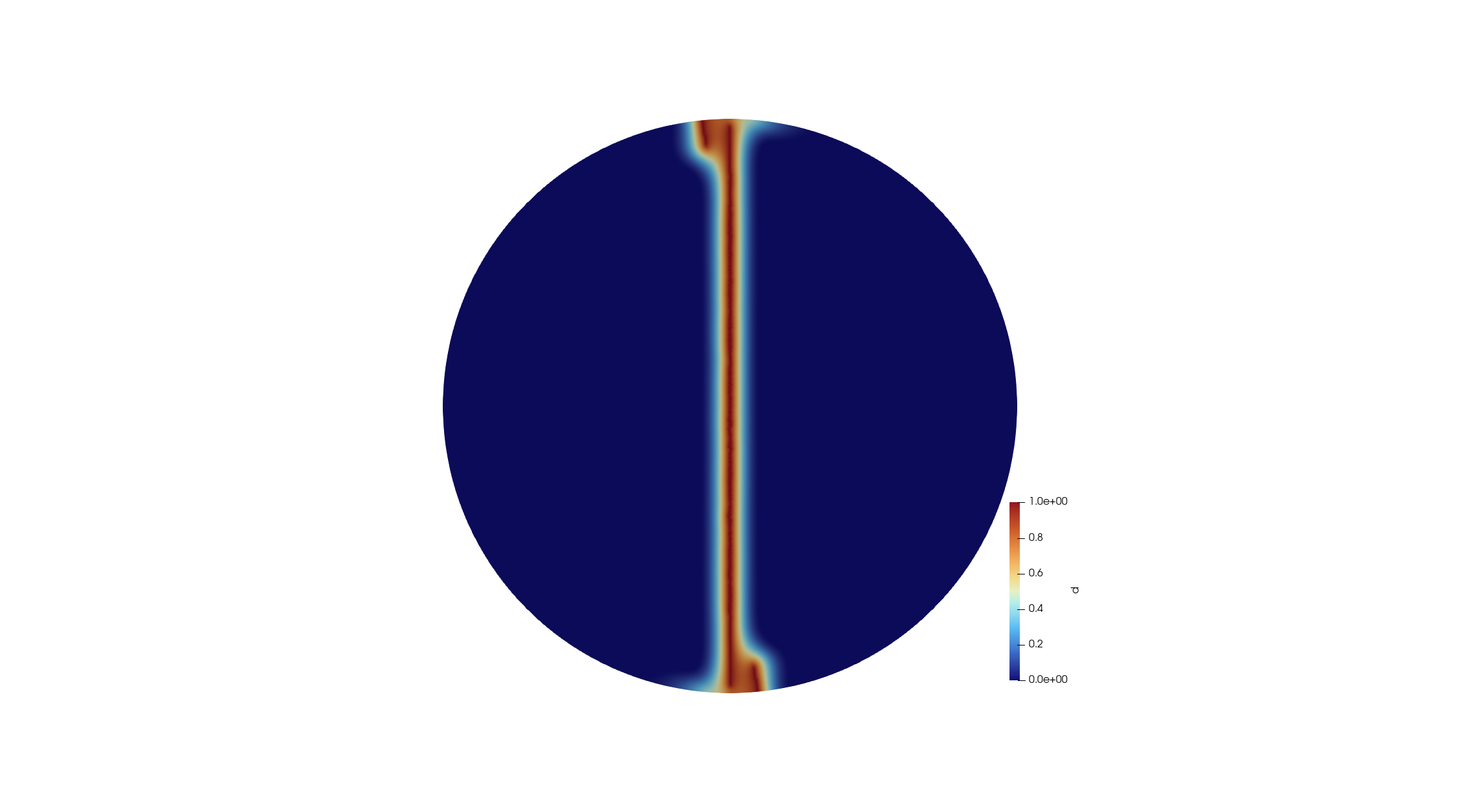}
        \caption{Final fracture pattern}
        \label{fig:brazilian_after}
    \end{subfigure}

    \vspace{0.8em}

    \caption{Brazilian test of a disk specimen with radius $R=25$ mm and curved platens of radius $R_p=1.5R$: (a) stress-displacement response showing agreement with the expected material strength; (b) strength surface in the principal stress space, showing the expected violation point corresponding to the multi-axial stress state $(\sigma,-3\sigma)$; white iso-contours indicating the regions where the strength surface is (c) first violated and (d) immediately before specimen failure; (e) phase-field contour plot over the undeformed configuration showing the final splitting fracture pattern.}
    \label{fig:brazilian_result}
\end{figure}

As discussed in \cite{kumar-2023}, the strength surface $F(\bm{\sigma})=0$ is first violated under a multi-axial stress state characterized by $(\sigma,-3\sigma)$, with $\sigma>0$, in the Brazilian test. Although the tensile stress $\sigma$ associated with this stress state does not exactly coincide with the macroscopic critical stress, $\sigma_{cr}$, the two quantities can generally be considered approximately equal i.e. $\sigma \approx \sigma_{cr}$ \cite{kumar-2023}. This observation provides a useful basis for quantitatively assessing the ability of the proposed strength-augmented formulation to predict the onset of Brazilian-type fracture. Substituting the corresponding plane-stress state,
\begin{equation}
    \bm{\sigma} =
    \begin{bmatrix}
        \sigma \\ -3\sigma \\ 0
    \end{bmatrix},
\end{equation}
into Eq.~\eqref{eq:dp_strength_function} gives the tensile stress at which the strength surface is violated as $\sigma_1=\sigma=53.03$ MPa before failure. Figure~\ref{fig:brazilian_ss_violation} illustrates the loading path in the principal stress space and its intersection with the strength surface under plane-stress conditions.

The stress--displacement response obtained using the proposed strength-augmented formulation is presented in Figure~\ref{fig:brazilian_stress_disp}. The predicted peak stress, $\sigma_{cr}=53.96$ MPa, agrees with the expected material strength of $53.03$ MPa to within $1.8\%$. Figures~\ref{fig:brtazilian_first} and \ref{fig:brazilian_before} further illustrate the evolution of the regions violating the strength surface, from their initial violation near the specimen center to the stage immediately preceding splitting. Following nucleation, the switching mechanism remains inactive because of the compressive first invariant, i.e., $I_1<0$, and damage evolves entirely through the nucleation microforce, gradually forming a diffuse band along the diametral splitting plane. As damage accumulates, the local stress state evolves toward a positive first invariant, i.e., $I_1>0$, eventually activating the switching mechanism and introducing the strain-energy contribution into the phase-field evolution. The diffused damaged band in the middle, causing the plateau-like softening of the peak nominal stress (see Figure \ref{fig:brazilian_ss_violation}) prior to crack splitting, contributes to the opening of the crack and helps in the evolution of $I_1$ from negative towards positive. This transition triggers rapid damage localization along the diameter, leading to complete splitting of the disk and an abrupt loss of load-bearing capacity. The development of this extended damage zone is consistent with the observations of Kumar et al.~\cite{kumar-2023} for a material with a compressive-to-tensile strength ratio of $\sigma_{cs}/\sigma_{ts}=20$. Finally, Figure~\ref{fig:brazilian_after} shows the resulting diametral splitting pattern, aligned with the fracture patterns reported in the literature. These results demonstrate that the proposed strength-augmented PFF framework captures both the expected material strength and the characteristic fracture response of the Brazilian test.

\subsection{UO$_2$ pellet thermo-mechanical fracture}
\label{subsec:UO2_pellet}

Fracture of ceramic UO$_2$ fuel pellets during the initial rise to power is a well-established phenomenon in light-water reactor fuel performance~\cite{OGUMA198335}. The fission heat generated within the pellet, combined with the relatively low thermal conductivity of UO$_2$, produces a nearly parabolic radial temperature distribution. Consequently, the hotter central region expands more than the cooler periphery, generating hoop tension near the pellet surface while the core remains in compression. Given the relatively low tensile strength of UO$_2$, radial cracks can initiate at the pellet surface even at modest linear powers and subsequently propagate toward the center. This cracking alters the fuel--cladding gap conductance, fuel relocation and, eventually, pellet--cladding mechanical interaction (PCI)~\cite{OGUMA198335,WILLIAMSON2012149}. Predicting the onset and evolution of these cracks is therefore important for fuel performance assessments and has been investigated using both discrete fracture methods and, more recently, phase-field approaches~\cite{OTERKUS201723,jiang-2019,LI2021793,Xiong2024}. Since nucleation is governed primarily by material strength rather than by pre-existing flaws, this problem provides a suitable test of the proposed strength-augmented phase-field formulation.

\begin{figure}[htbp!]
    \centering
    \begin{subfigure}[t]{0.4026\textwidth}
        \centering
        \includegraphics[width=\textwidth]{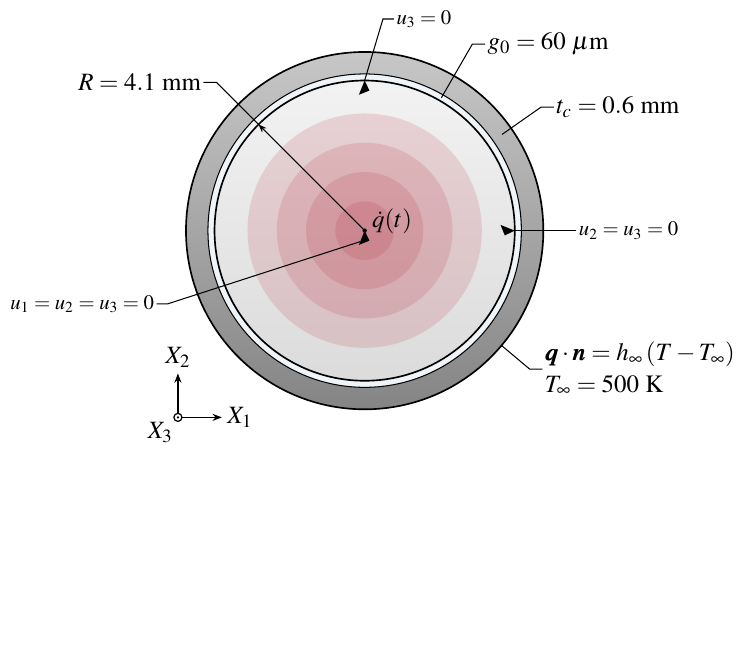}
        \caption{Top view}
        \label{fig:UO2_2D_schematics}
    \end{subfigure}%
    \hfill
    \begin{subfigure}[t]{0.59\textwidth}
        \centering
        \includegraphics[width=\textwidth]{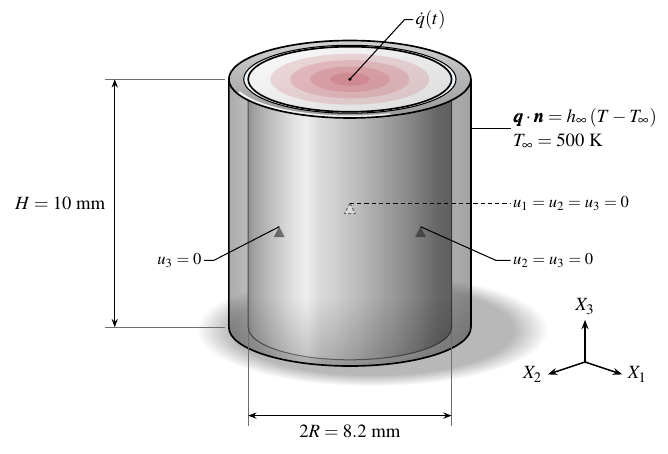}
        \caption{Three-dimensional view}
        \label{fig:UO2_3D_schematics}
    \end{subfigure}

    \vspace{1.5em}

    \begin{subfigure}[b]{0.80\textwidth}
        \centering
        \includegraphics[width=\textwidth]{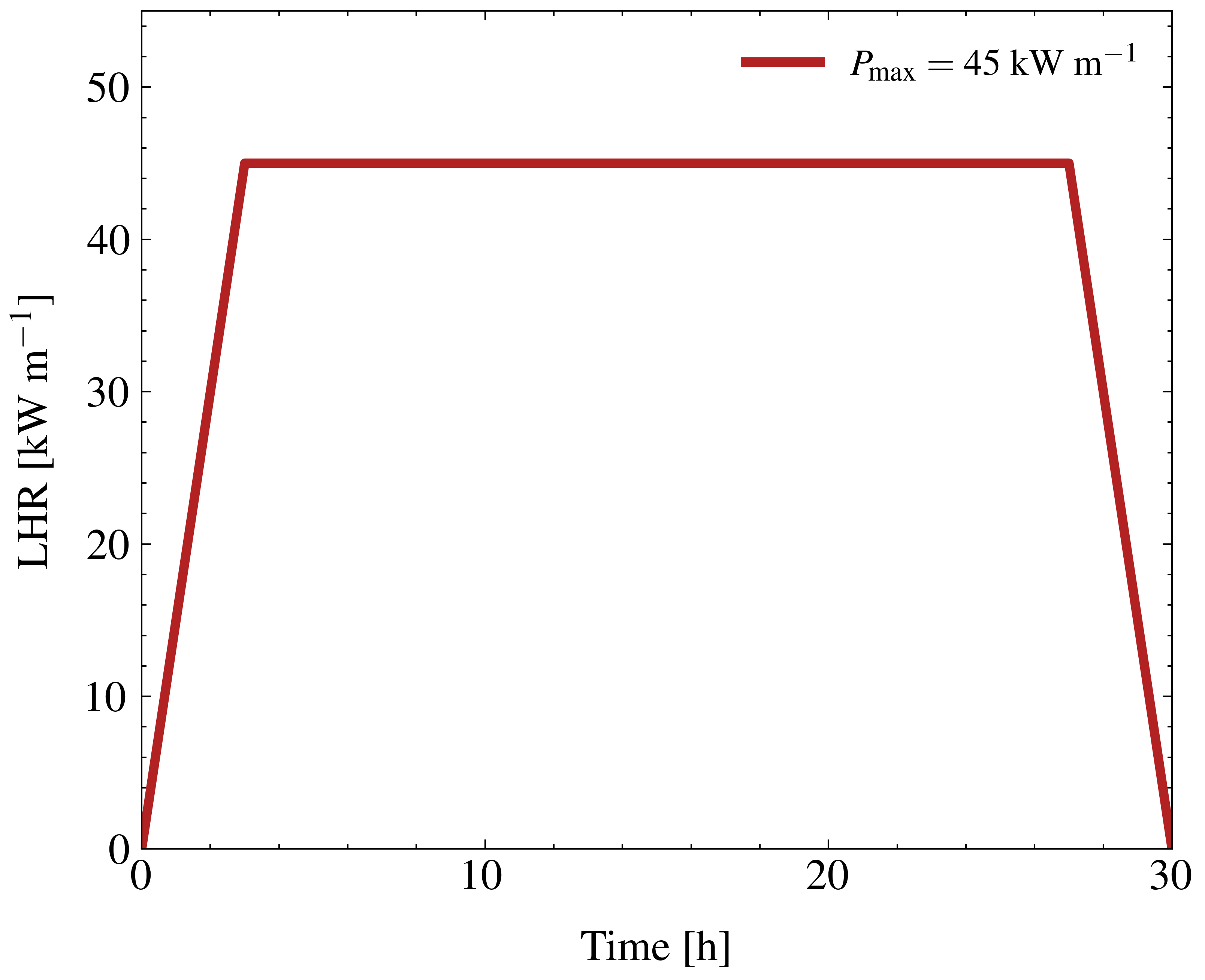}
        \caption{Applied linear heat rate (LHR) over time}
        \label{fig:uo2_LHR}
    \end{subfigure}

    \caption{Computational setup for the UO$_2$ fuel pellet: (a) top view showing the in-plane dimensions, rigid-body constraints, prescribed surface temperature $T=500$~K and volumetric heat source $\dot q(t)=\mathrm{LHR}(t)/\pi R^2$; (b) three-dimensional geometry of the pellet with a height of 10~mm; (c) prescribed linear heat rate with a maximum value of $P_{\max}=45$~kW\,m$^{-1}$, comprising a ramp-up over 0--3~h, a constant-power interval from 3--27~h and a ramp-down over 27--30~h.}
    \label{fig:UO2_geo_bc}
\end{figure}

Following the configuration of Xiong et al.~\cite{Xiong2024}, we consider a full three-dimensional UO$_2$ fuel pellet of radius $R=4.1$ mm and height $H=10$ mm, surrounded by its Zr-alloy cladding of thickness $t_c =0.6$ mm with an initial pellet-cladding gap of $g_0 = 60\,\mathrm{\mu m}$ as shown in the Figure \ref{fig:UO2_2D_schematics}--\ref{fig:UO2_3D_schematics}. No symmetry reduction is employed, allowing cracks to develop freely in all three spatial directions. The pellet is subjected to a spatially uniform volumetric heat source governed by the prescribed power history shown in Figure~\ref{fig:uo2_LHR}. The loading consists of an initial linear ramp-up, a constant-power interval, and a subsequent ramp-down. Heat is conducted through the pellet and cladding, with transfer across the fuel--cladding gap and convective cooling at the outer cladding surface. The pellet end faces are assumed to be adiabatic, representing a pellet within a stack of identical pellets where heat removal occurs predominantly in the radial direction. The initial configuration is considered stress-free at a reference temperature of $T_0=500$ K. The thermal parameters and boundary conditions adopted in the simulation are summarized in Table~\ref{tab:uo2_thermal}.

\begin{table}[htb]
    \centering
    \footnotesize
    \renewcommand{\arraystretch}{1.15}
    \setlength{\tabcolsep}{4pt}
    \caption{Thermal and loading parameters used in the three-dimensional UO$_2$ fuel pellet simulations, following \cite{Xiong2024}.}
    \label{tab:uo2_thermal}
    \begin{tabularx}{\linewidth}{
        >{\raggedright\arraybackslash}p{0.42\linewidth}
        >{\centering\arraybackslash}p{0.20\linewidth}
        >{\centering\arraybackslash}X}
        \toprule
        \textbf{Parameter} & \textbf{Symbol} & \textbf{Value} \\
        \midrule
        \multicolumn{3}{l}{\textit{Thermal boundary conditions}}\\
        Initial temperature & $T_0$ & 500 K \\
        Coolant temperature & $T_\infty$ & 500 K \\
        Gap conductance & $h_{\mathrm{gap}}$ & 1 W\,cm$^{-2}$\,K$^{-1}$ \\
        Outer convection coefficient & $h_\infty$ & $10^4$ W\,m$^{-2}$\,K$^{-1}$ \\
        Pellet end surfaces & -- & Adiabatic \\
        \midrule
        \multicolumn{3}{l}{\textit{Thermal properties}}\\
        \multicolumn{3}{l}{\textbf{UO$_2$ pellet}}\\
        Thermal conductivity & $k$ & 5 W\,m$^{-1}$\,K$^{-1}$ \\
        Specific heat & $c_p$ & 330 J\,kg$^{-1}$\,K$^{-1}$ \\
        Density & $\rho$ & 10.98 g\,cm$^{-3}$ \\
        CTE & $\alpha$ & 1$\times10^{-5}$ K$^{-1}$ \\
        \addlinespace
        \multicolumn{3}{l}{\textbf{Zr-alloy cladding}}\\
        Thermal conductivity & $k$ & 16 W\,m$^{-1}$\,K$^{-1}$ \\
        Specific heat & $c_p$ & 285 J\,kg$^{-1}$\,K$^{-1}$ \\
        Density & $\rho$ & 6.56 g\,cm$^{-3}$ \\
        \bottomrule
    \end{tabularx}
\end{table}

The thermal problem is solved over the entire computational domain, including the pellet, gap, and cladding, although cladding deformation is not modeled. Irradiation-induced swelling, creep, and pellet--cladding mechanical interactions are neglected. The pellet surfaces are traction-free, with only rigid-body motions constrained. An all-hexahedral mesh comprising eight-node elements (HEX8) is employed, with a regularization length of $l=0.1$ mm.

\begin{figure}[htbp!]
    \centering
    \begin{subfigure}[b]{0.28\textwidth}
        \centering
        \includegraphics[width=\textwidth]{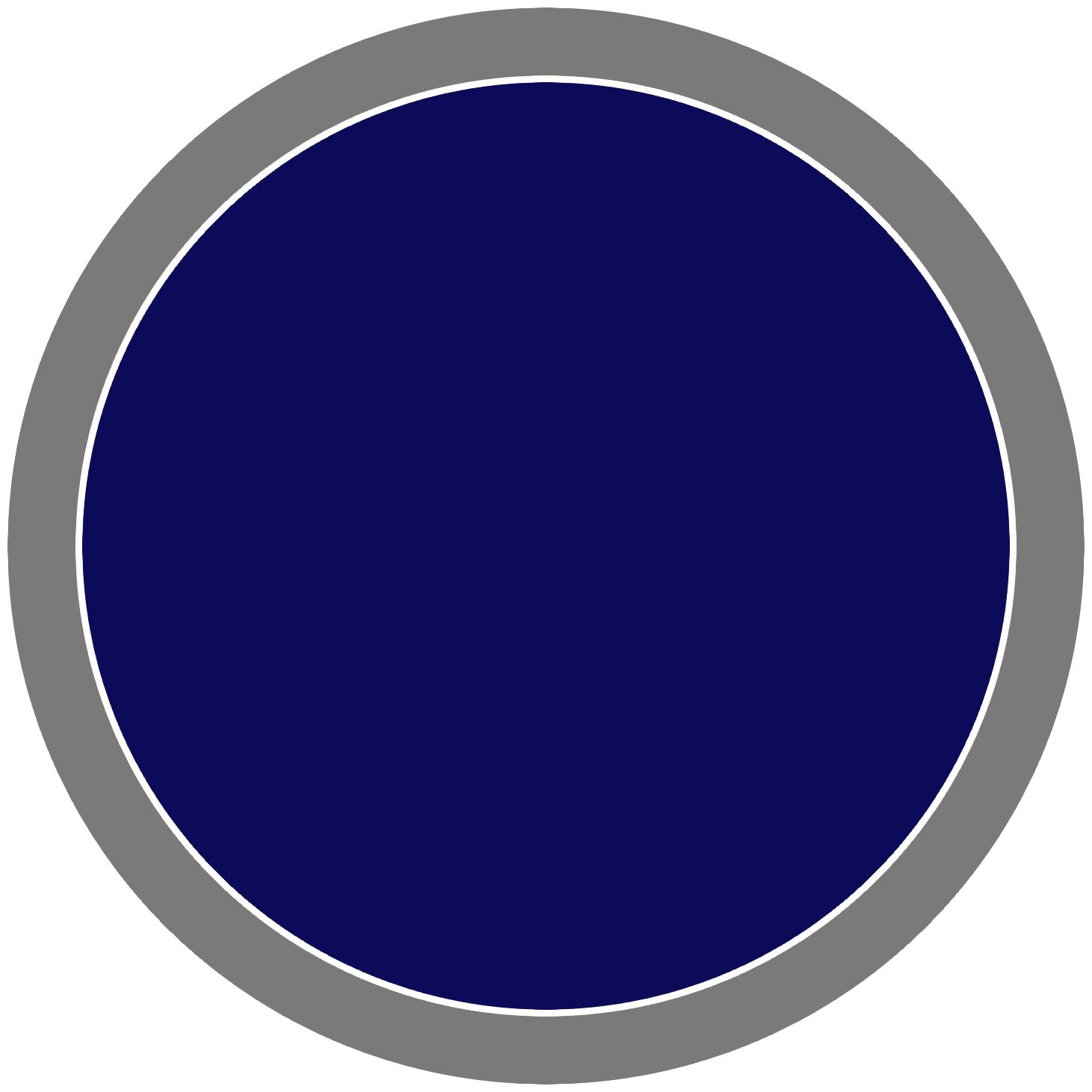}
        \caption{$t = 8.2$ min (intact)}
        \label{fig:uo2_2D_a}
    \end{subfigure}\hfill
    \begin{subfigure}[b]{0.28\textwidth}
        \centering
        \includegraphics[width=\textwidth]{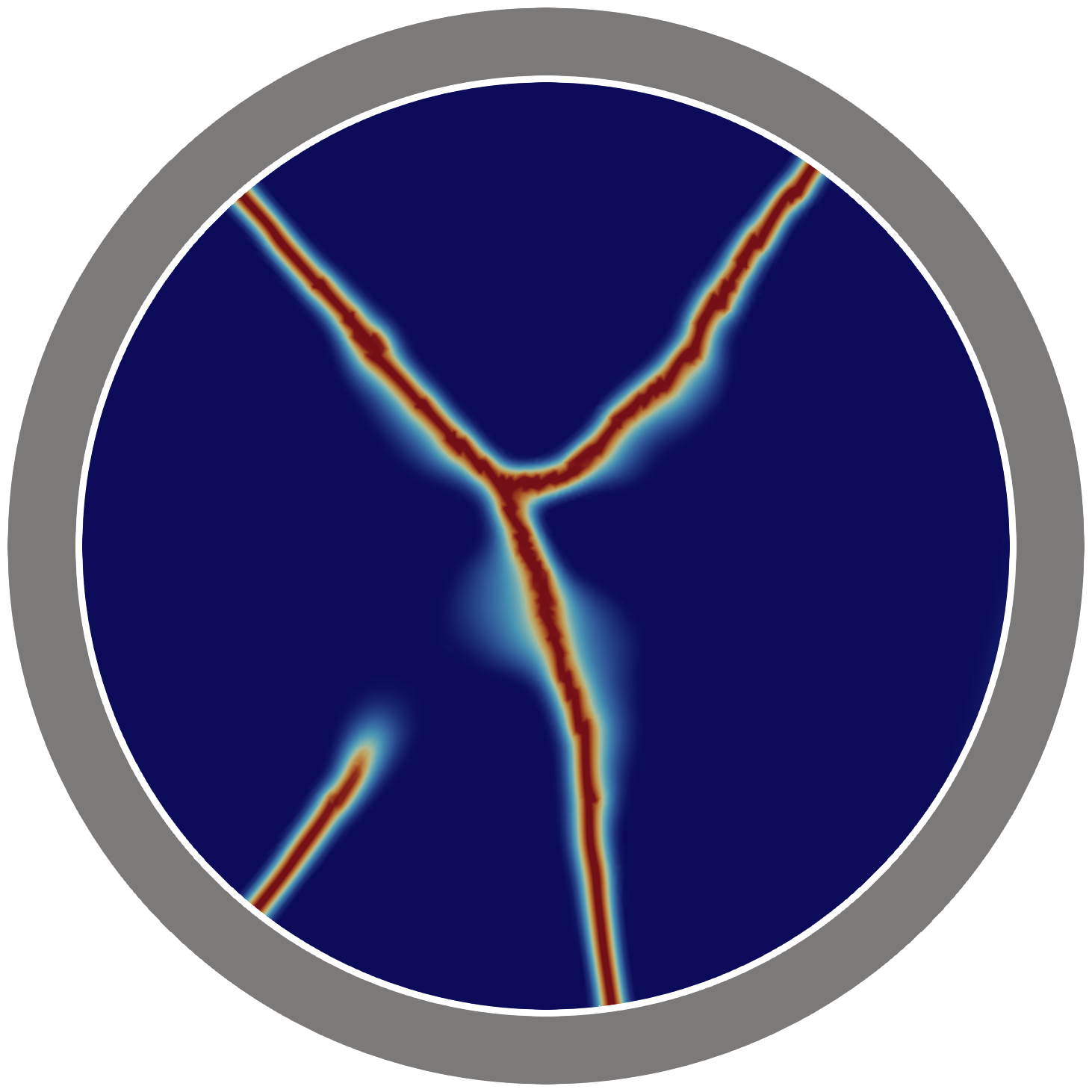}
        \caption{$t = 28.0$ min}
        \label{fig:uo2_2D_b}
    \end{subfigure}\hfill
    \begin{subfigure}[b]{0.28\textwidth}
        \centering
        \includegraphics[width=\textwidth]{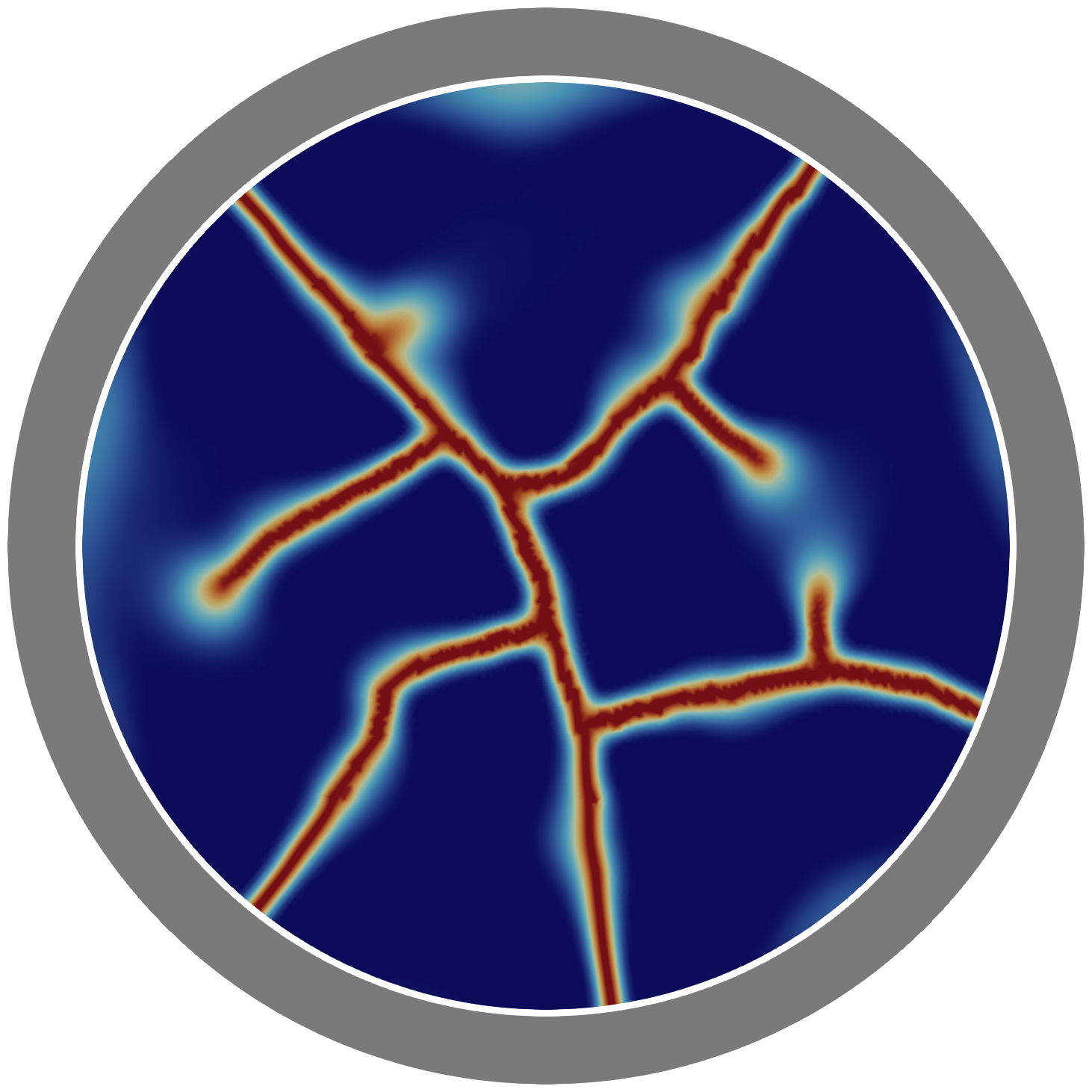}
        \caption{$t = 88.0$ min}
        \label{fig:uo2_2D_c}
    \end{subfigure}\hfill
    \raisebox{0.11\textwidth}{\includegraphics[width=0.08\textwidth]{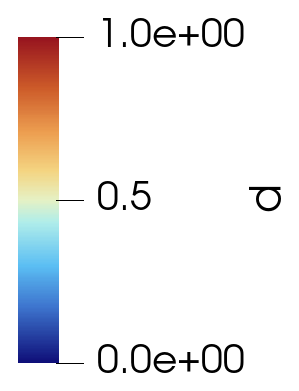}}

    \vspace{0.8em}

    \begin{subfigure}[b]{0.28\textwidth}
        \centering
        \includegraphics[width=\textwidth]{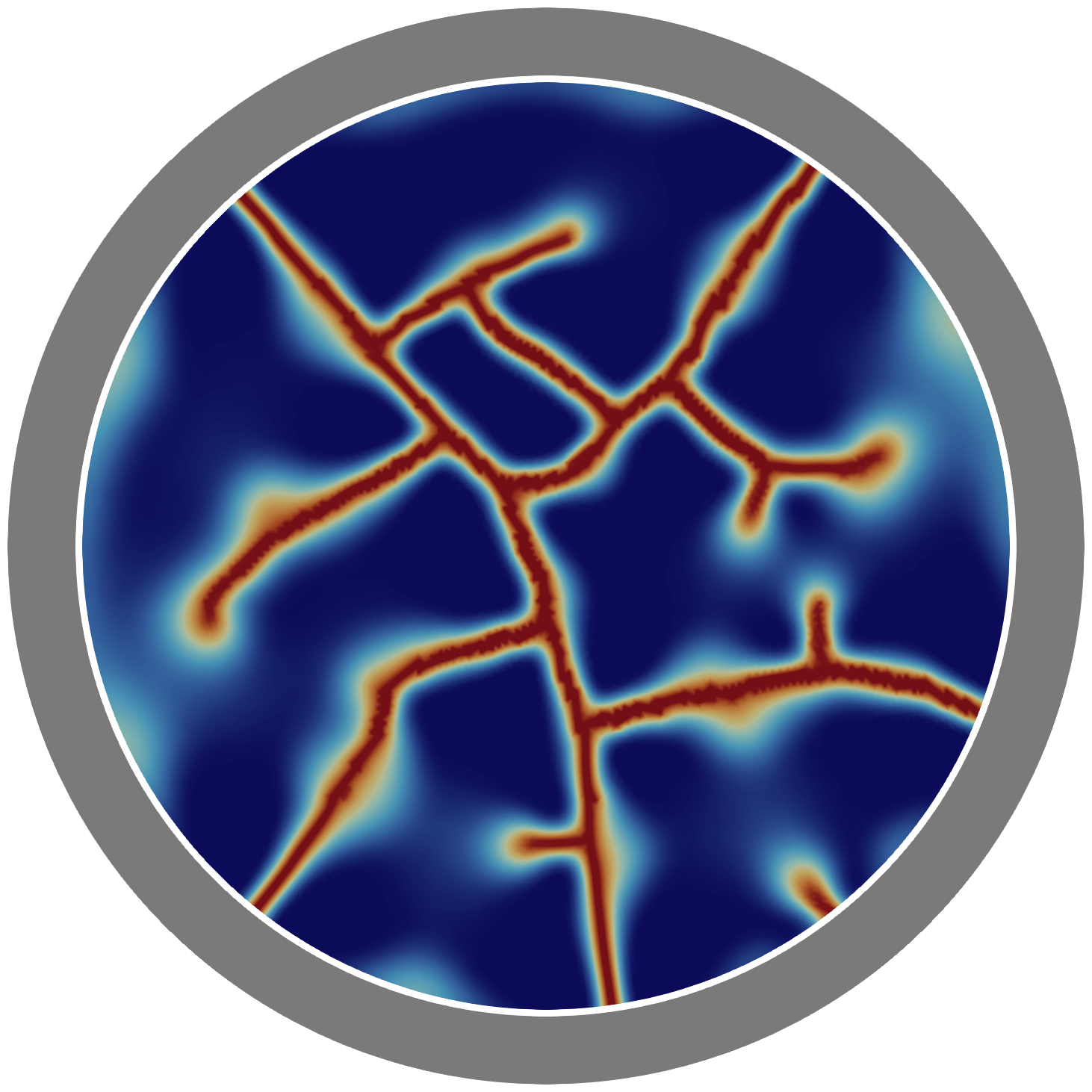}
        \caption{$t = 178.0$ min}
        \label{fig:uo2_2D_d}
    \end{subfigure}\hfill
    \begin{subfigure}[b]{0.28\textwidth}
        \centering
        \includegraphics[width=\textwidth]{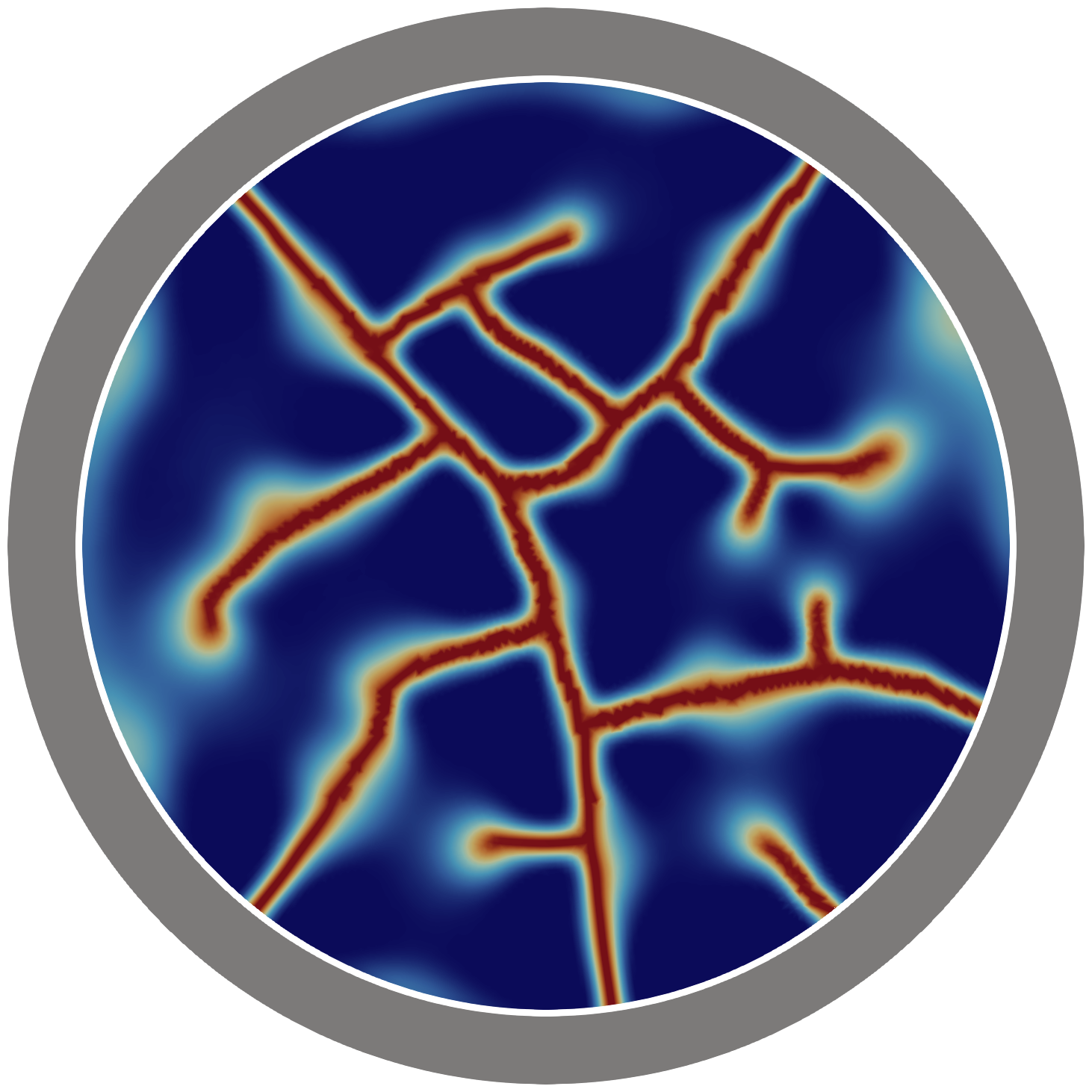}
        \caption{$t = 1615.5$ min}
        \label{fig:uo2_2D_e}
    \end{subfigure}\hfill
    \begin{subfigure}[b]{0.28\textwidth}
        \centering
        \includegraphics[width=\textwidth]{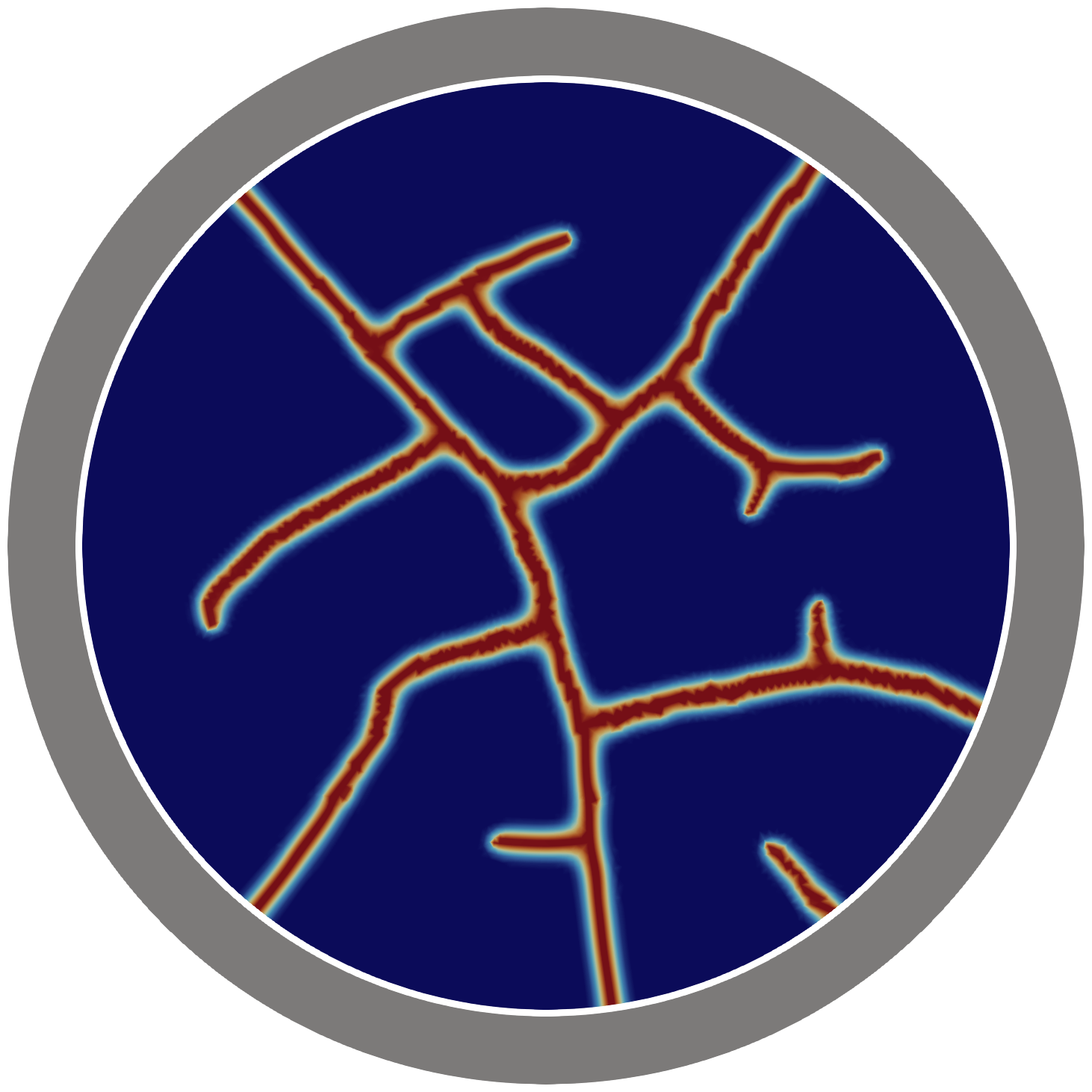}
        \caption{$t = 1800.0$ min}
        \label{fig:uo2_2D_f}
    \end{subfigure}\hfill
    \makebox[0.08\textwidth]{}

    \caption{Evolution of the crack pattern on the upper end face of the UO$_2$ fuel pellet over the power history: the ramp to $P_{\max}=45$~kW\,m$^{-1}$ (0--180~min), the hold until $t = 1620$~min (27~h) and the ramp-down to zero power at $t = 1800$~min (30~h). The phase-field distribution is shown on the pellet, with the cladding indicated in grey: (a) intact configuration; (b) initial radial cracking; (c) crack development during the ramp; (d) end of the ramp; (e) end of the hold, where the pattern is unchanged from (d); (f) end of the ramp-down, where the cracks persist while the surrounding diffuse damage has receded as the stress relaxed.}
    \label{fig:uo2_2D_cracks}
\end{figure}

The predicted crack patterns on the upper end face of the pellet are presented in Figure~\ref{fig:uo2_2D_cracks}, while Figure~\ref{fig:uo2_3D_cracks} shows their three-dimensional evolution together with the corresponding temperature distribution. At $t=8.2$~min ($P=2.1$~kW\,m$^{-1}$), the temperature remains nearly uniform, and the pellet is intact. As the power increases, a radial temperature gradient develops, generating increasing hoop stresses near the pellet surface. Once the tensile strength is reached locally, the phase field begins to localize, and the first fully developed crack ($\phi=1$) appears once the local hoop stress at the pellet surface reaches approximately 59.6~MPa, consistent with the prescribed material strength. The cracks subsequently propagate inward from the pellet surface along its height. By $t=28$~min (Figure~\ref{fig:uo2_3D_cracks}(b)), several radial--axial crack planes have formed, and their opening produces a reduction in the average hoop stress at the pellet surface. With further increases in power, these cracks extend toward the pellet center and undergo branching, while additional cracks nucleate between the existing ones, as shown in Figures~\ref{fig:uo2_3D_cracks}(c) and (d). The cracks do not immediately divide the pellet into separate fragments; instead, they arrest and branch within the compressive core, progressively forming wedge-shaped segments. This is characteristic of the fragmentation patterns observed in UO$_2$ fuel pellets~\cite{OGUMA198335}. During the hold, the crack pattern remains unchanged, as shown in Figure~\ref{fig:uo2_3D_cracks}(e). As the power is ramped down, the thermal stresses relax, and the diffuse damage surrounding the cracks heals, since irreversibility is enforced only once the phase field exceeds 0.95; the cracks themselves are preserved, as shown in Figure~\ref{fig:uo2_3D_cracks}(f). Taken together, Figures~\ref{fig:uo2_2D_cracks} and \ref{fig:uo2_3D_cracks} demonstrate the development of the characteristic radial, axial, and circumferential cracks during the power ramp.

\newcommand{\uoimg}[2]{\includegraphics[width=0.215\textwidth]{Figure/pellet3D_#1_#2.png}}
\newcommand{\uolab}[1]{\raisebox{0.096\textwidth}{\rotatebox[origin=c]{90}{\makebox[0pt]{\footnotesize #1}}}}
\newcommand{\uohead}[1]{\makebox[0.215\textwidth]{\scriptsize #1}}
\newcommand{\uorow}[2]{\uolab{#2} & \uoimg{real}{#1} & \uoimg{d}{#1} & \uoimg{iso}{#1} & \uoimg{T}{#1} \\[-0.3em]}
\begin{figure}[htbp!]
    \centering
    \setlength{\tabcolsep}{2pt}
    \begin{tabular}{@{}c c c c c@{}}
         & \uohead{Cracked pellet ($\phi < 0.95$)} & \uohead{Phase field $\phi$} & \uohead{Crack planes ($\phi = 0.95$)} & \uohead{Temperature $T$ (K)} \\[0.3em]
        \uorow{t08p2min}{\scriptsize(a) $t = 8.2$ min}
        \uorow{t28p0min}{\scriptsize(b) $t = 28.0$ min}
        \uorow{t88p0min}{\scriptsize(c) $t = 88.0$ min}
        \uorow{t178p0min}{\scriptsize(d) $t = 178.0$ min}
        \uorow{t1615p5min}{\scriptsize(e) $t = 1615.5$ min}
        \uorow{t1800p0min}{\scriptsize(f) $t = 1800.0$ min}
        & & \includegraphics[width=0.2\textwidth]{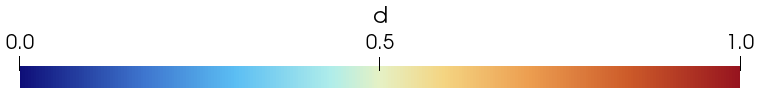} & & \includegraphics[width=0.2\textwidth]{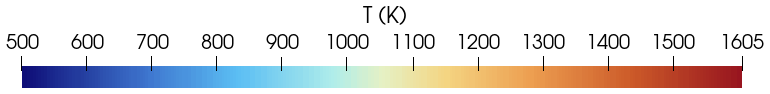} \\
    \end{tabular}
    \caption{Three-dimensional fracture evolution in the UO$_2$ fuel pellet over the power history: the ramp to $P_{\max}=45$~kW\,m$^{-1}$ (0--180~min), the hold until $t = 1620$~min (27~h) and the ramp-down to zero power at $t = 1800$~min (30~h). From left to right: cracked pellet identified by $\phi<0.95$; phase-field distribution on the external pellet surface; internal crack planes represented by $\phi=0.95$ isosurfaces within the translucent pellet; and the corresponding temperature field. (a) Intact configuration; (b) initial radial cracking; (c) crack development during the ramp; (d) end of the ramp; (e) end of the hold, where the crack pattern is unchanged from (d); (f) end of the ramp-down, where the cracks ($\phi \geq 0.95$) persist while the surrounding diffuse damage has receded due to stress relaxation.}
    \label{fig:uo2_3D_cracks}
\end{figure}

\begin{figure}[htbp!]
    \centering
    \begin{subfigure}[b]{0.45\textwidth}
        \centering
        \includegraphics[height=0.95\linewidth]{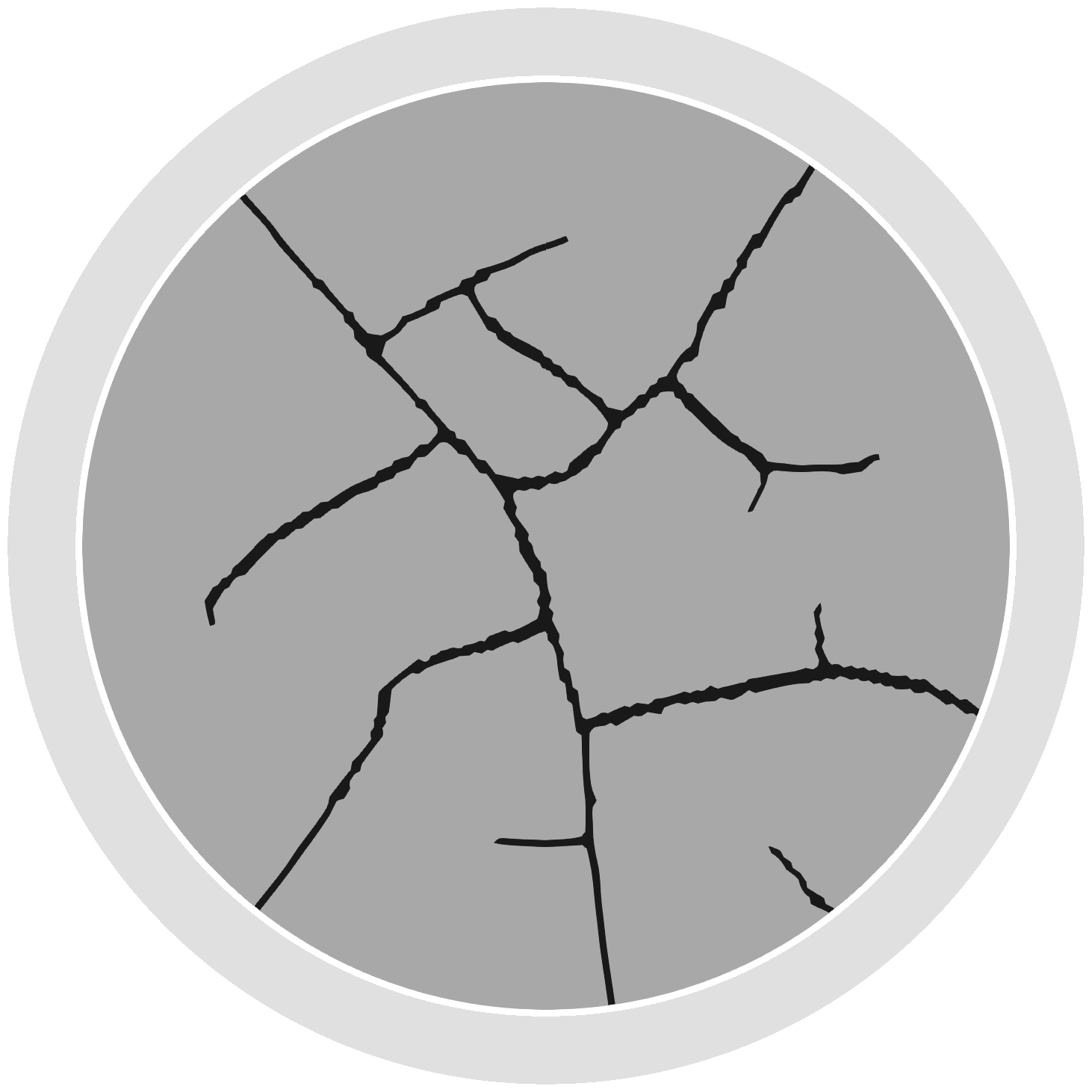}
        \caption{Simulation}
        \label{fig:uo2_compare_sim}
    \end{subfigure}\hspace{0.03\textwidth}
    \begin{subfigure}[b]{0.45\textwidth}
        \centering
        \includegraphics[height=0.95\linewidth]{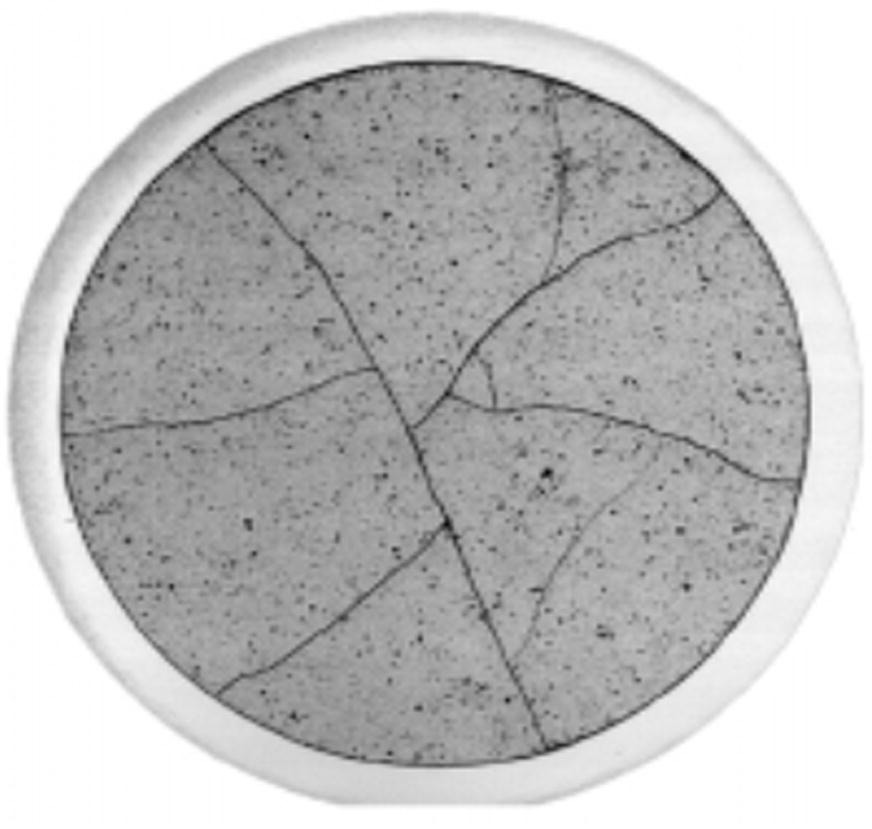}
        \caption{Experiment \cite{MICHEL20083581}}
        \label{fig:uo2_compare_expt}
    \end{subfigure}
    \caption{Comparison of fracture morphology in the UO$_2$ fuel pellet: (a) numerical prediction on the top face at the end of the power history ($t = 1800$~min), after the ramp-down to zero power, distinguishing the surrounding material ($\phi<0.95$, grey), regularized crack regions ($\phi\geq0.95$, dark) and cladding (light grey); (b) corresponding crack configuration documented experimentally~\cite{MICHEL20083581}. The experimental figure is adapted from \cite{OTERKUS201723,MICHEL20083581}.}
    \label{fig:uo2_compare}
\end{figure}

Finally, Figure~\ref{fig:uo2_compare} compares the predicted crack pattern on the upper end face of the pellet with an experimentally observed configuration obtained from post-irradiation examination (PIE)~\cite{OTERKUS201723,MICHEL20083581}. The simulation reproduces the main features of the observed radial cracking pattern, showing qualitative agreement with the experiment. Similar to the micrograph, the simulation also depicts six dominant radial cracks. The predicted cracks appear wider than those in the micrograph, as their apparent width is governed by the regularization length $l$ rather than by the physical crack opening. Nevertheless, the comparison demonstrates that the proposed strength-augmented formulation can predict crack nucleation and subsequent propagation without introducing pre-existing flaws or prescribing crack paths, while reproducing the characteristic fracture morphology of UO$_2$ fuel pellets in a fully three-dimensional thermo-mechanical setting.

\subsection{Graphite reflector brick thermo-mechanical and irradiation fracture}
\label{subsec:graphite_reflector}

Finally, to further demonstrate the applicability of the strength-augmented PFF framework to complex fracture problems involving thermo-mechanical loading and irradiation-induced dimensional changes, we consider the fracture of a Very High Temperature Reactor (VHTR) graphite reflector brick. A VHTR is a Generation IV, graphite-moderated, helium-cooled nuclear reactor designed to operate at very high outlet temperatures, enabling the simultaneous production of electricity and hydrogen. The graphite reflector blocks surrounding the fuel elements are exposed to spatial temperature gradients and irradiation-induced dimensional changes throughout reactor operation, both of which can significantly affect their structural integrity. We therefore employ the proposed strength-augmented PFF framework to investigate the resulting fracture response. Spencer et al.~\cite{spencer_grizzly} previously studied this problem using extended finite element (XFEM) and smeared-cracking approaches. Although both methods predicted crack initiation along the same fuel-facing surfaces of the reflector, the resulting fracture patterns differed considerably. Nevertheless, both approaches predicted the onset of cracking at approximately 8 years of reactor operation. Here, we employ a three-dimensional setup of the strength-augmented PFF framework to obtain qualitative agreement with the results reported by Spencer et al.~\cite{spencer_grizzly}.

\begin{figure}[htbp!]
    \centering
    \begin{subfigure}[t]{0.4026\textwidth}
        \centering
        \includegraphics[width=\textwidth]{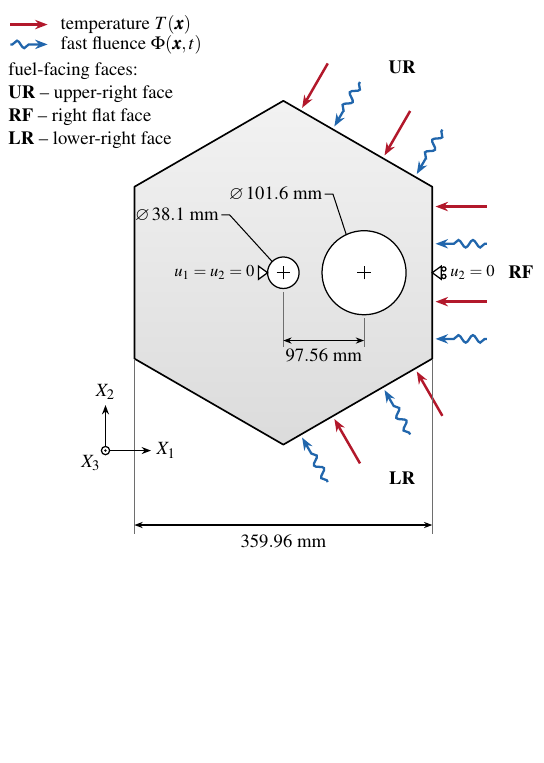}
        \caption{Top view}
        \label{fig:graphite_reflector_top}
    \end{subfigure}
    \begin{subfigure}[t]{0.59\textwidth}
        \centering
        \includegraphics[width=\textwidth]{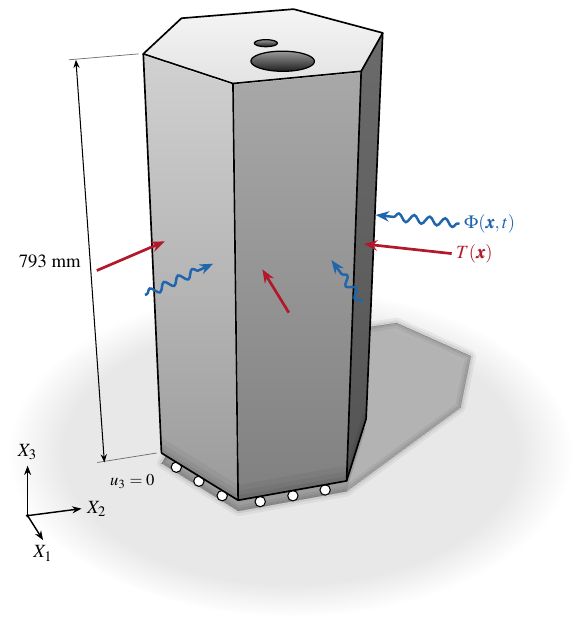}
        \caption{Three-dimensional view}
        \label{fig:graphite_reflector_side}
    \end{subfigure}

    \vspace{1.2em}

    \caption{Geometry and boundary conditions of the VHTR graphite reflector brick: (a) top view showing the in-plane dimensions and rigid-body constraints. The prescribed temperature field $T(\bm{x})$ and fast-neutron fluence $\Phi(\bm{x},t)$ decay with distance from the three fuel-facing surfaces: upper-right (UR), right flat (RF), and lower-right (LR); (b) three-dimensional representation of the complete reflector brick with a height of 793 mm.}
    \label{fig:graphite_reflector_geo_bc}
\end{figure}

The reflector brick, manufactured from H-451 nuclear-grade graphite, is a hexagonal specimen with a length of 793 mm and a flat-to-flat dimension of 359.96 mm. It contains a fuel-handling hole of radius 38.10 mm and a control-rod channel of radius 101.60 mm. The specimen geometry and dimensions are illustrated in the top and three-dimensional views in Figures~\ref{fig:graphite_reflector_top} and \ref{fig:graphite_reflector_side}, respectively, with the coordinate axes indicated. The material properties of H-451 nuclear-grade graphite used in this work are summarized in Table~\ref{table:mat_prop}.

\begin{figure}[htbp!]
    \centering
    \begin{subfigure}[t]{0.49\textwidth}
        \centering
        \includegraphics[width=\textwidth,trim=20cm 5cm 20cm 5cm,clip]{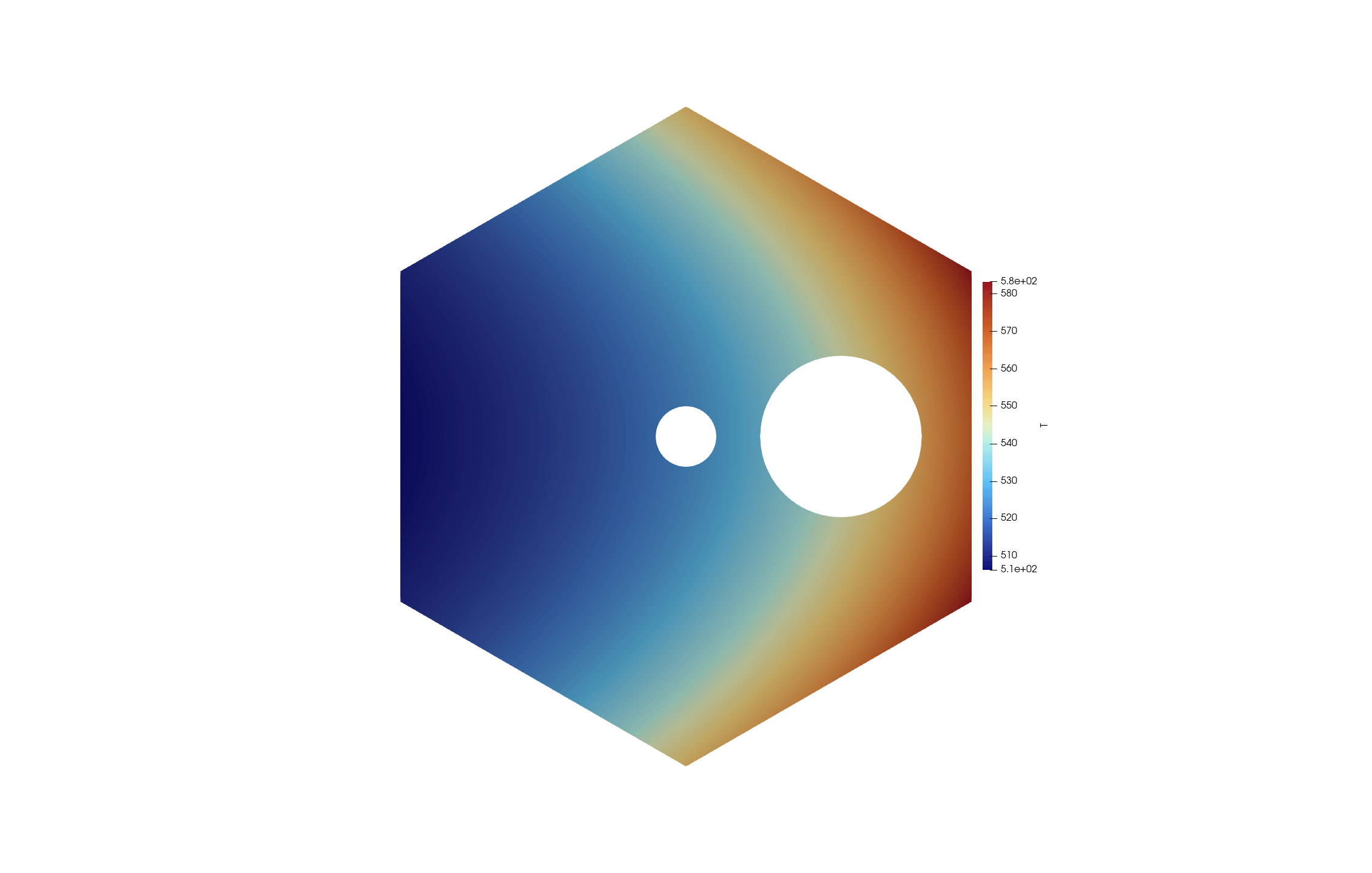}
        \caption{Steady-state temperature $T_{\infty}(\bm{x})$}
        \label{fig:graphite_reflector_T}
    \end{subfigure}
    \begin{subfigure}[t]{0.49\textwidth}
        \centering
        \includegraphics[width=\textwidth,trim=20cm 5cm 20cm 5cm,clip]{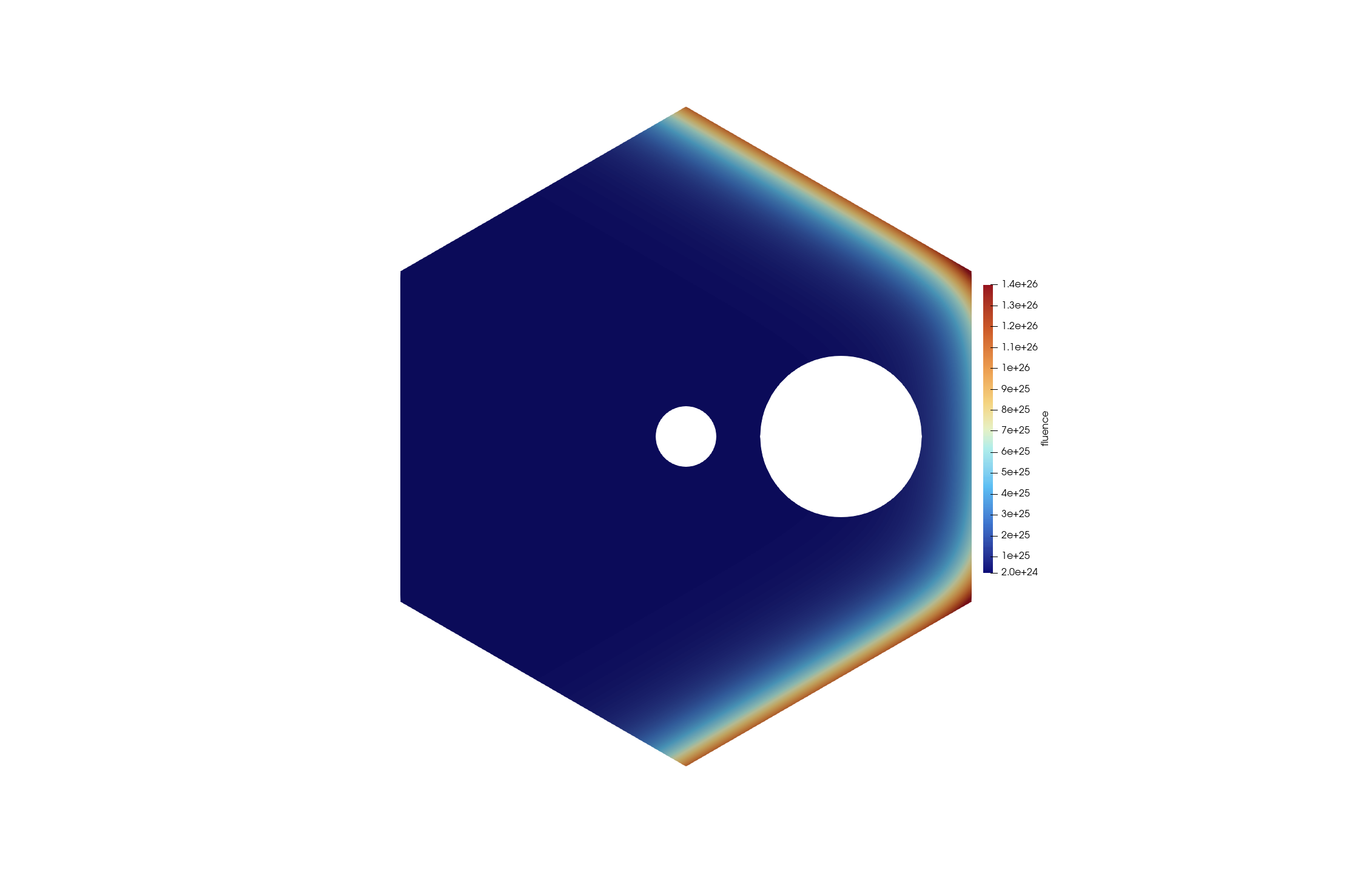}
        \caption{End-of-life fluence field $\Phi_{\mathrm{end}}(\bm{x})$}
        \label{fig:graphite_reflector_fluence}
    \end{subfigure}

    \vspace{1.2em}

    \caption{Spatial distributions of temperature and neutron fluence in the VHTR graphite reflector brick: (a) steady-state temperature distribution, $T_{\infty}(\bm{x})$; (b) neutron fluence distribution, $\Phi_{\mathrm{end}}(\bm{x})$, at the end of 30 years of reactor operation.}
    \label{fig:graphite_reflector_T_fluence}
\end{figure}

Spencer et al.~\cite{spencer_grizzly} prescribed the spatial temperature distribution $T(\bm{x})$ and neutron fluence field $\Phi(\bm{x},t)$ based on the information reported in \cite{Bratton_2009}, while also accounting for irradiation-induced creep. In the present work, owing to the limited information available on the applied boundary conditions in \cite{spencer_grizzly}, we employ least-squares fitting to reconstruct the steady-state temperature distribution, $T_{\infty}(\bm{x})$, and the end-of-life neutron fluence field, $\Phi_{\mathrm{end}}(\bm{x})$, from Figure 17 of the aforementioned study. Both fields are reproduced with negligible fitting errors. Expressing the spatial distributions as the sum of contributions from the three fuel-facing surfaces, namely, upper-right (UR), right flat (RF), and lower-right (LR), identified in Figure~\ref{fig:graphite_reflector_top}, the resulting expressions are provided below to facilitate reproducibility.

\begin{align}
    T_{\infty}(\bm{x})
    &= 765.7
    + 51.58\left(2^{-d_{\mathrm{UR}}/87.2}
    + 2^{-d_{\mathrm{LR}}/87.2}\right) \notag\\
    &\quad + 26.77\cdot 2^{-d_{\mathrm{RF}}/87.2}
    \quad [\si{K}], \label{eq:temp_fit}\\
    \Phi_{\mathrm{end}}(\bm{x})
    &= \min\Bigl[1.4\times10^{26}, \notag\\
    &\qquad 1.10\times10^{26}
    \left(2^{-d_{\mathrm{UR}}/12.3}
    + 2^{-d_{\mathrm{LR}}/12.3}\right) \notag\\
    &\qquad + 4.3\times10^{25}\cdot 2^{-d_{\mathrm{RF}}/12.3}
    + 2\times10^{24}\Bigr]
    \quad [\si{n/m^2}], \label{eq:fluence_fit}
\end{align}
where $T_{\infty}(\bm{x})$ and $\Phi_{\mathrm{end}}(\bm{x})$ denote the steady-state temperature and the neutron fluence at the end of 30 years of reactor operation, respectively. The quantities $d_{\mathrm{RF}}$, $d_{\mathrm{UR}}$, and $d_{\mathrm{LR}}$ represent the distances, in mm, from the corresponding fuel-facing surfaces, as indicated in Figure~\ref{fig:graphite_reflector_top}. The temperature and fluence distributions from Figure 17 of \cite{spencer_grizzly}, reconstructed using Eqs.~\eqref{eq:temp_fit} and \eqref{eq:fluence_fit}, are presented in Figures~\ref{fig:graphite_reflector_T} and \ref{fig:graphite_reflector_fluence}, respectively.

To introduce the temporal evolution of these fields, we adopt the following prescribed distributions:
\begin{align}
    T(\bm{x},t)
    &= T_{\mathrm{ref}}
    + \min\left(\dfrac{t}{0.1},\,1\right)
    \big(T_{\infty}(\bm{x})-T_{\mathrm{ref}}\big),\\
    \Phi(\bm{x},t)
    &= t\,\Phi_{\mathrm{end}}(\bm{x}),
\end{align}
where $T_{\mathrm{ref}}=\SI{298}{\kelvin}$ is the reference stress-free temperature, and the normalized time $t\in[0,1]$ represents the 30-year reactor operating period. Both fields are assumed to vary along the $\bm{X}_1$ and $\bm{X}_2$ directions while remaining uniform along $\bm{X}_3$.

Given the prescribed temperature and fluence distributions, the irradiation-induced dimensional change of H-451 graphite is determined using the design equation in the Graphite Design Handbook~\cite{Graphite_design_handbook} (Eq.~4-20). This relation expresses the linear dimensional change, $\varepsilon_I=\Delta\ell/\ell$, in percent, as a cubic polynomial in the fast-neutron fluence:
\begin{equation}
  \varepsilon_I(T_\phi,\Phi)
  = a_1(T_\phi)\,\Phi
  + a_2(T_\phi)\,\Phi^2
  + a_3(T_\phi)\,\Phi^3,
  \label{eq:dimchange}
\end{equation}
where $\Phi$ is the fast-neutron fluence expressed in units of $10^{25}\,\si{n/m^2}$, and $T_\phi=T[\si{K}]-273$. The temperature-dependent coefficients, obtained using the radial-direction constants reported in Table~4.6-1 of \cite{Graphite_design_handbook}, are given by
\begin{align}
  a_1 &= 1.15132 - 8.2968\times10^{-3}\,T_\phi
       + 1.7060\times10^{-5}\,T_\phi^2 \notag\\
      &\quad - 1.2645\times10^{-8}\,T_\phi^3
       + 2.7657\times10^{-12}\,T_\phi^4,\\
  a_2 &= 0.39177 - 3.6540\times10^{-3}\,T_\phi
       + 1.2750\times10^{-5}\,T_\phi^2 \notag\\
      &\quad - 2.0230\times10^{-8}\,T_\phi^3
       + 1.4233\times10^{-11}\,T_\phi^4
       - 3.5768\times10^{-15}\,T_\phi^5,\\
  a_3 &= 1.3110\times10^{-2}
       - 1.8768\times10^{-4}\,T_\phi
       + 1.0199\times10^{-6}\,T_\phi^2 \notag\\
      &\quad - 2.7004\times10^{-9}\,T_\phi^3
       + 3.6498\times10^{-12}\,T_\phi^4 \notag\\
      &\quad - 2.3579\times10^{-15}\,T_\phi^5
       + 5.7329\times10^{-19}\,T_\phi^6.
\end{align}

While the thermally induced eigenstrain is prescribed according to Eq.~\eqref{eq:thermal_strain}, the coefficient of thermal expansion (CTE), $\alpha$, of H-451 graphite is temperature-dependent. The corresponding thermal properties used in this work are summarized in Table~\ref{tab:h451_thermal}. The irradiation-induced creep considered in \cite{spencer_grizzly} is neglected in the present simulations. Exploiting the geometric symmetry of the reflector around $\textit{$\bm{X_1X_2}$}$, only one-half of the three-dimensional graphite brick is modeled. A regularization length of $l=4$ mm is adopted, and the computational domain is discretized using eight-node hexahedral (HEX8) elements.

\begin{table}[htbp]
  \centering
  \caption{Thermal properties of H-451 graphite used in the simulations. Thermal strains are taken from Table~4.4-1 of the Graphite Design Handbook~\cite{Graphite_design_handbook}. The mean CTE, $\bar{\alpha}(T)$, is calculated from the average of the axial and radial thermal strains.}
  \label{tab:h451_thermal}
  \small
  \setlength{\tabcolsep}{4pt}
  \begin{tabular}{@{}l *{8}{S[table-format=4.0]}@{}}
    \toprule
    $T$ (\si{K}) & {373} & {473} & {573} & {673} & {773} & {873} & {973} & {1073} \\
    \midrule
    $\varepsilon_{\mathrm{th}}^{\mathrm{axial}}$ ($10^{-3}$)  & {0.26} & {0.60} & {1.00} & {1.42} & {1.88} & {2.35} & {2.83} & {3.35} \\
    $\varepsilon_{\mathrm{th}}^{\mathrm{radial}}$ ($10^{-3}$) & {0.32} & {0.74} & {1.20} & {1.68} & {2.19} & {2.75} & {3.32} & {3.88} \\
    $\bar{\alpha}(T)$ ($10^{-6}\,\si{\per\kelvin}$)           & {3.867} & {3.829} & {4.000} & {4.133} & {4.284} & {4.435} & {4.556} & {4.665} \\
    \midrule
    Reference temperature $T_{\mathrm{ref}}$ & \multicolumn{8}{l}{\SI{298}{K} (zero thermal strain; stress-free state)} \\
    Operating temperature & \multicolumn{8}{l}{\SIrange{783}{856}{K} (prescribed field)} \\
    \bottomrule
  \end{tabular}
\end{table}

The three-dimensional reflector model is simulated over the full 30-year reactor operating period under the prescribed temperature and neutron fluence fields. The results indicate that crack nucleation and subsequent propagation are driven by violations of the material strength surface, arising from tensile stresses associated with the spatially nonuniform irradiation-induced dimensional changes. In particular, the higher fluence levels near the fuel-facing surfaces generate the stress concentrations responsible for fracture initiation. These observations are consistent with the XFEM and smeared-cracking predictions reported by Spencer et al.~\cite{spencer_grizzly}. However, the first cracks in our simulations appear at approximately 7.2 years, somewhat earlier than the 8-year onset reported in the literature. This difference is physically reasonable, as irradiation-induced creep, which is known to relax the stress states responsible for crack nucleation, is not incorporated in the present model.

Although the predicted radial fracture patterns do not exactly reproduce either the XFEM or smeared-cracking results, they exhibit qualitative agreement with both approaches. These differences can be attributed, at least in part, to the distinct ways in which the respective fracture formulations interact with the spatially varying strength distribution and the resulting stress states \cite{spencer_grizzly}. Nevertheless, the simulations reproduce the characteristic development of multiple radial cracks, with two cracks extending toward the fuel-handling hole near the upper and lower faces by the end of the 30-year operating period. This behavior is also consistent with the three-dimensional results reported in the literature, which show greater crack penetration near the top and bottom faces of the reflector.

\begin{figure}[htbp!]
    \centering
    \providecommand{\heximg}[1]{\includegraphics[width=\textwidth,trim=438 43 439 42,clip]{#1}}
    \begin{subfigure}[b]{0.31\textwidth}
        \centering
        \heximg{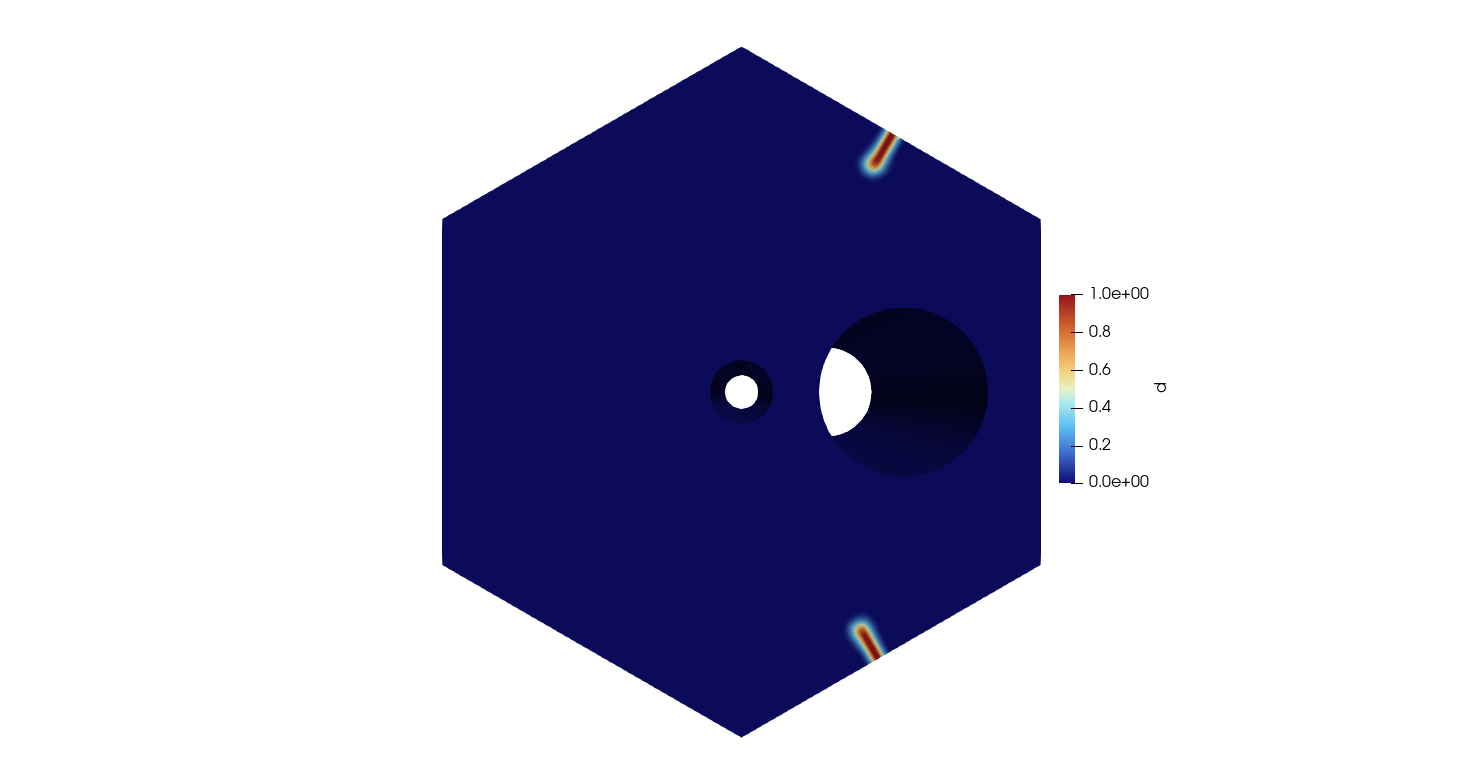}
        \caption{$t = 7.2$ years}
        \label{fig:reflector_d_t7p2}
    \end{subfigure}
    \hfill
    \begin{subfigure}[b]{0.31\textwidth}
        \centering
        \heximg{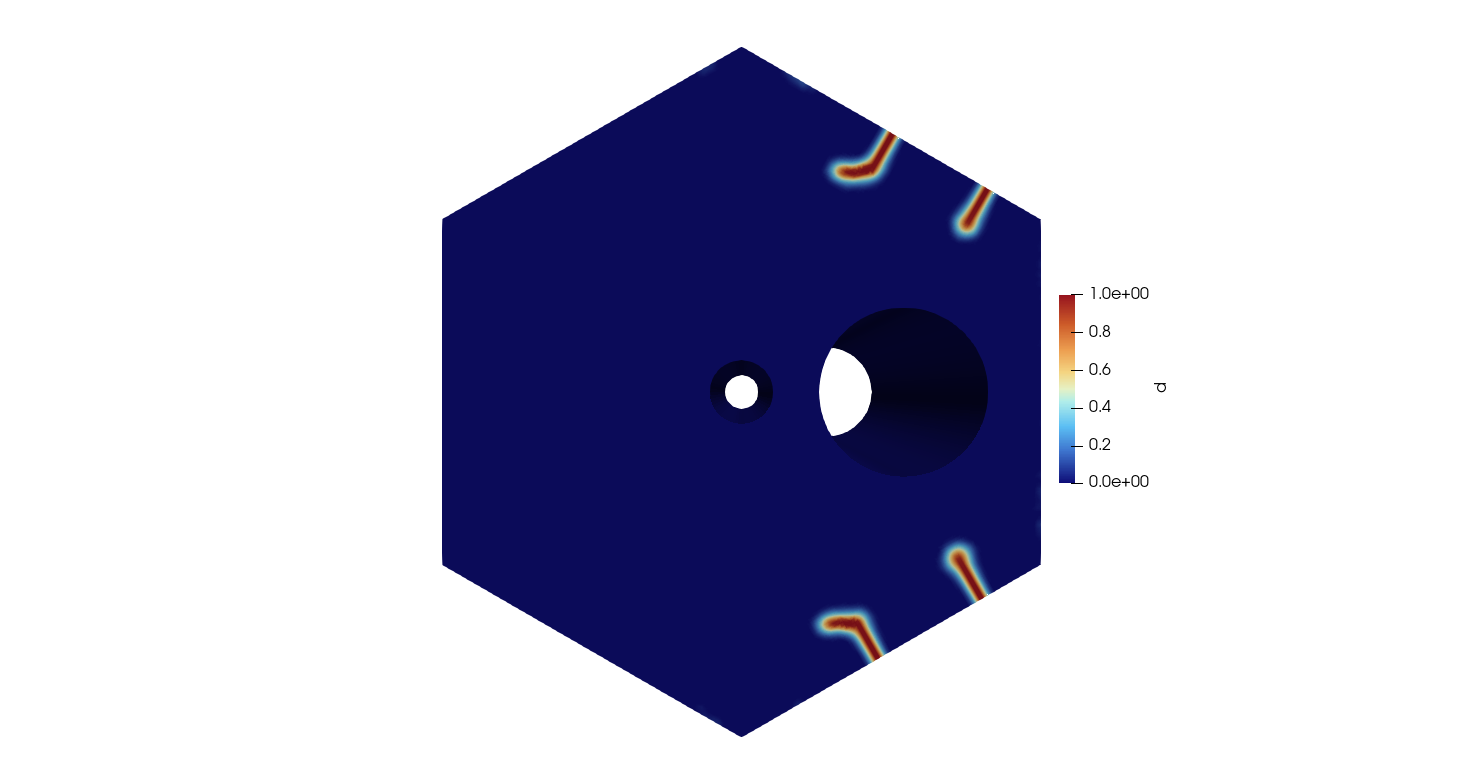}
        \caption{$t = 11.74$ years}
        \label{fig:reflector_d_t11p74}
    \end{subfigure}
    \hfill
    \begin{subfigure}[b]{0.31\textwidth}
        \centering
        \heximg{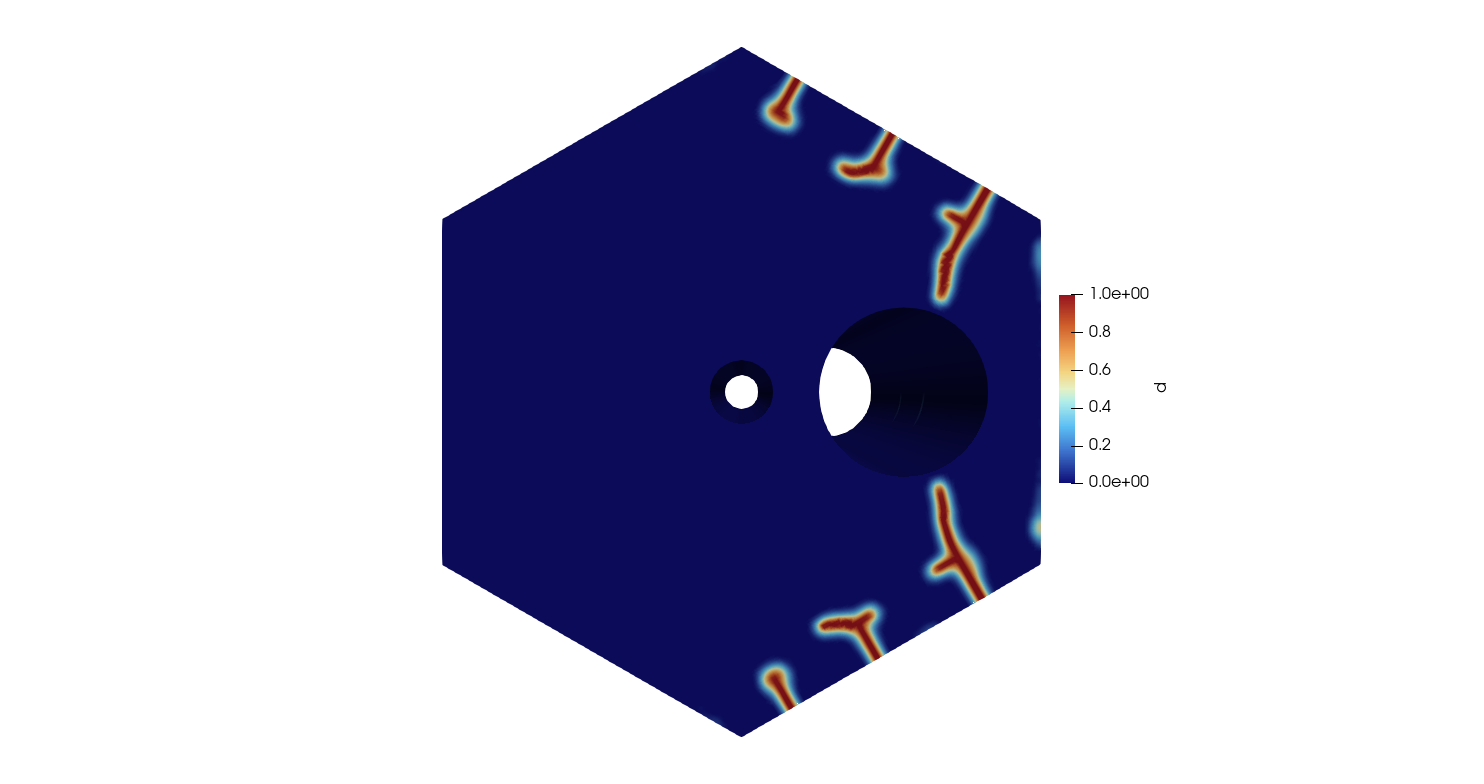}
        \caption{$t = 22.24$ years}
        \label{fig:reflector_d_t22p24}
    \end{subfigure}

    \vspace{1.2em}

    \begin{subfigure}[b]{0.31\textwidth}
        \centering
        \heximg{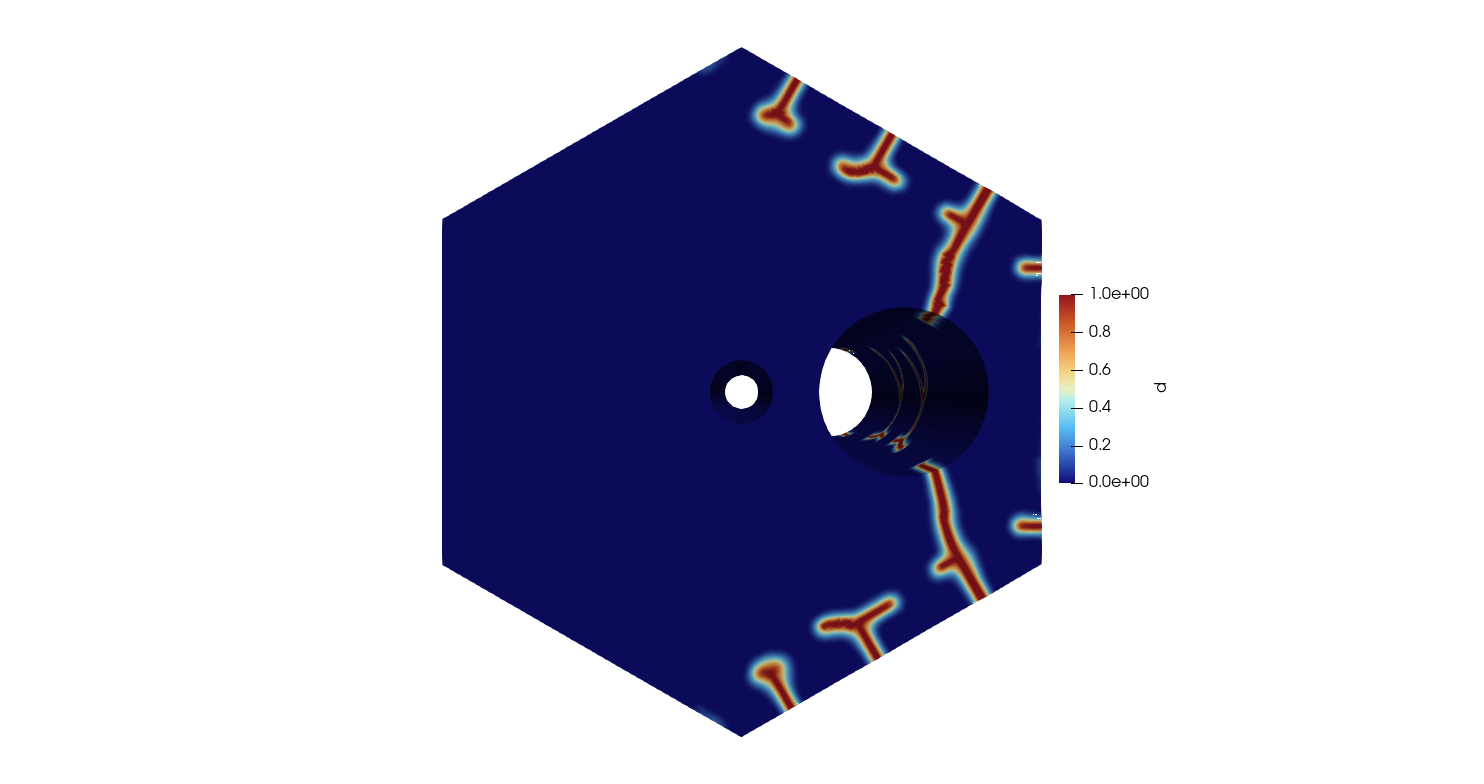}
        \caption{$t = 30$ years}
        \label{fig:reflector_d_t30}
    \end{subfigure}
    \hspace{0.02\textwidth}
    \raisebox{0.115\textwidth}{%
        \includegraphics[height=0.17\textwidth,trim=1056 298 314 284,clip]{Figure/top_view_d_orig_7.2.png}}
    \hspace{0.02\textwidth}
    \begin{subfigure}[b]{0.31\textwidth}
        \centering
        \includegraphics[width=\textwidth,trim=458 43 458 43,clip]{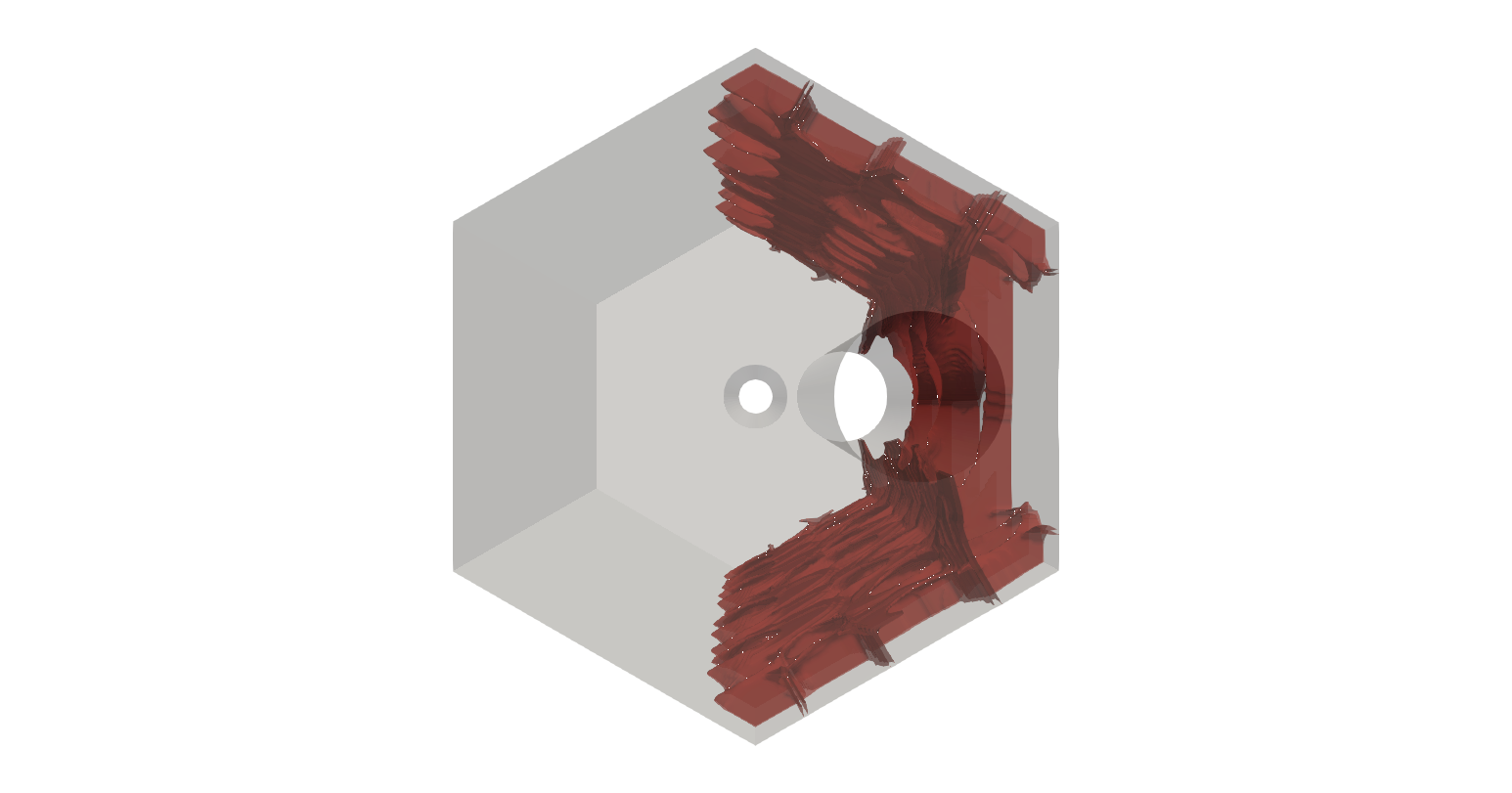}
        \caption{fracture planes, $t = 30$ years}
        \label{fig:reflector_fracture_planes}
    \end{subfigure}

    \caption{Phase-field fracture evolution of radial cracks in the VHTR graphite reflector brick (top view): Phase field $\phi$ at (a) $t = 7.2$, (b) $11.74$, (c) $22.24$ and (d) $30$ years. Cracks nucleate at the UR and LR fuel-facing faces and propagate inward under the combined thermal and irradiation eigenstrains; (e) Fracture planes after 30 years.}
    \label{fig:reflector_fracture_evolution}
\end{figure}

\begin{figure}[htbp!]
    \centering
    \begin{subfigure}[b]{0.26\textwidth}
        \centering
        \includegraphics[width=\textwidth]{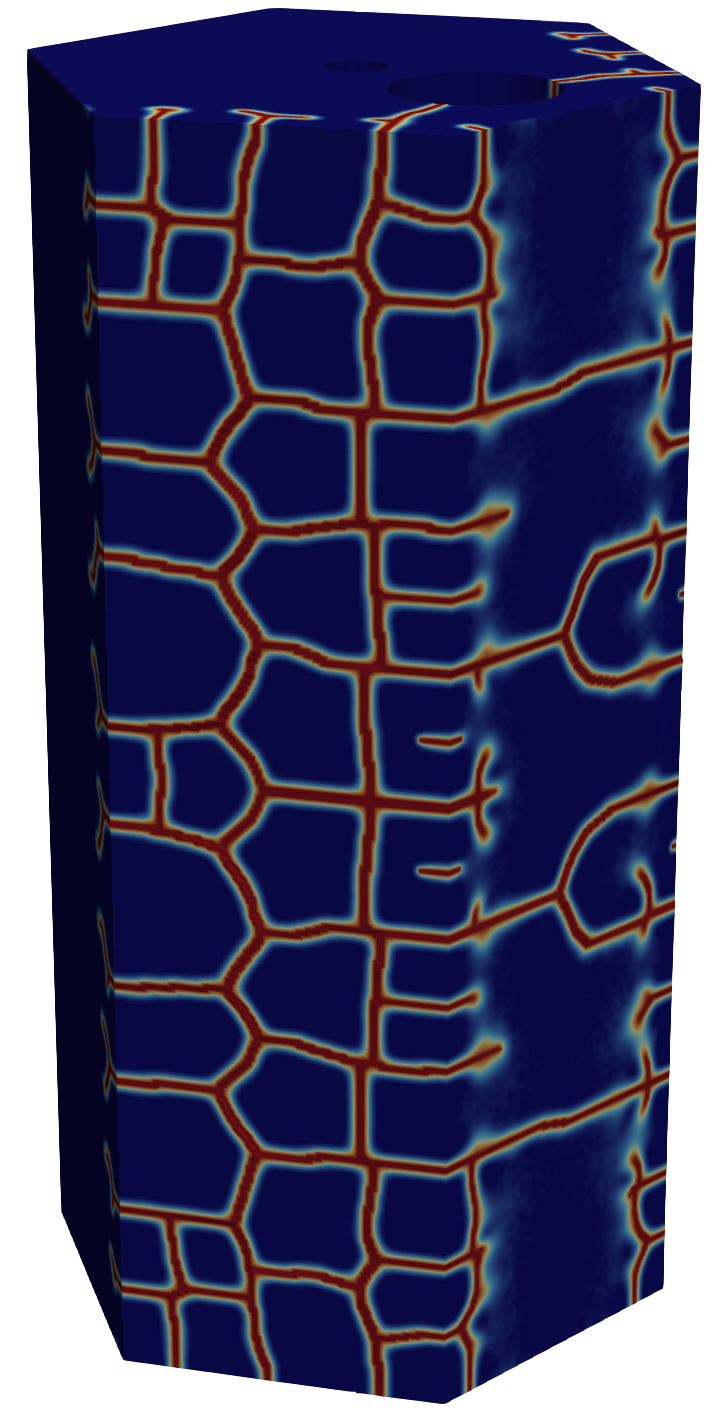}
        \caption{left-front view}
        \label{fig:brick3d_d_left}
    \end{subfigure}
    \hspace{0.02\textwidth}
    \begin{subfigure}[b]{0.26\textwidth}
        \centering
        \includegraphics[width=\textwidth]{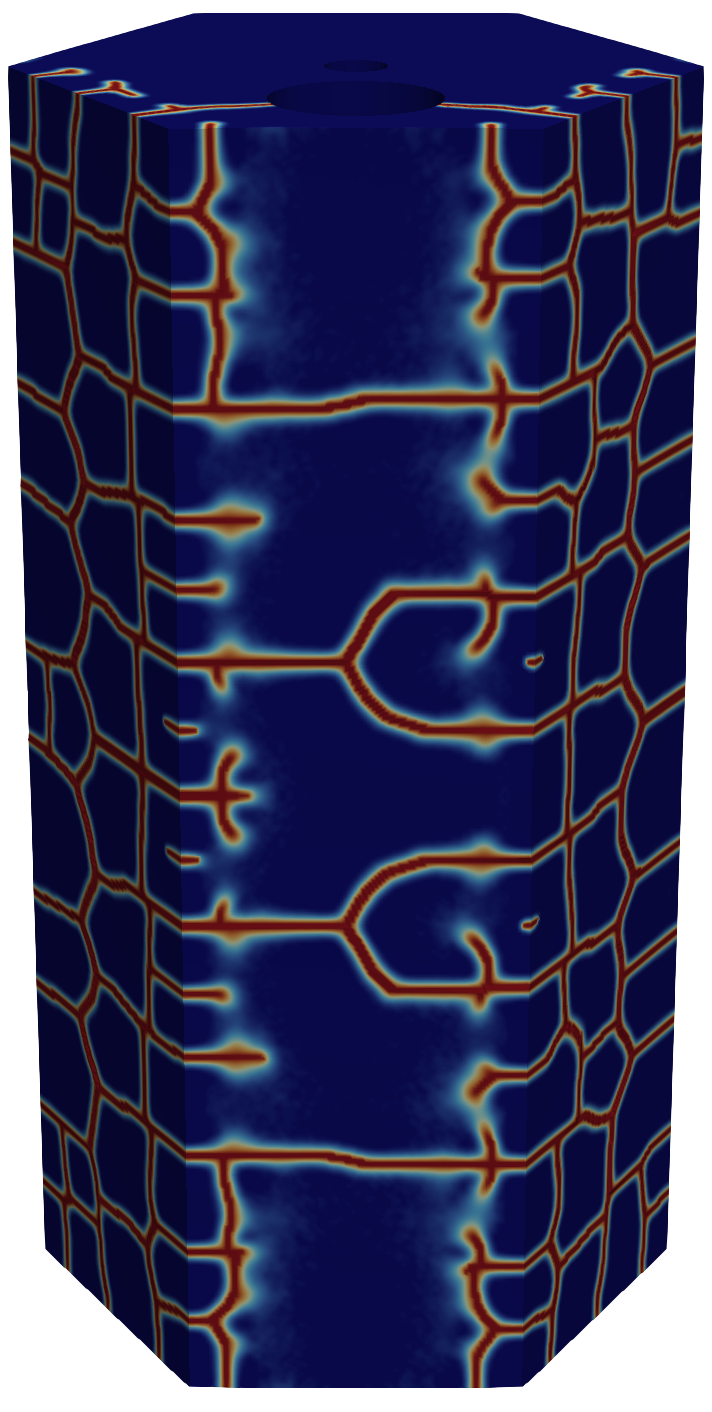}
        \caption{front view}
        \label{fig:brick3d_d_front}
    \end{subfigure}
    \hspace{0.02\textwidth}
    \begin{subfigure}[b]{0.26\textwidth}
        \centering
        \includegraphics[width=\textwidth]{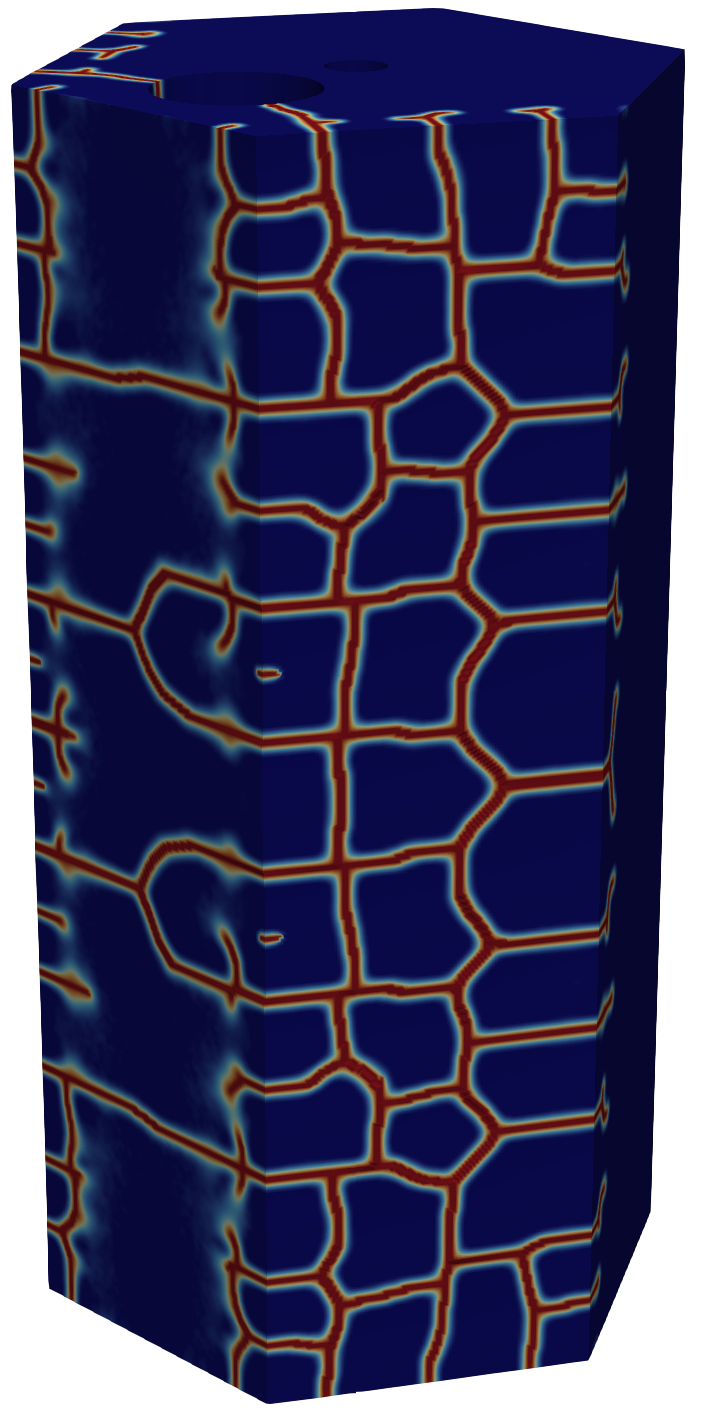}
        \caption{right-front view}
        \label{fig:brick3d_d_right}
    \end{subfigure}%
    \rlap{\hspace{0.01\textwidth}\raisebox{0.17\textwidth}{\includegraphics[width=0.08\textwidth]{Figure/d_colorbar.png}}}

    \vspace{1.0em}

    \begin{subfigure}[b]{0.26\textwidth}
        \centering
        \includegraphics[width=\textwidth]{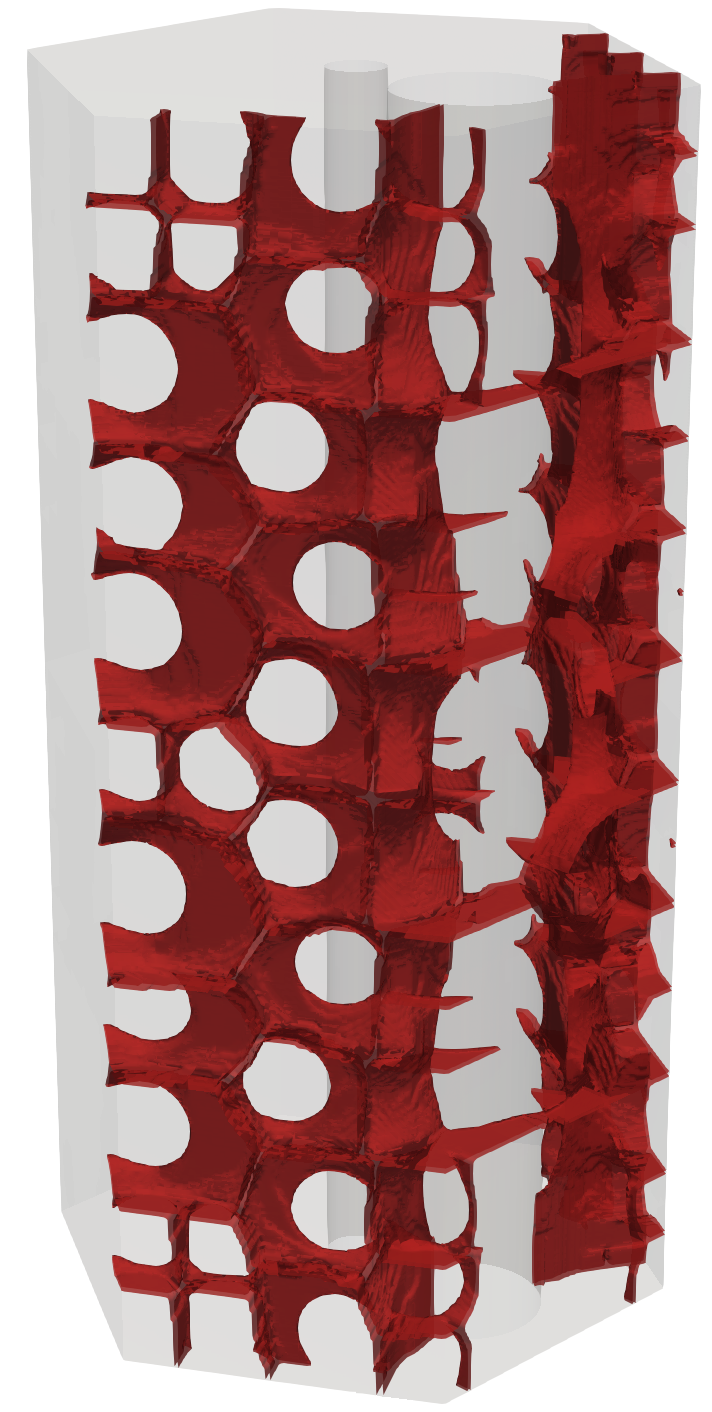}
        \caption{left-front view}
        \label{fig:brick3d_contour_left}
    \end{subfigure}
    \hspace{0.02\textwidth}
    \begin{subfigure}[b]{0.26\textwidth}
        \centering
        \includegraphics[width=\textwidth]{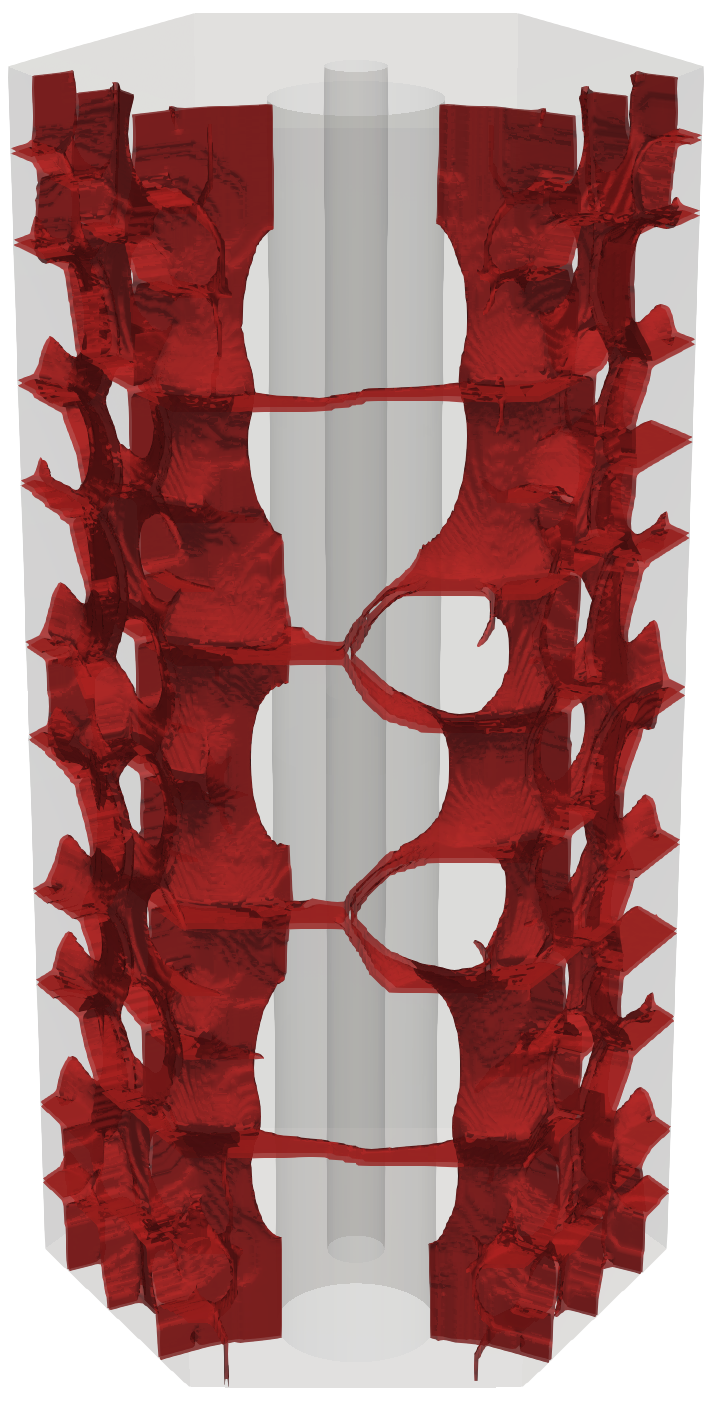}
        \caption{front view}
        \label{fig:brick3d_contour_front}
    \end{subfigure}
    \hspace{0.02\textwidth}
    \begin{subfigure}[b]{0.26\textwidth}
        \centering
        \includegraphics[width=\textwidth]{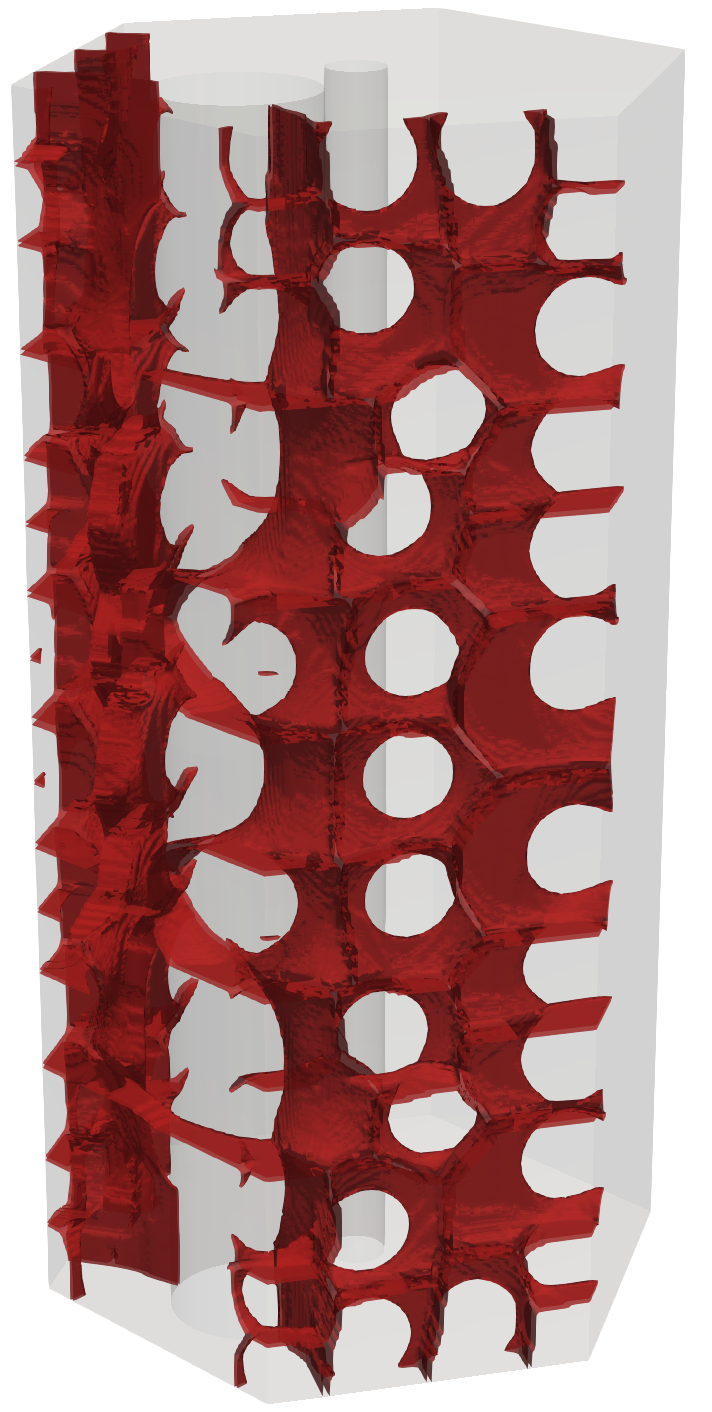}
        \caption{right-front view}
        \label{fig:brick3d_contour_right}
    \end{subfigure}

    \caption{Fracture in the full 3D VHTR graphite reflector brick after 30 years: (a)--(c) Phase field $\phi$ on the outer surfaces, seen from the left-front, front and right-front. (d)--(f) The corresponding fracture planes through the semi-transparent brick.}
    \label{fig:brick3d_fracture}
\end{figure}

\begin{figure}[htbp!]
    \centering
    \begin{subfigure}[b]{0.19\textwidth}
        \centering
        \includegraphics[width=\textwidth]{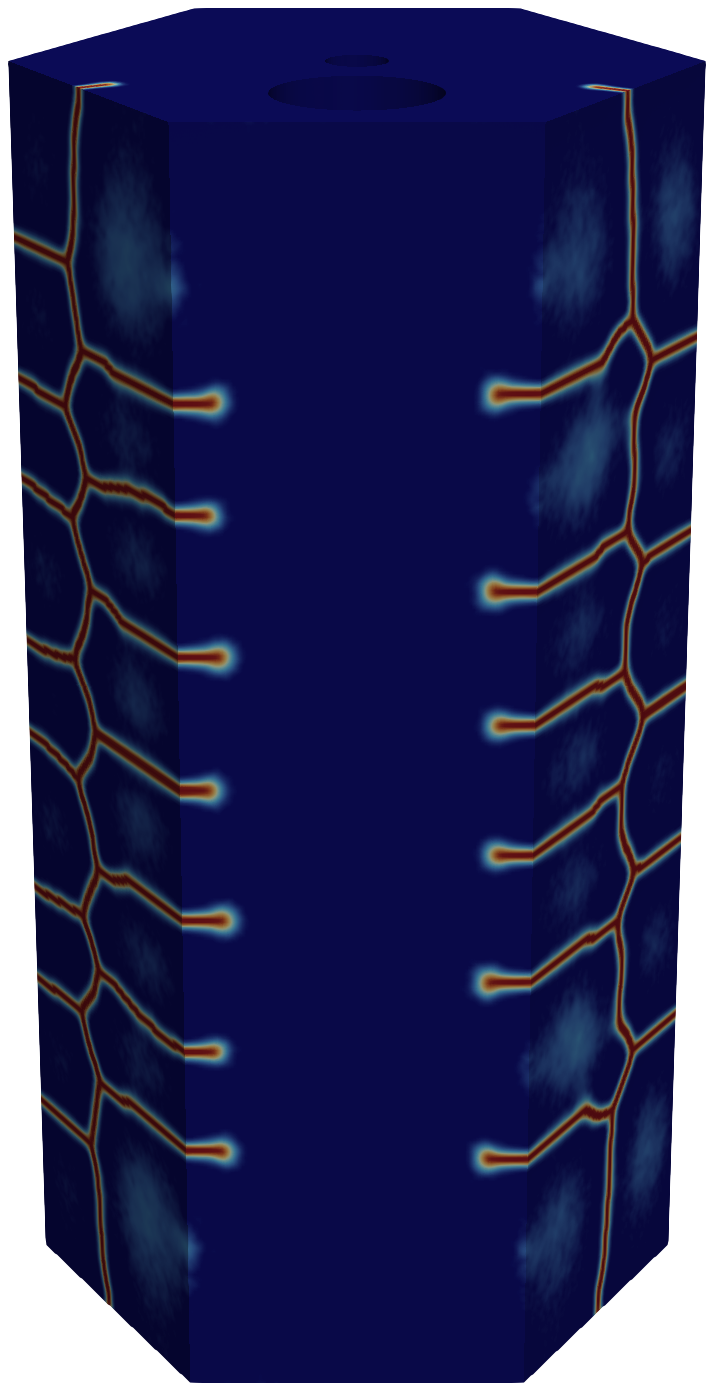}
        \caption{$t =7.2$ years}
        \label{fig:brick3d_chrono_d_7p2}
    \end{subfigure}\hfill
    \begin{subfigure}[b]{0.19\textwidth}
        \centering
        \includegraphics[width=\textwidth]{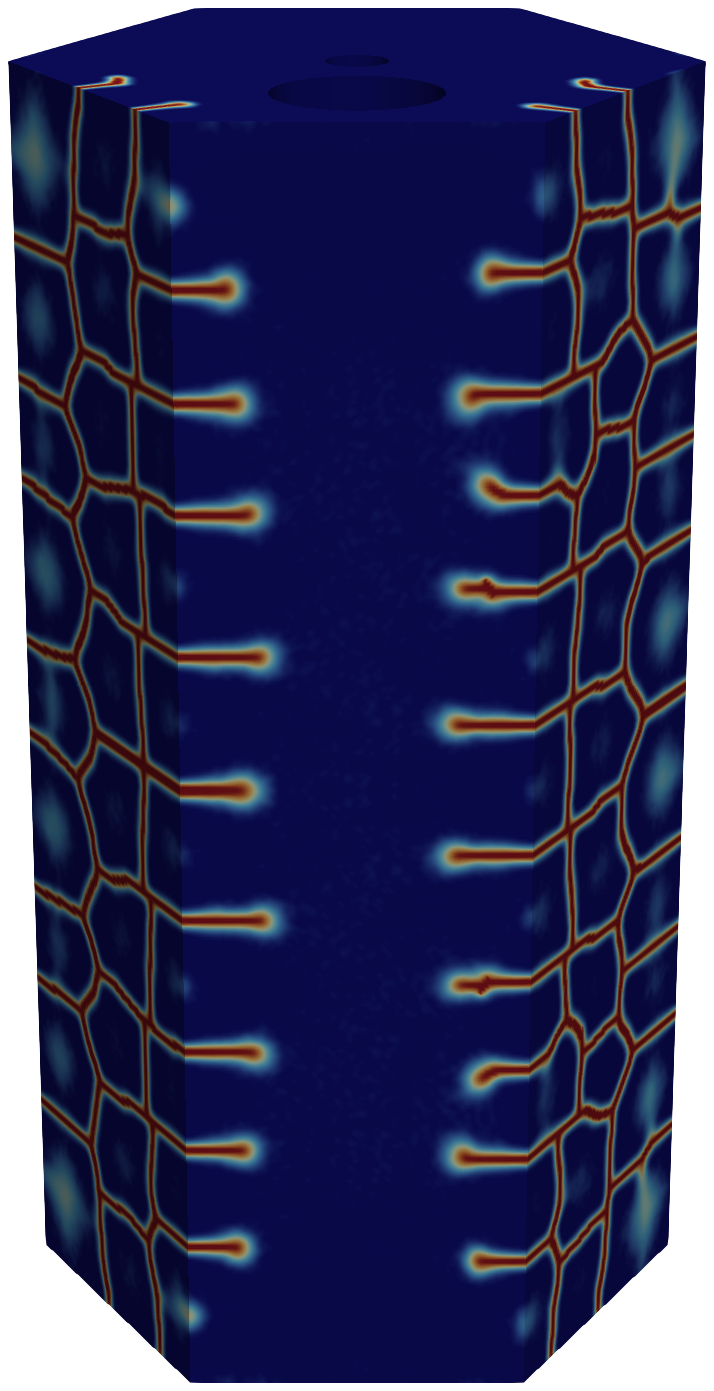}
        \caption{$t =11.74$ years}
        \label{fig:brick3d_chrono_d_11p74}
    \end{subfigure}\hfill
    \begin{subfigure}[b]{0.19\textwidth}
        \centering
        \includegraphics[width=\textwidth]{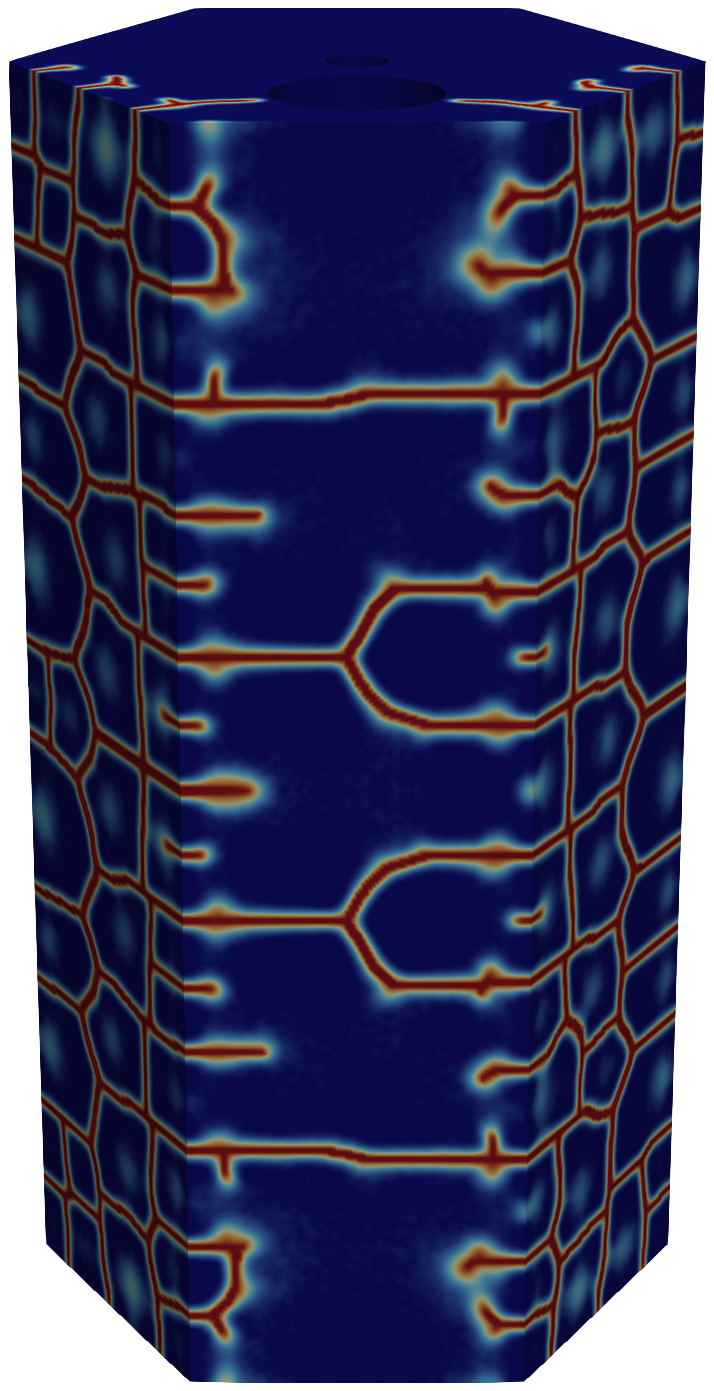}
        \caption{$t =22.24$ years}
        \label{fig:brick3d_chrono_d_22p24}
    \end{subfigure}\hfill
    \begin{subfigure}[b]{0.19\textwidth}
        \centering
        \includegraphics[width=\textwidth]{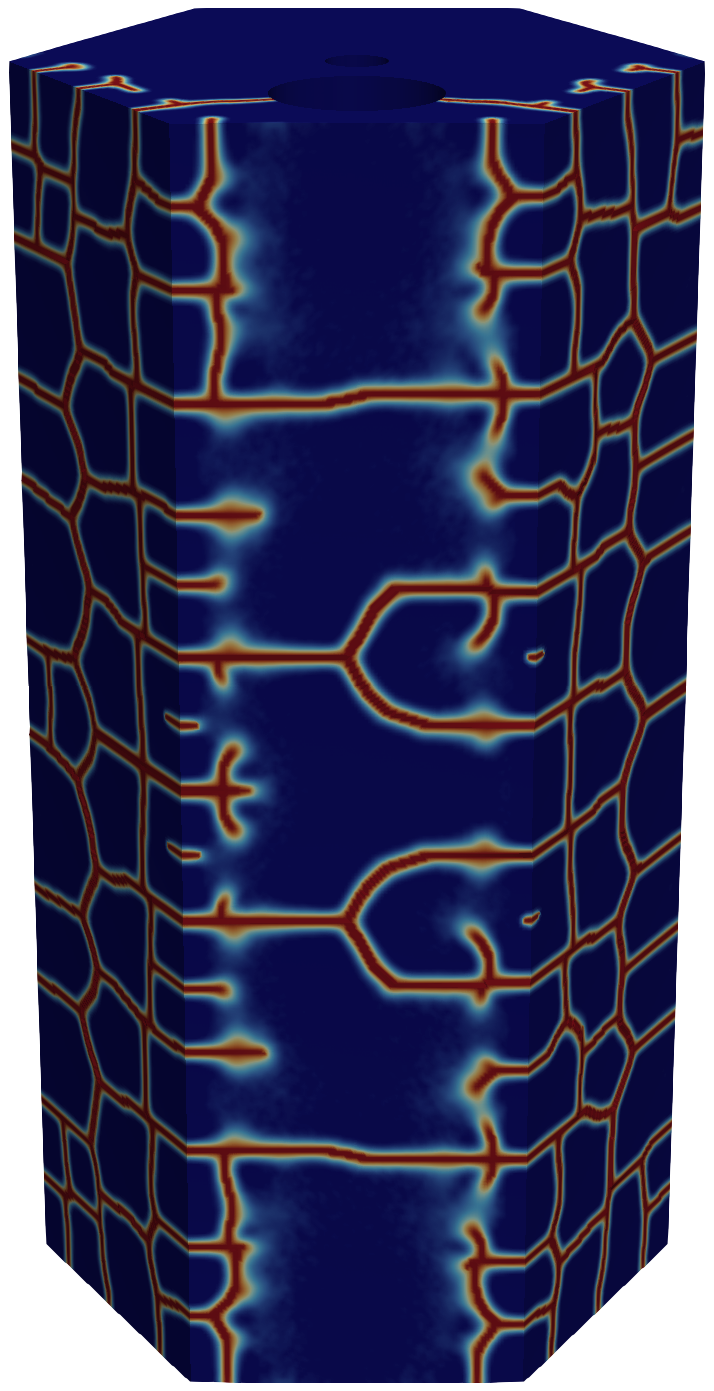}
        \caption{$t =30$ years}
        \label{fig:brick3d_chrono_d_30}
    \end{subfigure}\hfill
    \raisebox{0.15\textwidth}{\includegraphics[width=0.075\textwidth]{Figure/d_colorbar.png}}

    \vspace{0.5em}

    \begin{subfigure}[b]{0.19\textwidth}
        \centering
        \includegraphics[width=\textwidth]{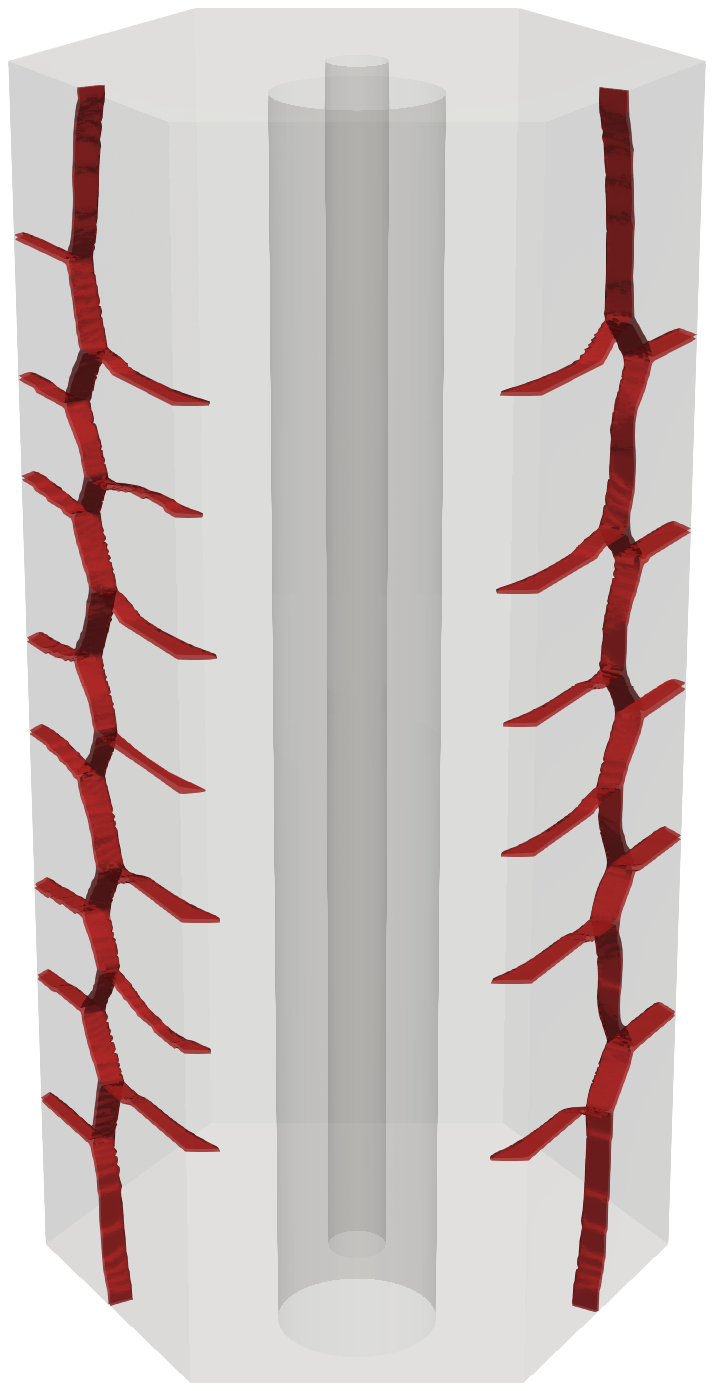}
        \caption{$t =7.2$ years}
        \label{fig:brick3d_chrono_iso_7p2}
    \end{subfigure}\hfill
    \begin{subfigure}[b]{0.19\textwidth}
        \centering
        \includegraphics[width=\textwidth]{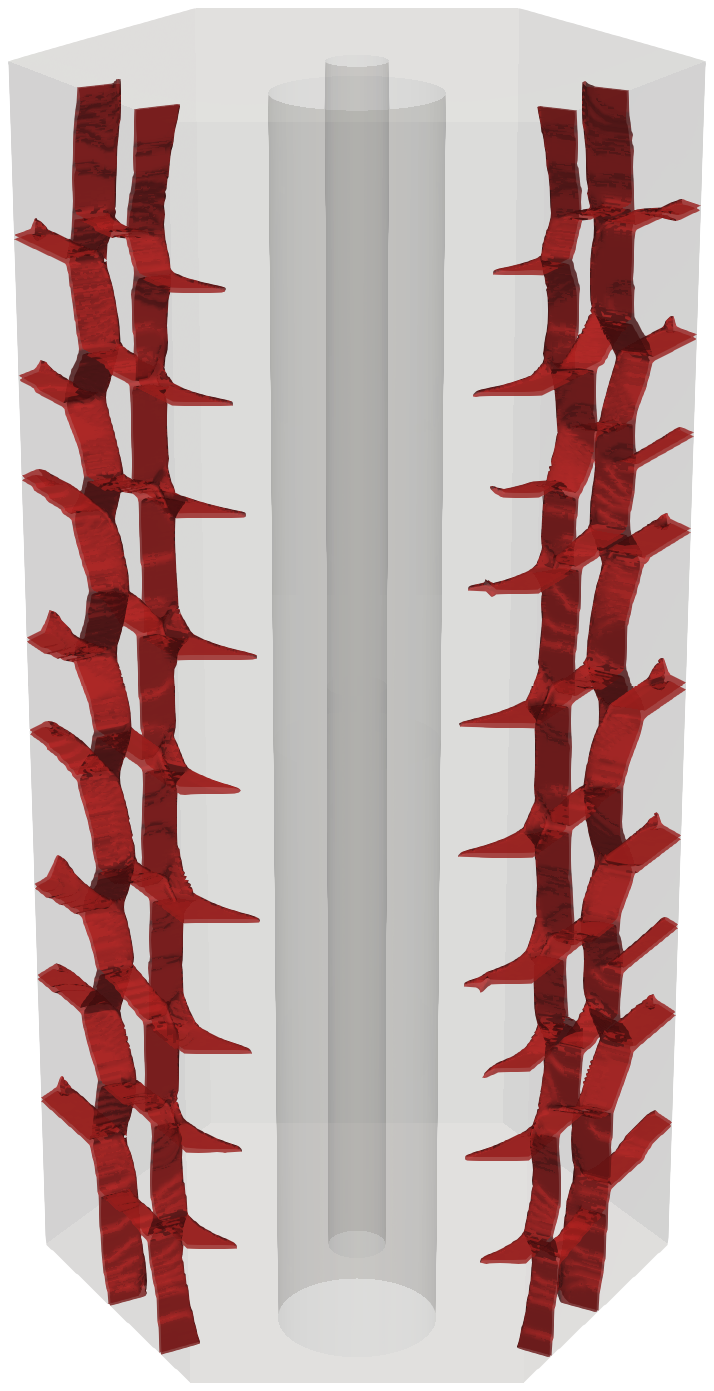}
        \caption{$t =11.74$ years}
        \label{fig:brick3d_chrono_iso_11p74}
    \end{subfigure}\hfill
    \begin{subfigure}[b]{0.19\textwidth}
        \centering
        \includegraphics[width=\textwidth]{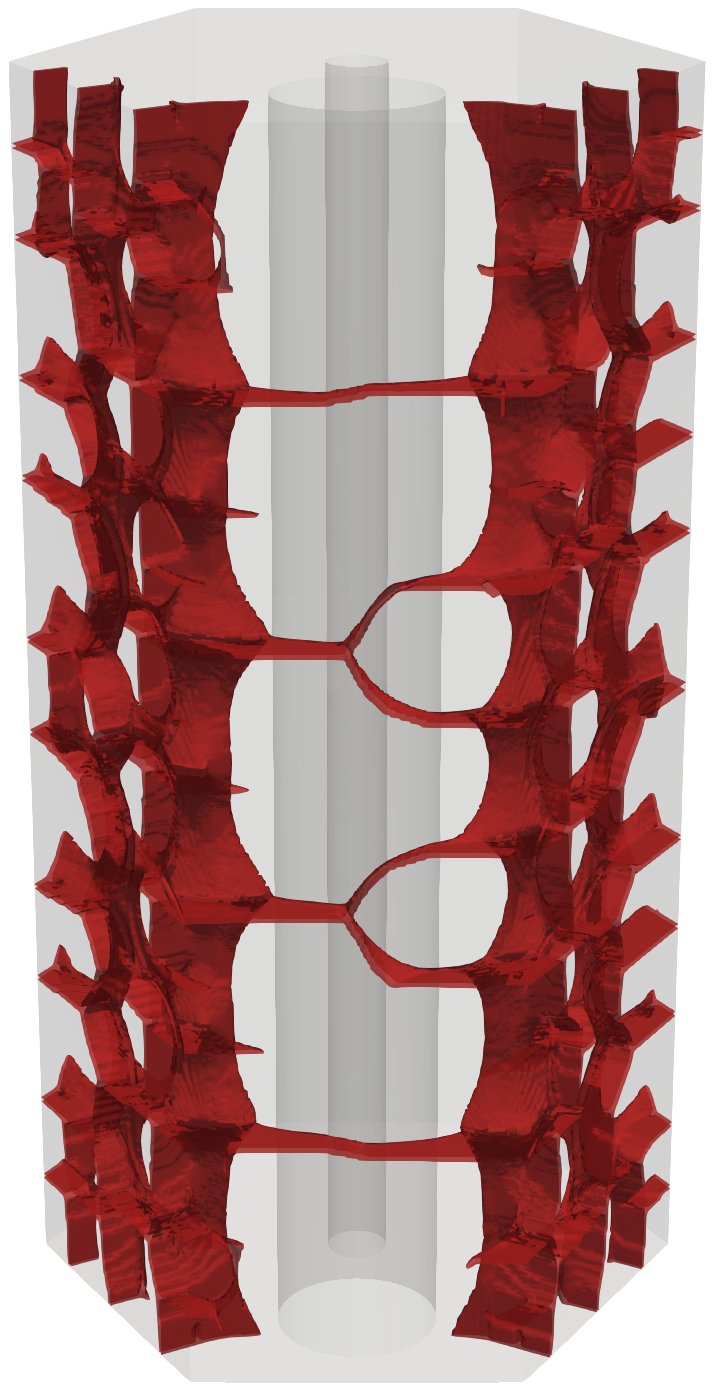}
        \caption{$t =22.24$ years}
        \label{fig:brick3d_chrono_iso_22p24}
    \end{subfigure}\hfill
    \begin{subfigure}[b]{0.19\textwidth}
        \centering
        \includegraphics[width=\textwidth]{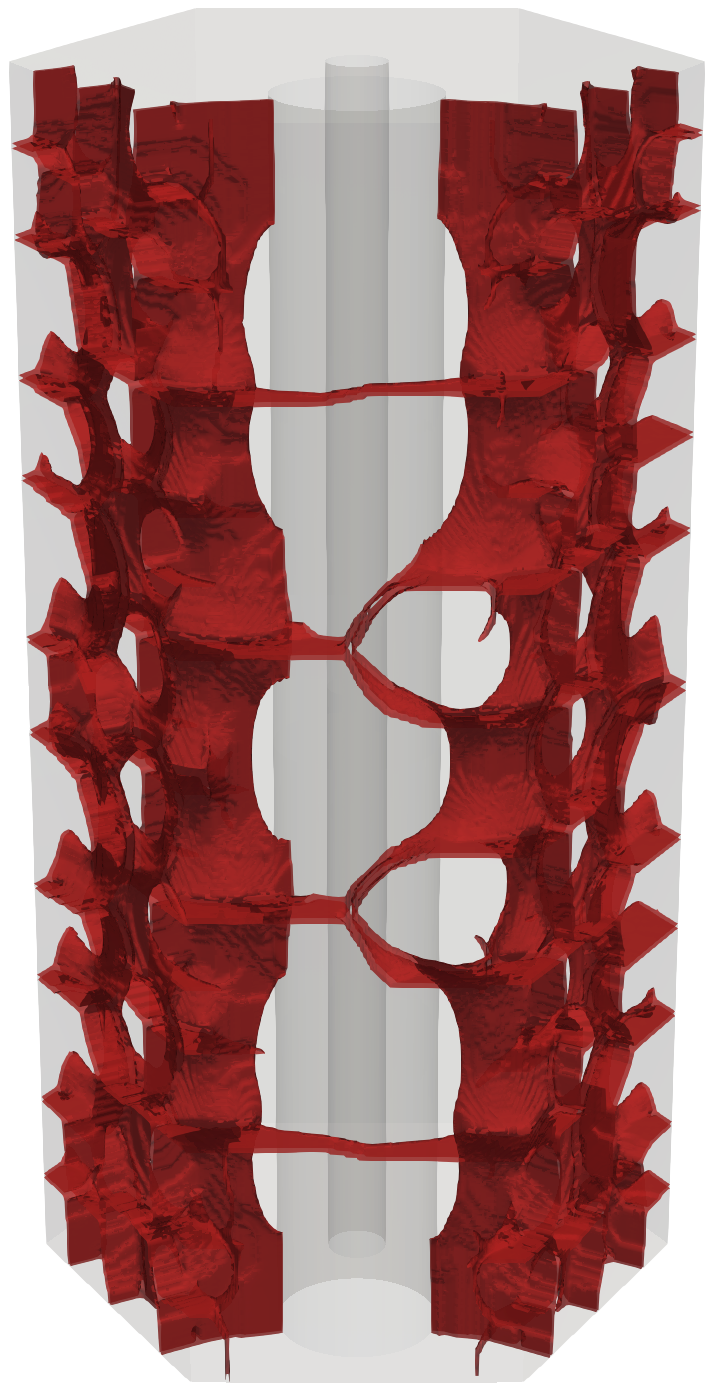}
        \caption{$t =30$ years}
        \label{fig:brick3d_chrono_iso_30}
    \end{subfigure}\hfill
    \makebox[0.075\textwidth]{}

    \vspace{0.5em}

    \begin{subfigure}[b]{0.19\textwidth}
        \centering
        \includegraphics[width=\textwidth]{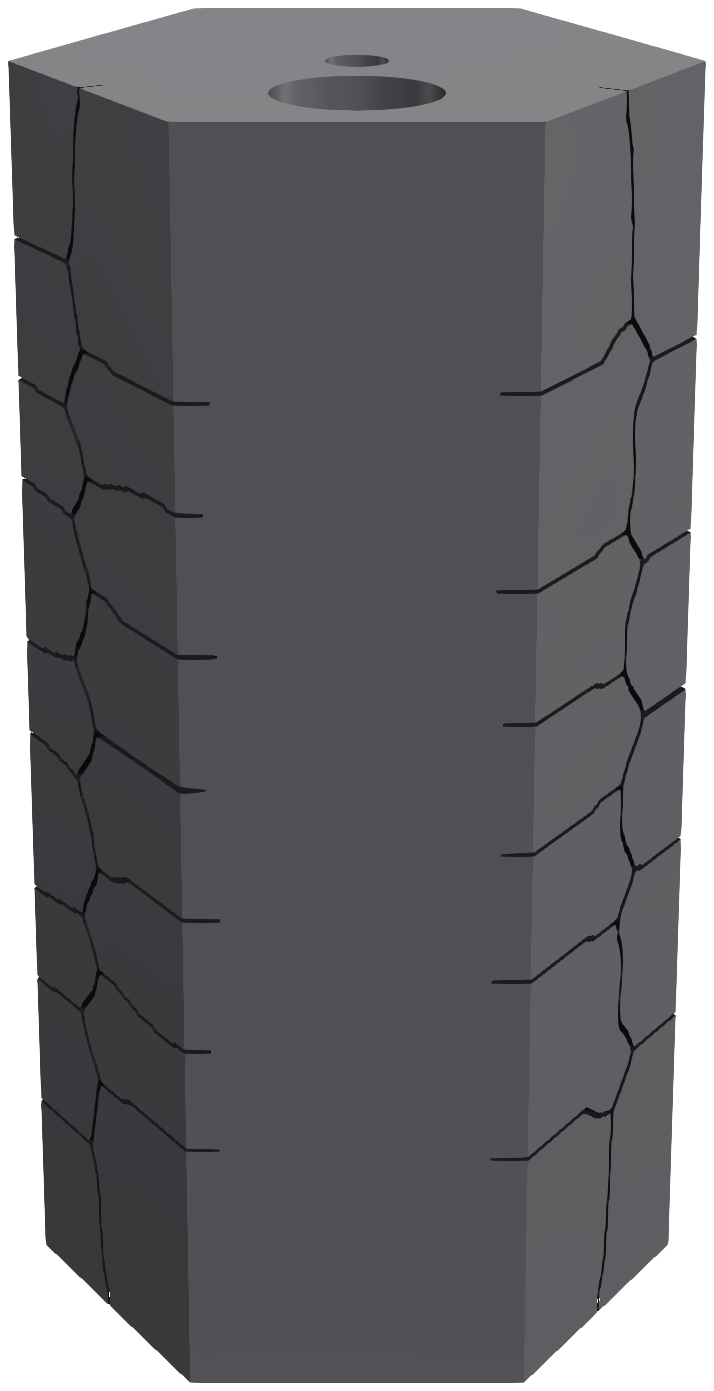}
        \caption{$t =7.2$ years}
        \label{fig:brick3d_chrono_real_7p2}
    \end{subfigure}\hfill
    \begin{subfigure}[b]{0.19\textwidth}
        \centering
        \includegraphics[width=\textwidth]{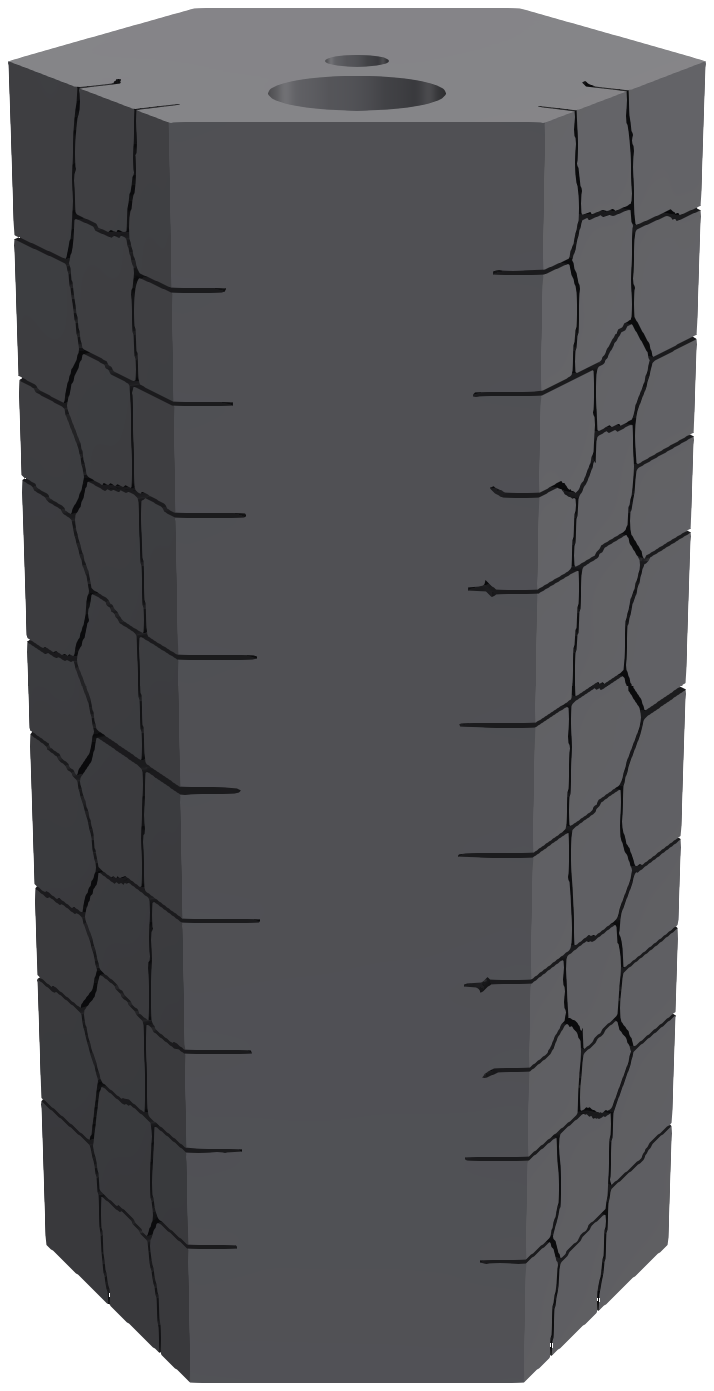}
        \caption{$t =11.74$ years}
        \label{fig:brick3d_chrono_real_11p74}
    \end{subfigure}\hfill
    \begin{subfigure}[b]{0.19\textwidth}
        \centering
        \includegraphics[width=\textwidth]{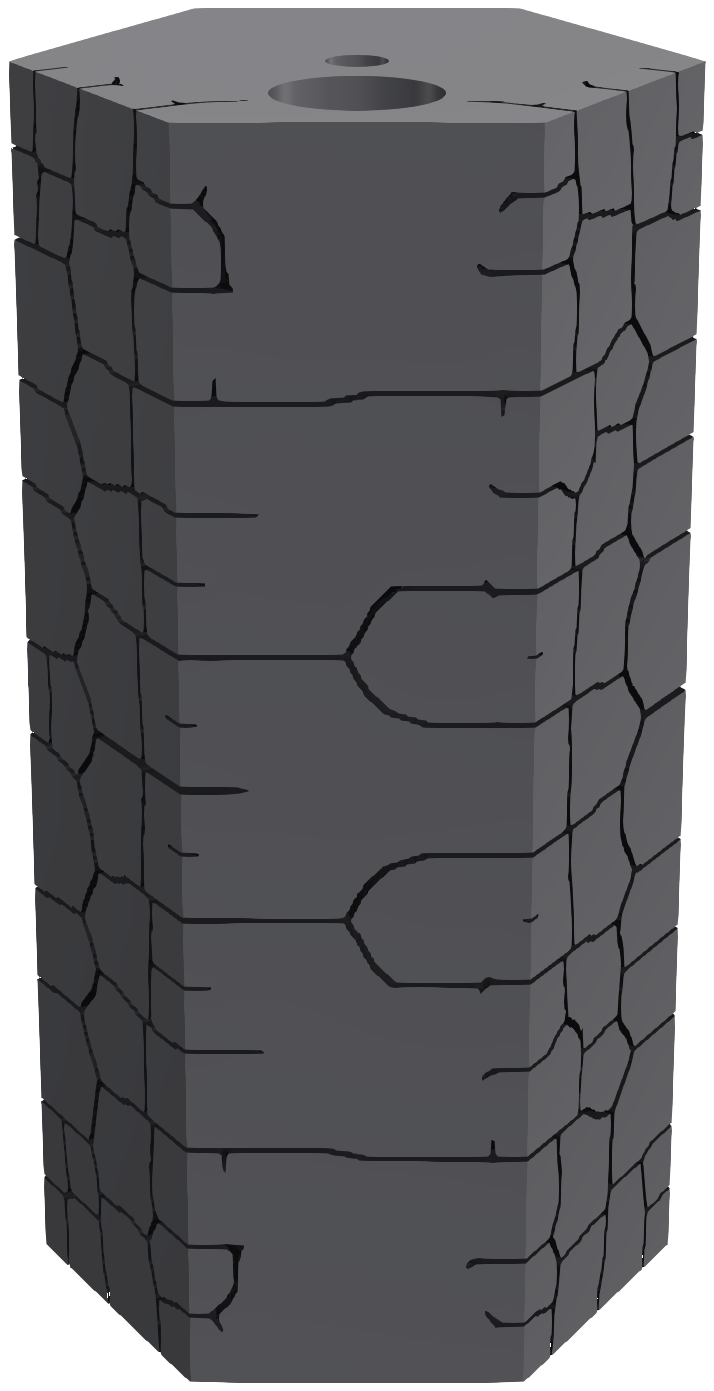}
        \caption{$t =22.24$ years}
        \label{fig:brick3d_chrono_real_22p24}
    \end{subfigure}\hfill
    \begin{subfigure}[b]{0.19\textwidth}
        \centering
        \includegraphics[width=\textwidth]{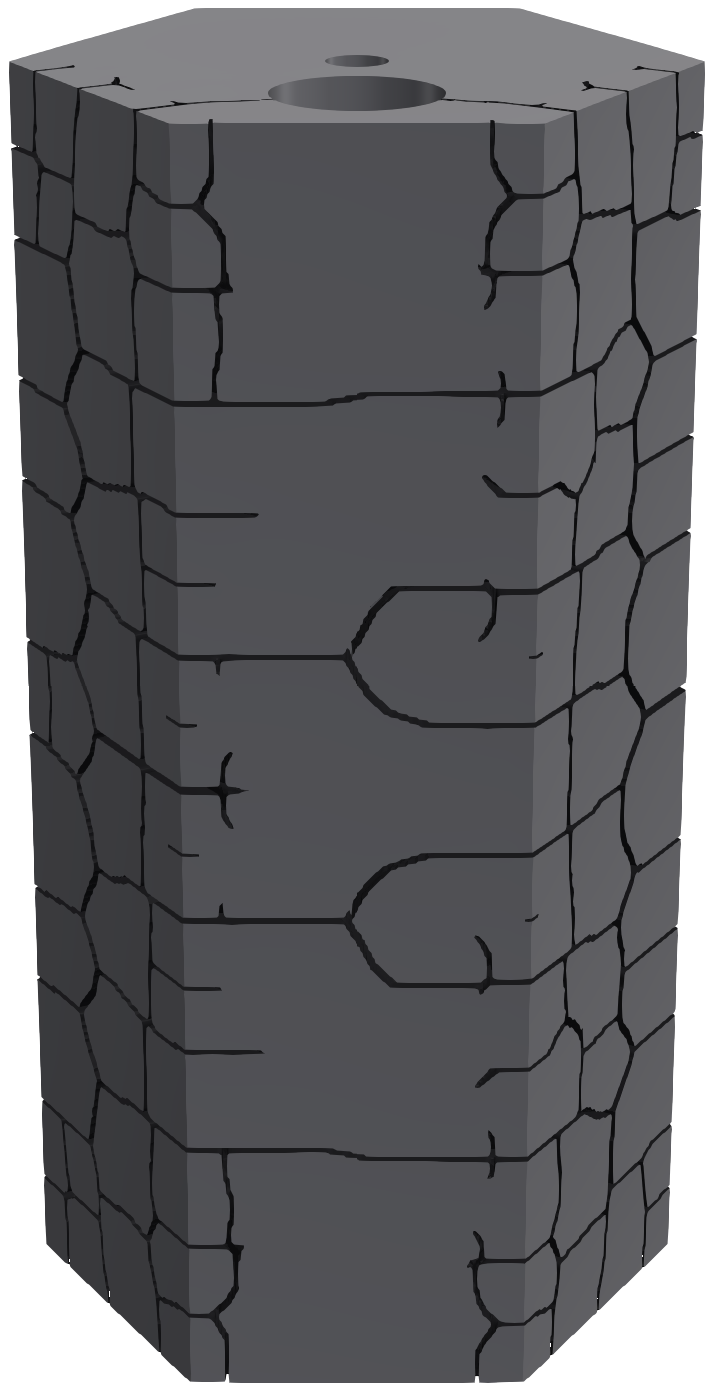}
        \caption{$t =30$ years}
        \label{fig:brick3d_chrono_real_30}
    \end{subfigure}\hfill
    \makebox[0.075\textwidth]{}

    \caption{Chronological development of axial cracks in the full 3D VHTR graphite reflector brick (front view): (a)--(d) Phase field $\phi$; (e)--(h) the corresponding fracture planes; (i)--(l) the cracked brick, showing the material with $\phi < 0.95$ so that the cracks appear as open gaps, after 7.2, 11.74, 22.24 and 30 years of reactor operation.}
    \label{fig:brick3d_chronology}
\end{figure}

Figures~\ref{fig:reflector_d_t7p2}--\ref{fig:reflector_d_t30} illustrate the nucleation of the first set of cracks at approximately 7.2 years and their subsequent evolution throughout reactor operation up to 30 years. The resulting fracture planes, viewed from above through the translucent graphite brick, are presented in Figure~\ref{fig:reflector_fracture_planes}. Furthermore, the final axial crack patterns predicted by the strength-augmented formulation show good qualitative agreement with the reference results in \cite{spencer_grizzly}. Figures~\ref{fig:brick3d_d_left}--\ref{fig:brick3d_d_right} show the complete three-dimensional axial fracture patterns at the end of reactor operation, while the corresponding crack planes within the semi-transparent reflector brick are presented in Figures~\ref{fig:brick3d_contour_left}--\ref{fig:brick3d_contour_right}. Similar to the radial cracks, the chronological developments of axial cracks over 30 years are demonstrated in Figure \ref{fig:brick3d_chronology}.

Overall, these results demonstrate the applicability of the strength-augmented PFF framework to predicting thermo-mechanical and irradiation-driven fracture in VHTR graphite reflector bricks. Nevertheless, further validation against experimental evidence remains an important direction for future work.

\section{Concluding remarks}
\label{sec:conc}

Previous investigations of the strength-augmented PFF framework have primarily focused on strength-controlled nucleation, Griffith-type propagation, and transition between two regimes under tensile loading. The present work extends this assessment to multi-axial stress states involving compressive loadings, as well as fracture driven by thermal and irradiation-induced eigenstrains. The four challenge problems and three engineering applications considered here demonstrate that the framework can capture these fracture mechanisms with the proposed modifications. Importantly, all simulations employ the same governing formulation and Drucker--Prager-type \cite{drucker-1952} strength surface, with variations only in the material properties and the calibrated correction factors. To the best of the authors' knowledge, this is the first phase-field formulation other than the complete model to reproduce four of the nine challenge problems without requiring problem-specific specialized treatments.

\paragraph{Transition between nucleation and propagation}
The main modification concerns the transition from strength-controlled nucleation to Griffith-type propagation. In the previous formulation, the switching function $s(\phi)=(1-\phi)$ gradually activates the propagation microforce as the phase field evolves. Since this contribution involves the full elastic energy, its compressive component can also influence crack growth. This becomes problematic under multi-axial loading involving compression and can lead to convergence difficulties due to the dependence of the switching function on the phase field. The proposed switch, $s(\bm{\sigma}_0)$, instead bases this transition on the strength surface evaluated using the undegraded stress. Once the strength criterion is reached, transition to Griffith-type propagation happens instantaneously, and the propagation contribution is restricted to states with positive mean stress, $I_1>0$. Consequently, compressive strain energy cannot spuriously drive the propagation of a nucleated crack. The Brazilian test and the indentation test provide particularly useful illustrations of this distinction. Both problems demonstrate physically expected crack nucleation and propagation without developing spurious cracks right under the contact zone, which are observed with classical variational formulation. Similarly, the uniaxial and equi-biaxial tension tests exhibit abrupt load drops following nucleation, indicating rapid localization and subsequent fracture. Thus, the modified switching mechanism preserves the original strength-controlled nucleation criterion, while providing a more suitable transition to propagation under multi-axial loading.

\paragraph{Role of the regularization length}
An important outcome of the present formulation is that the predicted material strength is no longer dictated by the regularization length, $l$. This is evident in both the uniaxial and equi-biaxial tension tests, where the expected strengths are recovered according to the prescribed weakest link, irrespective of $l$. For graphite, the uniaxial tensile strength is reproduced within 1\% even with $l=0.76\,l_{\mathrm{ch}}$, while the equi-biaxial strength of soda-lime glass is captured within 0.5\% for $l\approx l_{\mathrm{ch}}$. This contrasts with the complete PFF formulation, which generally requires $l\ll l_{\mathrm{ch}}$ to accurately represent the two-parameter analytical material strength surfaces~\cite{kumar-2020,kamarei-2025}. This distinction is particularly advantageous for large-scale three-dimensional applications. For instance, the H-451 graphite reflector brick, measuring 793~mm in height, was simulated using $l=4$~mm, with a characteristic material length of approximately $l_{\mathrm{ch}}=3.7$~mm. Imposing $l\ll l_{\mathrm{ch}}$ for such a component would substantially increase the computational cost. At the same time, the single-edge-notched simulations demonstrate that this flexibility does not compromise the predicted fracture response: the critical stress approaches the tensile strength for the shortest notch, within 3\%, and the LEFM prediction for the longest notches, within 1\%. The strength-augmented formulation thus retains the expected competition between material strength and fracture toughness without requiring the regularization length to be tied to either one.

\paragraph{Fracture driven by eigenstrains}
The UO$_2$ fuel pellet and VHTR graphite reflector simulations demonstrate the applicability of the proposed formulation to fracture driven by thermally and irradiation-induced eigenstrains. For the UO$_2$ pellet, the three-dimensional simulation captures expected crack nucleation and subsequent propagation of radial, axial, and circumferential cracks during the power ramp. The resulting crack patterns qualitatively agree with documented results from PIE \cite{OTERKUS201723,MICHEL20083581}. In the graphite reflector, cracks initiate along the fuel-facing surfaces after approximately 7.2 years, compared with 8 years reported by Spencer et al.~\cite{spencer_grizzly}. The earlier onset is consistent with neglecting irradiation-induced creep, which would otherwise relax the developing stresses. The predicted radial and axial fracture patterns are also in qualitative agreement with the reported XFEM and smeared-cracking results, including the penetration of cracks toward the fuel-handling hole and the more pronounced cracking near the upper and lower faces. Experimental validation of the predicted fracture patterns remains an important next step.

\paragraph{Limitations and future directions}
Despite the results presented here, several aspects of the formulation and its application warrant further investigation. As in our previous work, the correction factor $c$ is calibrated through a surfing-boundary simulation for each material and regularization length. While the calibration process is computationally inexpensive, developing a more general relation for determining $c$ without requiring a separate calibration would further improve the practical applicability of the formulation. The nuclear applications also employed prescribed temperature and fluence distributions, neglected irradiation-induced creep, and assumed fixed material properties throughout operation. Incorporating irradiation-dependent constitutive properties, creep, and experimentally informed stochastic strength distributions would provide a more comprehensive description of fracture in these materials.

Overall, the results demonstrate that the proposed modifications extend the strength-augmented PFF framework beyond tensile-dominated benchmarks to multi-axial fracture and thermo-mechanical applications. By introducing a strength-surface-based switching mechanism and modifying the phase-field microstress, the formulation retains independent control over material strength and fracture toughness while avoiding spurious crack propagation driven by compressive strain energy. Beyond reproducing four of the ``Nine-Circles'' challenge problems, the successful simulations of the Brazilian test, UO$_2$ fuel pellet, and VHTR graphite reflector further demonstrate the applicability of the proposed framework to predict brittle fracture of engineering components under complex multi-axial and thermo-mechanical loading conditions.

\section*{Acknowledgment}
This research made use of Idaho National Laboratory’s High Performance Computing systems located at the Collaborative Computing Center and supported by the Office of Nuclear Energy of the U.S. Department of Energy and the Nuclear Science User Facilities under Contract No.~DE-AC07-05ID14517. Authors acknowledge the financial support from the Department of Energy, Nuclear Energy University Program (DoE-NEUP) (Grant No. DE-NE0009622). Authors also acknowledge the computing resources provided by North Carolina State University High Performance Computing Services Core Facility (RRID:SCR\_022168). During the preparation of this work, the authors used ChatGPT to improve writing coherence. After using this tool, the authors reviewed and edited the content as needed and take full responsibility for the content of the publication.



\bibliographystyle{elsarticle-harv} 
\bibliography{NewBib.bib}

\end{document}